\documentclass[a4paper,11pt]{article}
\pdfoutput=1 

\usepackage{jcappub}

\usepackage[T1]{fontenc}

\usepackage{graphicx}
\usepackage{amsmath,amssymb}
\usepackage{braket}
\usepackage{subfigure}
\usepackage{float}
\usepackage[dvipsnames]{xcolor}
\usepackage{mathrsfs}
\usepackage{comment}
\usepackage{multirow}
\usepackage{soul}
\usepackage{mathtools}
\usepackage{sidecap} 
\usepackage{enumitem}
\usepackage[normalem]{ulem}
\setlist{itemsep=2pt,topsep=4pt}
\graphicspath{{figures/}}
\numberwithin{equation}{section}
\usepackage[dvipsnames]{xcolor}
\usepackage{bm}
\usepackage{booktabs}
\usepackage{array}

\newcommand{\ii}{\mathrm{i}}
\newcommand{\dd}{\mathrm{d}}
\newcommand{\e}{\mathrm{e}}
\newcommand{\hF}{{}_1F_1}

\newcommand{\Rin}{R^{\rm in}}
\newcommand{\Binc}{B^{\rm inc}}
\newcommand{\Bref}{B^{\rm ref}}
\newcommand{\Btr}{B^{\rm trans}}
\newcommand{\Cs}{\mathcal{C}}

\newcommand{\Tk}{\mathcal{T}_s}
\newcommand{\Dr}{\Box_r}
\newcommand{\zb}{\bar\zeta}
\title{Separating the strong field from the mass in gravitational-wave scattering by Kerr black holes}

\author[a,b]{Ginevra Braga}
\author[c,d]{and Raul Jimenez}
\affiliation[a]{Gran Sasso Science Institute, Viale F. Crispi 7, I-67100 L'Aquila, Italy}
\affiliation[b]{INFN-Laboratori Nazionali del Gran Sasso, Via G. Acitelli 22, 67100 Assergi (AQ), Italy}
\affiliation[c]{ICC, University of Barcelona, Mart\'i i Franqu\`es 1, E-08028 Barcelona, Spain}
\affiliation[d]{ICREA, Pg.\ Llu\'is Companys 23, E-08010 Barcelona, Spain}
\emailAdd{ginevra.braga@gssi.it}
\emailAdd{raul.jimenez@icc.ub.edu}

\abstract{We study the scattering of gravitational waves by a Kerr black hole at wavelengths comparable to its size, $0.05\lesssim M\omega\lesssim2$, and separate the strong field, that is, what the horizon and the photon sphere do, from what the mass of the black hole alone would do. The Green function of the Teukolsky equation, for any spin weight $s$, is a path integral over the worldlines of a particle of complex charge $s$. Measured with the Mino clock it separates, and the S-matrix of each partial wave becomes the product of a far factor, the amplitude of a Kepler--Coulomb worldline and its satellites, and of an inner factor $H$ that contains the horizon and the photon sphere. We prove that the far factor conserves flux wherever the renormalized angular momentum is real: $|H|^2$ is then the reflection probability, and $H=1$ defines a reference lens with the far field of the black hole and no absorption. Against this reference, for incidence along the spin axis, we find the following. The helicity-reversing amplitude is the reflection of the quadrupole and the octupole, and absorption at the horizon switches it off at $M\omega\simeq0.38$, which leaves a backward glory $10^{-2}$ to $10^{-6}$ of the scalar one. The bright backward echo of the co-rotating helicity below twice the angular velocity of the horizon, $2\Omega_H$, comes from the far factor and from the phase of $H$, superradiance raising $|H|$ by at most $3\%$ for a spin $a=0.9M$. The photon-ring echoes are closer and less damped than for a scalar wave, as a Bohr--Sommerfeld condition between the two turning points predicts. On a Kerr lens the linear polarization turns from one echo to the next by minus the nodal precession angle of the polar photon orbits, modulo $90^\circ$, with wave corrections of up to $10^\circ$ at $M\omega\simeq0.6$ for $a\le0.9M$. For a source orbiting the lens at a distance $d$ the near-side echo is about $M/d$ of the direct signal below a corner frequency $\omega_{\rm c}/2\pi\simeq1.2\times10^4\,{\rm Hz}\,(M_\odot/M)$.}


\begin{document}
\maketitle
\flushbottom

\section{Introduction}\label{sec:intro}

A gravitational wave of frequency $\omega$ that passes near a black hole of mass $M$ is deflected, delayed and partly absorbed. When the wavelength is comparable to the size of the black hole, $M\omega\sim1$, none of this can be described with rays, and one has to solve the wave equation on the curved background. For a rotating (Kerr) black hole this was made possible by Teukolsky~\cite{Teukolsky1973}, who found a single equation, for a single complex function, that describes scalar, electromagnetic and gravitational perturbations at once, and that separates into an angular and a radial ordinary differential equation.

In this paper we ask what a black hole does to a gravitational wave that its mass alone would not do, and which of these effects exist only because the wave has spin~2. To answer it one has to separate, inside the exact solution, the scattering by the long-range field of the mass from what the horizon and the photon sphere add. We do this with the exact solution of Mano, Suzuki and Takasugi (MST)~\cite{MST1996}, read in terms of worldlines. Being the Teukolsky operator, once written in gauge-covariant form, the Hamiltonian of a particle of complex charge $s$ (the spin weight of the field), its Green function is a sum over the proper-time paths of that particle. In this language the S-matrix of each partial wave $\ell$ is the product of a far factor, the amplitude of a Kepler--Coulomb worldline and of its satellites, which have a single turning point, and of an inner factor $H_\ell$, which contains a second turning point that only the exact problem has and whose resonances are the Regge poles and the quasinormal modes. A split of this kind has been used at low frequency, where $H_\ell$ is a small tidal correction, to extract the response of the black hole~\cite{IvanovZhou2023,Saketh2024,Bautista2024,IvanovLiParraMartinezZhou2024}; here we need it at $M\omega\sim1$, where $H_\ell$ is of order one.

Our results are the following. First, we prove that the far factor conserves flux wherever the renormalized angular momentum is real, at any frequency. Hence $|H_\ell|^2$ is the reflection probability of the partial wave, and the S-matrix with $H_\ell=1$ defines a reference lens that has the whole far field of the black hole, to all post-Minkowskian orders, and returns all the flux; a strong-field effect is what separates the exact result from this reference. Second, for a gravitational wave incident along the spin axis, the helicity-reversing amplitude is the reflection of the quadrupole and the octupole, because the helicity factor weights each partial wave with the inverse of the Teukolsky--Starobinsky constant, which grows as $\ell^4$. The horizon switches the channel off when it absorbs the quadrupole, close to the fundamental ringing frequency of the black hole, while in the reference it stays on at all frequencies; exactly backwards, where only this channel survives, the glory of a gravitational wave is dark. Third, the co-rotating helicity, of which the horizon of a Kerr black hole absorbs no partial wave below $2\Omega_H$, twice the angular velocity of its horizon, owes its bright backward echo to the far factor and to the phase of $H$ near the quadrupole ringing frequency, and only for a few per cent to superradiance. Fourth, the photon-ring echoes\footnote{Here \emph{echoes} are the successive returns of a wave scattered by the photon sphere of an ordinary black hole. They should not be confused with the post-merger echoes predicted for horizonless compact objects~\cite{CardosoFranzinPani2016,Abedi2017}, which require a reflecting surface in place of the horizon.} of a gravitational wave are closer and less damped than those of a scalar wave, as a Bohr--Sommerfeld condition between the two turning points predicts, and on a Kerr lens their linear polarization turns from one echo to the next by an angle that tends at high frequency to minus the nodal precession angle of the polar photon orbits, modulo $90^\circ$, with wave corrections that the exact solution gives. We also find that a lens turns linear into circular polarization as soon as one goes beyond the Born approximation, with or without a horizon; the horizon only moves the effect to the edge of the backward cone. We then translate these results into what a detector would see for a source that orbits a black hole, the configuration of ref.~\cite{PaperI}.

Parts of the problem have been studied before. The Born amplitudes of a mass for the two helicities are in refs.~\cite{Peters1974,DeLogiKovacs1977}, the absorption of massless waves by a black hole and the superradiant amplification by a rotating one go back to refs.~\cite{Starobinsky1973,Page1976,Unruh1976,Sanchez1978}, and the partial-wave theory for a Schwarzschild black hole and for incidence along the axis of a Kerr black hole in refs.~\cite{Dolan2008a,FuttermanHandlerMatzner1988,Dolan2008b,Leite2019}. The semiclassical glory of a field of spin $s$ has the Bessel-function profile $J_{2s}^2$~\cite{Matzner1985,ZhangDeWitt1984}, and the Regge poles of a Schwarzschild black hole are known for gravitational waves~\cite{DolanOttewill2009,DecaniniFolacci2010,FolacciOuldElHadj2019}. In the weak field, wave optics in gravitational lensing, studied since refs.~\cite{Ohanian1974,DeguchiWatson1986,Nakamura1998,NakamuraDeguchi1999,TakahashiNakamura2003} (see also ref.~\cite{SchneiderEhlersFalco1992}), has been developed with efficient numerical methods~\cite{Tambalo2023}, with path integrals~\cite{Yamamoto2003,FeldbruggePenTurok2023,JowPenFeldbrugge2023} and proper-time path integrals~\cite{Braga2024,PaperI}, beyond the eikonal approximation~\cite{BruyerePitrou2026,BruyereCusinPitrou2026}, as a scattering problem~\cite{BjerrumBohr2015,CarrilloGonzalez2025}, as a disordered system beyond the ray picture~\cite{Amoruso2026}, and for extended lenses, whose structure the diffracted wave reveals~\cite{BlinovKim2026,TanakaSuyama2026,ChoiJungTakhistov2026}; see refs.~\cite{Leung2025,GrespanBiesiada2023} for reviews. Wave optics in the field of a rotating mass and in black-hole spacetimes has been studied in refs.~\cite{Baraldo1999,NambuNoda2016,NambuNodaSakai2019}, wave-optics lensing by Schwarzschild and Kerr black holes has been computed from the exact solution in refs.~\cite{MotohashiNoda2021,Chan2025,Saketh2025,He2026,Kubota2024,LiHouZhao2025}, and the propagation of gravitational waves beyond geometric optics, with its spin corrections, in refs.~\cite{CusinLagos2020,Andersson2021,DalangCusinLagos2022,Oancea2024,Li2022,LiHouZhao2026}. For light, successive images of the photon ring seen from the spin axis are rotated by an angle set by the polar photon orbits~\cite{GrallaLupsasca2020}, and their polarization follows a universal pattern~\cite{Himwich2020}. A source orbiting its lens has been treated at low frequency~\cite{Pijnenburg2024}, with black-hole perturbation theory~\cite{Santos2025} and, for the echoes from galactic nuclei, in refs.~\cite{Kocsis2013,GondanKocsis2022}, while the galactic environment of the black hole changes both the generation and the propagation of the waves~\cite{BarausseCardosoPani2014,Cardoso2022}. For a scalar wave, the effect of the horizon on wave-optics lensing has been studied in an expansion in the inverse distance from the lens~\cite{GaroffoloTasinato2026}. With respect to ref.~\cite{PaperI}, which treated a scalar wave in the linearized field of a point lens and followed the motion of the source, here the lens is the Kerr black hole itself and the wave has spin~2, while the source enters only through the plane-wave mapping of Section~\ref{sec:source}.

The paper follows the order in which the problem simplifies. Sections~\ref{sec:eom} and~\ref{sec:worldline} introduce Teukolsky's equation for a field of spin weight $s$ and write its Green function as a proper-time path integral; each simplification is then a change of the clock that measures proper time along the worldline. The clock of Mino~\cite{Mino2003} separates the variables (Sections~\ref{sec:worldline} and~\ref{sec:radial}), and that of Duru and Kleinert~\cite{DuruKleinert1979} makes the far-zone radial worldline Gaussian, which gives the exact radial solution as a sum of worldlines (Section~\ref{sec:exact}). Section~\ref{sec:special} specializes to scalar and gravitational waves and factorizes the S-matrix, and Section~\ref{sec:images} shows where the direct and the relativistic images come from. Sections~\ref{sec:transfer}--\ref{sec:kerr} contain the results, Section~\ref{sec:source} the source orbiting the lens, and the appendices the derivations and the numerical method. We use $G=c=1$ and the signature $(-,+,+,+)$, and each symbol is defined where it first appears.

\section{Black-hole perturbations and the Teukolsky equation}\label{sec:eom}

Teukolsky's equation~\cite{Teukolsky1973} is not written for the field itself, for instance the metric perturbation $h_{\mu\nu}$, which changes under infinitesimal changes of coordinates, but for a Newman--Penrose (NP) scalar~\cite{NewmanPenrose1962}: a projection of the field strength onto a null frame, which at linear order is gauge invariant. For a scalar field the master variable is the field itself; for a gravitational wave it is a component of the Weyl tensor.

We focus on the case in which the lens is a Kerr black hole, of mass $M$ and angular momentum $aM$. In Boyer--Lindquist coordinates $(t,r,\theta,\phi)$, the background metric is given by
\begin{equation}\label{eq:kerr}
\begin{split}
\dd s^2={}&-\Big(1-\frac{2Mr}{\Sigma}\Big)\dd t^2-\frac{4Mar\sin^2\theta}{\Sigma}\,\dd t\,\dd\phi+\frac{\Sigma}{\Delta}\,\dd r^2+\Sigma\,\dd\theta^2\\
&+\Big(r^2+a^2+\frac{2Ma^2r\sin^2\theta}{\Sigma}\Big)\sin^2\theta\,\dd\phi^2,
\end{split}
\end{equation}
with
\begin{equation}\label{eq:SigmaDelta}
\Sigma=r^2+a^2\cos^2\theta,\qquad \Delta=r^2-2Mr+a^2=(r-r_+)(r-r_-),\qquad r_\pm=M(1\pm\kappa),
\end{equation}
and $\kappa=\sqrt{1-q^2}$, $q=a/M$. The outer horizon is at $r=r_+$, where $\Delta=0$. For $a=0$ the metric reduces to Schwarzschild, with $\Sigma=r^2$, $\Delta=r(r-2M)$, $r_+=2M$ and $r_-=0$.

To describe a gravitational wave we project the Weyl tensor $C_{\alpha\beta\gamma\delta}$ onto a null tetrad $(l,n,m,\bar m)$: $l$ and $n$ are real null vectors, $m$ is a complex null vector spanning the plane transverse to them, and $l\cdot n=-1$, $m\cdot\bar m=1$, all other products vanishing. For Kerr the standard choice is Kinnersley's tetrad~\cite{Kinnersley1969},
\begin{gather}\label{eq:tetrad}
l^\mu=\frac{1}{\Delta}\big(r^2+a^2,\ \Delta,\ 0,\ a\big),\qquad
n^\mu=\frac{1}{2\Sigma}\big(r^2+a^2,\ -\Delta,\ 0,\ a\big),\\
m^\mu=\frac{1}{\sqrt2\,(r+\ii a\cos\theta)}\Big(\ii a\sin\theta,\ 0,\ 1,\ \frac{\ii}{\sin\theta}\Big),\nonumber
\end{gather}
in which $l$ and $n$ point along the two principal null directions of the spacetime, the outgoing and ingoing null directions singled out by the Weyl tensor itself: they are the closest analogue, in the Kerr geometry, of the radial light rays of flat space, move at constant $\theta$ and, because of frame dragging, rotate with angular velocity $\dd\phi/\dd t=l^\phi/l^t=a/(r^2+a^2)$; at large $r$, $l\simeq\partial_t+\partial_r$, $n\simeq\frac12(\partial_t-\partial_r)$ and $m\simeq(\partial_\theta+\ii\,\partial_\phi/\sin\theta)/(\sqrt2\,r)$ is the circular-polarization basis transverse to the ray. The ten independent components of the Weyl tensor are packed into five complex scalars\footnote{In the signature $(+,-,-,-)$ used by Teukolsky the definitions carry an overall minus sign, so that the values are the same.}
\begin{equation}\label{eq:weylscalars}
\begin{gathered}
\Psi_0=C_{\alpha\beta\gamma\delta}\,l^\alpha m^\beta l^\gamma m^\delta,\qquad
\Psi_1=C_{\alpha\beta\gamma\delta}\,l^\alpha n^\beta l^\gamma m^\delta,\qquad
\Psi_2=C_{\alpha\beta\gamma\delta}\,l^\alpha m^\beta\bar m^\gamma n^\delta,\\
\Psi_3=C_{\alpha\beta\gamma\delta}\,l^\alpha n^\beta\bar m^\gamma n^\delta,\qquad
\Psi_4=C_{\alpha\beta\gamma\delta}\,n^\alpha\bar m^\beta n^\gamma\bar m^\delta\,.
\end{gathered}
\end{equation}
$\Psi_0$ and $\Psi_4$ are the transverse parts of the curvature, $\Psi_1$ and $\Psi_3$ the mixed ones, and $\Psi_2$ the longitudinal, Coulomb-like part.

In the Kerr metric, four of the five scalars vanish, $\Psi_0=\Psi_1=\Psi_3=\Psi_4=0$ (the spacetime is of Petrov type D), the only non-zero one is
\begin{equation}\label{eq:Psi2}
\Psi_2=-\frac{M}{(r-\ii a\cos\theta)^3}=M\rho^3,\qquad \rho\equiv-\frac{1}{r-\ii a\cos\theta},
\end{equation}
the tidal field of the black hole, which for $a=0$ is the $-M/r^3$ of a point mass. Being the whole curvature of the background, $\Psi_2$ will appear in the equation of motion of the perturbations, both through the rescaling~\eqref{eq:psidef} below and through the coupling $4s^2\Psi_2$ in Eq.~\eqref{eq:gauged}.

Being a gravitational wave a ripple of the background spacetime, $g_{\mu\nu}\to g_{\mu\nu}+h_{\mu\nu}$, it changes all five scalars, $\Psi_i\to\Psi_i+\delta\Psi_i$. Only two of the changes are physical at linear order: since the background values of $\Psi_0$ and $\Psi_4$ vanish, their first-order changes are invariant under infinitesimal changes of coordinates and rotations of the tetrad~\cite{StewartWalker1974},
\begin{equation}\label{eq:psi04}
\psi_0\equiv\delta\Psi_0,\qquad \psi_4\equiv\delta\Psi_4\,.
\end{equation}
Teukolsky's master function is
\begin{equation}\label{eq:psidef}
\psi=\begin{cases}
\text{a massless scalar field}, & s=0,\\[2pt]
\psi_0, & s=+2,\\[2pt]
\rho^{-4}\,\psi_4\,=(M/\Psi_2)^{4/3}\,\psi_4, & s=-2 ,
\end{cases}
\end{equation}
where the last form follows from Eq.~\eqref{eq:Psi2}, up to a constant phase. Notice that while $\psi_0$ needs no rescaling, $\psi_4$ is rescaled by a power of the background curvature $\Psi_2$. This rescaling has a double function: it makes the equation separable while also fixing the large-$r$ behaviour of $\psi$. Since $\rho^{-4}\simeq r^4$, an outgoing wave, for which $\psi_4\propto1/r$, has $\psi\propto r^3$, and an ingoing wave, for which $\psi_4\propto r^{-5}$, has $\psi\propto r^{-1}$. For $s=+2$ the roles are exchanged, $\psi=\psi_0\propto r^{-5}$ for an outgoing and $\propto r^{-1}$ for an ingoing wave, so that in both cases
\begin{equation}\label{eq:peel}
\psi\propto r^{-1}\ \ \text{(ingoing)},\qquad \psi\propto r^{-1-2s}\ \ \text{(outgoing)} .
\end{equation}

Not being independent fields, the two scalars carry the same information: each one determines the other through the Teukolsky--Starobinsky identities~\cite{TeukolskyPress1974,Chandrasekhar1983}, and either of them determines the perturbation up to a change of the mass and spin of the black hole~\cite{Wald1973}. The spin weight $s$ says how a scalar changes under a rotation of the transverse vector, $m\to\e^{\ii\vartheta}m$, which gives $\psi_0\to\e^{2\ii\vartheta}\psi_0$ and $\psi_4\to\e^{-2\ii\vartheta}\psi_4$, and each scalar contains both polarizations: far from the black hole an outgoing wave has
\begin{equation}\label{eq:psi4hplus}
\psi_4\simeq\tfrac12\,\partial_t^2\big(h_+-\ii\,h_\times\big)
\end{equation}
\cite{SasakiTagoshi2003}, whose positive- and negative-frequency parts are the two circular polarizations. What distinguishes the two scalars is the direction in which each one is the leading term. We work with $s=-2$ because then the scattered wave, the one a detector measures, is the leading term; $\psi_0$ enters only to normalize the incident wave in the S-matrix, and solving the $s=+2$ equation gives the same S-matrix (Section~\ref{sec:special}). Until the solution is found, however, we keep $s$ generic.

In vacuum, $\psi$ obeys~\cite{Teukolsky1973} $\Tk\psi=0$, with
\begin{multline}\label{eq:teuk}
\Tk\psi\equiv\Big[\frac{(r^2+a^2)^2}{\Delta}-a^2\sin^2\theta\Big]\partial_t^2\psi+\frac{4Mar}{\Delta}\,\partial_t\partial_\phi\psi+\Big[\frac{a^2}{\Delta}-\frac{1}{\sin^2\theta}\Big]\partial_\phi^2\psi\\
-\Delta^{-s}\partial_r\big(\Delta^{s+1}\partial_r\psi\big)-\frac{1}{\sin\theta}\partial_\theta\big(\sin\theta\,\partial_\theta\psi\big)\\
-2s\Big[\frac{a(r-M)}{\Delta}+\frac{\ii\cos\theta}{\sin^2\theta}\Big]\partial_\phi\psi
-2s\Big[\frac{M(r^2-a^2)}{\Delta}-r-\ii a\cos\theta\Big]\partial_t\psi+\big(s^2\cot^2\theta-s\big)\psi .
\end{multline}
For $s=0$ the first two lines are $-\Sigma\,\Box\psi$, with $\Box\psi=(-g)^{-1/2}\partial_\mu(\sqrt{-g}\,g^{\mu\nu}\partial_\nu\psi)$ and $\sqrt{-g}=\Sigma\sin\theta$, and the others vanish: Eq.~\eqref{eq:teuk} reduces to the wave equation $\Box\psi=0$. For $s\neq0$ the extra terms, all proportional to $s$, can be collected in a gauge-covariant form~\cite{Bini2002}
\begin{equation}\label{eq:gauged}
\Big[(\nabla_\mu+s\Gamma_\mu)(\nabla^\mu+s\Gamma^\mu)+4s^2\Psi_2\Big]\psi=0,
\end{equation}
with $\nabla$ the covariant derivative of the Kerr metric, $\Psi_2$ the background Weyl scalar~\eqref{eq:Psi2}, and the complex vector
\begin{equation}\label{eq:Gamma}
\Gamma^t=\frac{1}{\Sigma}\Big[\frac{M(r^2-a^2)}{\Delta}-r-\ii a\cos\theta\Big],\quad
\Gamma^r=\frac{r-M}{\Sigma},\quad \Gamma^\theta=0,\quad
\Gamma^\phi=\frac1\Sigma\Big[\frac{a(r-M)}{\Delta}+\frac{\ii\cos\theta}{\sin^2\theta}\Big].
\end{equation}
Multiplying Eq.~\eqref{eq:gauged} by $-\Sigma$ gives back Eq.~\eqref{eq:teuk} term by term,
\begin{equation}\label{eq:TkSigma}
\Sigma\Big[(\nabla_\mu+s\Gamma_\mu)(\nabla^\mu+s\Gamma^\mu)+4s^2\Psi_2\Big]\psi=-\Tk\psi ,
\end{equation}
as we show in Appendix~\ref{app:deriv}. In this form the spin weight $s$ couples like an electric charge to $\Gamma_\mu$, and like a spin to the background curvature through $4s^2\Psi_2$. Eq.~\eqref{eq:gauged} is the starting point of the worldline description of Section~\ref{sec:worldline}.

\section{The worldline representation of the Teukolsky equation}\label{sec:worldline}

Before going on, it is worth to say what changes with respect to Teukolsky's own treatment, which most of the work on black-hole scattering has followed. There, one separates the variables and, for each partial wave, solves the resulting radial equation as a boundary-value problem, purely ingoing at the horizon, and reads the S-matrix from its amplitudes at infinity. The result is exact, but it is a single complex number, which does not say which part of it is the Newtonian bending, which the frame dragging, and which the horizon or the photon sphere. We keep the equation, the boundary conditions and the S-matrix as they are, and change the representation of the solution: being the Teukolsky operator in the form~\eqref{eq:gauged} the Hamiltonian of a relativistic particle, its Green function is an integral over the proper time of that particle, that is, a sum over its worldlines. The representation leaves the numbers unchanged; neither it is a faster way of computing them, since the MST series converges slowly when its renormalized angular momentum (Section~\ref{sec:exactsol}) is complex. What it gives is a decomposition in which each piece of the physics is attached to a feature of the worldlines (a turning point, a winding, a trapped orbit), and in which each approximation, from the post-Minkowskian expansion to the Bohr--Sommerfeld condition for the Regge poles, is the limit of an exact expression, so that its accuracy can be measured. Notice that the proper time is an auxiliary parameter, not the time $t$ of the observer.

A wave equation can be written as the constraint $\hat{\mathcal H}\psi=0$ of a relativistic particle. The Green function is then the inverse of $\hat{\mathcal H}$, which Fock and Schwinger wrote as an integral over an auxiliary proper time $T$~\cite{Schwinger1951},
\begin{equation}\label{eq:schwinger}
G=\hat{\mathcal H}^{-1}=\ii\int_0^\infty\dd T\,\e^{-\ii T(\hat{\mathcal H}-\ii\delta)} .
\end{equation}
For each eigenvalue $E$ of $\hat{\mathcal H}$ the integral over $T$ converges only if $E$ has a small negative imaginary part, and then it gives $1/(E-\ii\delta)$, with $\delta$ a positive infinitesimal. Since the physical states have $E=0$, the $-\ii\delta$ is a choice of how to go around the pole, that is, of boundary conditions. In flat space, for a mode of frequency $\omega>0$, $1/(\hat{\bm p}^2-\omega^2-\ii\delta)$ gives outgoing waves $\e^{\ii\omega r}/r$ at infinity (Feynman's prescription, which for positive frequency is the retarded one). On a black hole a constant $-\ii\delta$ is not enough, because near the horizon it is negligible against the terms of $\hat{\mathcal H}$ that grow as $1/\Delta$. We define the prescription as $\omega\to\omega+\ii\delta$ in each mode $\e^{-\ii\omega t}$, which for $\omega>0$ gives the retarded Green function: with it $\e^{\ii\omega r_*}$ decays at infinity and $\e^{-\ii kr_*}$ at the horizon (the tortoise coordinate $r_*$ and the horizon frequency $k$ are defined in Section~\ref{sec:radial}), so that the kernel contains only waves that go out at infinity and fall in at the horizon. The changes of clock used below multiply $\hat{\mathcal H}$ by a positive function and do not alter this.

Writing $\nabla_\mu=\ii\hat p_\mu$ in Eq.~\eqref{eq:gauged}, the Teukolsky equation is $\hat{\mathcal H}_s\psi=0$ with
\begin{equation}\label{eq:Hs}
\hat{\mathcal H}_s=g^{\mu\nu}\big(\hat p_\mu-\ii s\Gamma_\mu\big)\big(\hat p_\nu-\ii s\Gamma_\nu\big)-4s^2\Psi_2
\end{equation}
(with the covariant ordering of Eq.~\eqref{eq:gauged}), and by Eq.~\eqref{eq:TkSigma}
\begin{equation}\label{eq:HTk}
\Sigma\,\hat{\mathcal H}_s=\Tk .
\end{equation}
This is the Hamiltonian of a particle of charge $s$ in the complex electromagnetic-like potential $\ii\Gamma_\mu$, plus a coupling $-4s^2\Psi_2$ of the spin to the curvature.
The connection $\Gamma_\mu$ is complex because $\psi$ depends on the choice of null tetrad, which can be changed both by a rotation of $m$, $m\to\e^{\ii\vartheta}m$, which multiplies $\psi$ by a phase, and by a boost, which rescales $l$ and $n$ by inverse real factors and multiplies $\psi$ by a real factor. The first gives a real potential, the monopole $\ii s\Gamma_\phi\simeq-s\cos\theta$, and phases along the worldlines; the second gives an imaginary one, such as the pure-gauge $\Gamma_r=\partial_r\ln\Delta^{1/2}$ and the Coulomb tail $\Gamma_t\simeq1/r$, and real weights (Eqs.~\eqref{eq:Gammalow} and~\eqref{eq:Gammalarge} below). $\hat{\mathcal H}_s$ is therefore not Hermitian for $s\neq0$, and the weight of a worldline is not a pure phase; Eq.~\eqref{eq:schwinger} is nonetheless an exact representation of $\hat{\mathcal H}_s^{-1}$, and the S-matrix that obeys the energy balance is recovered after the conversion of Section~\ref{sec:special}, which removes the boost weight of $\psi_4$.

Inserting complete sets of position and momentum eigenstates at many intermediate times in $\e^{-\ii T\hat{\mathcal H}_s}$ gives the Green function of the Teukolsky equation as a phase-space path integral,
\begin{equation}\label{eq:Gpath}
G(x,x')=\ii\int_0^\infty\dd T\int_{x(0)=x'}^{x(T)=x}\mathcal Dx\,\mathcal Dp\ \exp\Big\{\ii\int_0^T\dd T'\,\big[p_\mu\dot x^\mu-\mathcal H_s(x,p)\big]\Big\}.
\end{equation}
The kernel $\e^{-\ii T\hat{\mathcal H}_s}$ is the sum over the paths $x(T')$ of the particle, its worldlines, that go from $x'$ to $x$ in proper time $T$, and the integral over $T$ puts them on the energy shell. Here a dot is a derivative with respect to $T'$ and $\mathcal H_s(x,p)$ is the classical function~\eqref{eq:Hs}. The path integral is defined by the operator $\hat{\mathcal H}_s$ with the covariant ordering of Eq.~\eqref{eq:gauged}: a discretization of the curved-space measure has to be supplemented by the counterterm that reproduces this ordering, which in DeWitt's covariant construction is a multiple of the scalar curvature~\cite{DeWitt1957} and vanishes for the Kerr metric, while a time slicing with Weyl ordering needs in addition a non-covariant term quadratic in the Christoffel symbols~\cite{Bastianelli1998}. Nothing below depends on this choice, because from Eq.~\eqref{eq:mino} on we work with the operator itself. Equation~\eqref{eq:Gpath} holds for any $s$ and any frequency, before any separation of variables. The solution of the Teukolsky equation with a source is the integral of $G(x,x')$ times the source over $\dd^4x'\sqrt{-g}$, and a scattered plane wave is obtained by sending the source to infinity.

The momentum integrals in Eq.~\eqref{eq:Gpath} are Gaussian, because $\mathcal H_s$ is quadratic in $p$ up to a linear term, which is removed by completing the square. With the velocity $\dot x^\mu=\partial \mathcal H_s/\partial p_\mu=2g^{\mu\nu}(p_\nu-\ii s\Gamma_\nu)$, that is $p_\mu=\frac12g_{\mu\nu}\dot x^\nu+\ii s\Gamma_\mu$, the Lagrangian is
\begin{equation}\label{eq:Lag}
\mathcal L_s=p_\mu\dot x^\mu-\mathcal H_s=\frac14\,g_{\mu\nu}\dot x^\mu\dot x^\nu+\ii s\,\Gamma_\mu\dot x^\mu+4s^2\Psi_2 ,
\end{equation}
so that each worldline is weighted by $\e^{\ii\int \mathcal L_s\dd T'}$: the first term is the action of a free particle on the Kerr background, the second the coupling of the charge to the connection, the third the spin--curvature coupling.

The components of $\Gamma_\mu$ show what the charge does. Lowering the indices of Eq.~\eqref{eq:Gamma} with the metric~\eqref{eq:kerr} (Appendix~\ref{app:deriv}),
\begin{equation}\label{eq:Gammalow}
\begin{gathered}
\Gamma_t=-\rho+\frac{2Mr\rho}{\Sigma}-M\rho^2,\qquad \Gamma_r=\frac{r-M}{\Delta},\qquad\Gamma_\theta=0,\\
\Gamma_\phi=\ii\cos\theta-a\sin^2\theta\Big(\rho+\frac{2Mr\rho}{\Sigma}-M\rho^2\Big).
\end{gathered}
\end{equation}
The radial component is a pure gauge, $\Gamma_r=\partial_r\ln\Delta^{1/2}$, removed by $\psi\to\Delta^{-s/2}\psi$: along any worldline it contributes $\exp(\ii\int\ii s\Gamma_r\dd r)=[\Delta(r')/\Delta(r)]^{s/2}$. The other two are, at large $r$, where $\rho\simeq-1/r$,
\begin{equation}\label{eq:Gammalarge}
\Gamma_t=\frac1r+\frac{-3M+\ii a\cos\theta}{r^2}+\mathcal O(r^{-3}),\qquad \Gamma_\phi=\ii\cos\theta+\frac{a\sin^2\theta}{r}+\mathcal O(r^{-2}).
\end{equation}
At large $r$ the angular component tends to $\Gamma_\phi\to\ii\cos\theta$, so that the charge $s$ couples to the real potential $\ii s\Gamma_\phi\to-s\cos\theta$, the vector potential of a magnetic monopole of strength $s$ at the centre of the black hole. Along a worldline it contributes to the weight $\e^{\ii\int\mathcal L_s\dd T'}$ the pure phase $\exp(-\ii s\int\cos\theta\,\dd\phi)$, the geometric (Berry) phase of a field of spin weight $s$ transported around the black hole; in the Hamiltonian $\hat{\mathcal H}_s$ it shifts the azimuthal momentum, $m\to m+s\cos\theta$, so that the centrifugal term $m^2/\sin^2\theta$ becomes $(m+s\cos\theta)^2/\sin^2\theta$, which is why the angular solutions are spin-weighted harmonics. The term $\Gamma_t\to1/r$ is a Coulomb potential, with an imaginary coupling $\ii s$: it will appear in Section~\ref{sec:exact} as an imaginary shift of the Newtonian strength of the gravitational field.

The stationary points of the path integral~\eqref{eq:Gpath} are the classical worldlines~\cite{Braga2024}. They dominate it when its exponent is multiplied by a large parameter, and this parameter is the frequency. For a mode of frequency $\omega$, $p_t=-\omega$, and with the rescaled momentum and proper time, $p_\mu=\omega\,\mathsf p_\mu$ and $T'=\mathsf T/\omega$, the exponent becomes
\begin{equation}
\ii\!\int\!\dd T'\,\big[p_\mu\dot x^\mu-\mathcal H_s\big]=\ii\,\omega\!\int\!\dd\mathsf T\,\Big[\mathsf p_\mu\frac{\dd x^\mu}{\dd\mathsf T}-g^{\mu\nu}\mathsf p_\mu\mathsf p_\nu\Big]-2s\!\int\!\dd\mathsf T\,\Gamma^\nu\mathsf p_\nu+\mathcal O\big(\omega^{-1}\big),
\end{equation}
so that $1/\omega$ plays the role of $\hbar$. Stationarity in $x$ gives the Euler--Lagrange equations of Eq.~\eqref{eq:Lag}, and stationarity in the proper time $T$ gives the constraint $\mathcal H_s=0$ (Appendix~\ref{app:deriv}):
\begin{equation}\label{eq:EL}
\begin{gathered}
\ddot x^\mu+\Gamma^\mu_{\ \alpha\beta}\dot x^\alpha\dot x^\beta=2\ii s\,F^\mu_{\ \nu}\,\dot x^\nu+8s^2\,\nabla^\mu\Psi_2,\qquad F_{\mu\nu}=\partial_\mu\Gamma_\nu-\partial_\nu\Gamma_\mu,\\
g_{\mu\nu}\dot x^\mu\dot x^\nu=16\,s^2\,\Psi_2 ,
\end{gathered}
\end{equation}
with $\Gamma^\mu_{\ \alpha\beta}$ the Christoffel symbols. For $s=0$ the classical worldlines are the null geodesics of Kerr, the rays of geometric optics. For $s\neq0$ they are pushed by a complex Lorentz force and by the gradient of the tidal field, their squared mass, the term $-4s^2\Psi_2$ of Eq.~\eqref{eq:Hs}, is complex and falls off as $r^{-3}$, and, $\Gamma_\mu$ being complex, they are complex paths.
The complex force is in good part an effect of the frame, like the centrifugal force in polar coordinates: it appears because the wave is described by its components in a frame that rotates and stretches from point to point. Complex stationary points are not unusual in oscillatory integrals~\cite{FeldbruggeJowPen2023}: examples are the complex rays that describe the field in shadows and beyond caustics, the tunnelling paths of quantum mechanics, the complex turning points that give the Regge poles in Section~\ref{sec:images}, and the region inside the turning point $z_t$ of Section~\ref{sec:exact}, where the wave is evanescent.
The rescaled exponent shows that these terms do not grow with $\omega$: at high frequency, $M\omega\gg1$, the stationary worldlines are again null geodesics, and the spin enters at the next order through the factor $\exp(-s\int\Gamma_\mu\dd x^\mu)$ accumulated along them. In the regime $M\omega\sim1$ of this paper the frequency is not large, and the stationary points serve to interpret the exact solution rather than to approximate it.

Two constants of motion follow from the symmetries. Since $\mathcal H_s$ does not depend on $t$ and $\phi$, Hamilton's equations give $\dot p_t=\dot p_\phi=0$: the canonical momenta $p_t=-\omega$ and $p_\phi=m$, the frequency and the azimuthal number of the wave, are conserved, and in Eq.~\eqref{eq:Gpath} the dependence on $t-t'$ and $\phi-\phi'$ can be Fourier transformed away. The remaining problem in $(r,\theta)$ is still not Gaussian: $g^{\mu\nu}$, $\Gamma_\mu$ and $\Psi_2$ are non-polynomial functions of $r$ and $\theta$, and at the horizon, where $g^{rr}=\Delta/\Sigma$ vanishes, the evolution is singular.

What makes it tractable is a third, hidden, symmetry, which in the worldline language is a freedom in the choice of the clock. Since $\Sigma>0$ outside the horizon, the constraint $\hat{\mathcal H}_s\psi=0$ is equivalent to $\Sigma\hat{\mathcal H}_s\psi=0$, and with Eq.~\eqref{eq:HTk}
\begin{equation}\label{eq:mino}
G=\hat{\mathcal H}_s^{-1}=\big(\Sigma^{-1}\,\Sigma\hat{\mathcal H}_s\big)^{-1}=\big(\Sigma\hat{\mathcal H}_s\big)^{-1}\Sigma=\Tk^{-1}\,\Sigma,\qquad
\Tk^{-1}=\ii\int_0^\infty\dd\tilde T\,\e^{-\ii\tilde T(\Tk-\ii\delta)} .
\end{equation}
Classically, the evolution generated by $\Sigma \mathcal H_s$ has $\dd x^\mu/\dd\tilde T=\Sigma\,\partial \mathcal H_s/\partial p_\mu$ on the constraint surface, so that the new proper time is related to the old one by $\dd T=\Sigma\,\dd\tilde T$: it is the time introduced by Mino for the geodesics of Kerr~\cite{Mino2003}.
The Mino clock removes the factor $1/\Sigma$ that couples $r$ and $\theta$; it is a change of the worldline clock of the same kind as the one of Duru and Kleinert~\cite{DuruKleinert1979}, which Section~\ref{sec:exact} applies to the radial worldline alone.

With this clock the Hamiltonian is the Teukolsky operator itself, and reading Eq.~\eqref{eq:teuk} term by term it is the sum of an operator that acts only on $(r,\partial_r)$ and one that acts only on $(\theta,\partial_\theta)$, both containing $\partial_t$ and $\partial_\phi$:
\begin{equation}\label{eq:Tsplit}
\begin{aligned}
\Tk&=\mathcal T_r+\mathcal T_\theta,\\
\mathcal T_r&=\frac{(r^2+a^2)^2}{\Delta}\,\partial_t^2+\frac{4Mar}{\Delta}\,\partial_t\partial_\phi+\frac{a^2}{\Delta}\,\partial_\phi^2-\Delta^{-s}\partial_r\big(\Delta^{s+1}\partial_r\big)\\
&\quad-\frac{2sa(r-M)}{\Delta}\,\partial_\phi-2s\Big[\frac{M(r^2-a^2)}{\Delta}-r\Big]\partial_t,\\
\mathcal T_\theta&=-a^2\sin^2\theta\,\partial_t^2-\frac{1}{\sin^2\theta}\,\partial_\phi^2-\frac{1}{\sin\theta}\partial_\theta\big(\sin\theta\,\partial_\theta\big)-\frac{2\ii s\cos\theta}{\sin^2\theta}\,\partial_\phi+2\ii sa\cos\theta\,\partial_t+s^2\cot^2\theta-s .
\end{aligned}
\end{equation}
The coefficients do not depend on $t$ and $\phi$, so $\partial_t$ and $\partial_\phi$ commute with everything, and $\mathcal T_r$ and $\mathcal T_\theta$ commute with each other. The Mino-time evolution therefore factorizes exactly,
\begin{equation}\label{eq:factorize}
\e^{-\ii\tilde T\Tk}=\e^{-\ii\tilde T\mathcal T_r}\,\e^{-\ii\tilde T\mathcal T_\theta}:
\end{equation}
in Mino time the radial and the polar motion of the worldline are independent. This is the separation of variables of the Teukolsky equation, obtained here as a property of the worldline evolution. Classically, it means that on each worldline $\mathcal T_\theta$, evaluated on the classical momenta, is conserved: it is the Carter constant~\cite{Carter1968}, generalized to a particle with the complex charge $s$.

\section{The separated problem: angular and radial equations}\label{sec:radial}

On a mode of frequency $\omega$ and azimuthal number $m$, $\partial_t\to-\ii\omega$ and $\partial_\phi\to\ii m$, and by Eq.~\eqref{eq:factorize} the solutions are products,
\begin{equation}\label{eq:sep}
\psi=\e^{-\ii\omega t+\ii m\phi}\,R(r)\,{}_sS_{\ell m}(\theta).
\end{equation}
The angular operator of Eq.~\eqref{eq:Tsplit} becomes
\begin{equation}\label{eq:Ttheta}
\mathcal T_\theta=-\frac{1}{\sin\theta}\frac{\dd}{\dd\theta}\Big(\sin\theta\frac{\dd}{\dd\theta}\Big)+a^2\omega^2\sin^2\theta+\frac{(m+s\cos\theta)^2}{\sin^2\theta}+2a\omega s\cos\theta-s ,
\end{equation}
and the angular function is the spin-weighted spheroidal harmonic, the solution of
\begin{equation}\label{eq:angular}
\mathcal T_\theta\,{}_sS_{\ell m}=(\Lambda+2am\omega)\,{}_sS_{\ell m}
\end{equation}
that is regular at both poles. This happens only for a discrete set of values of the separation constant, labelled by $\ell\ge\max(|m|,|s|)$, which for $a\omega=0$ reduce to those of the spin-weighted spherical harmonics~\cite{Goldberg1967,Teukolsky1973,BertiCardosoCasals2006}. The radial operator becomes, up to the same separation constant, the radial Teukolsky operator $\Dr$ of Eq.~\eqref{eq:radial} below (Appendix~\ref{app:deriv}). On each spheroidal harmonic the angular evolution in Mino time is then a pure phase, which cancels against the same phase in the radial evolution, and the Mino-time integral~\eqref{eq:mino} leaves the Green function of $\Dr$. The four-dimensional Green function is thus the familiar sum over frequencies and spheroidal harmonics of radial Green functions~\cite{Teukolsky1973,SasakiTagoshi2003}, obtained here from the factorization of the worldline evolution. What remains is the radial equation, $\Dr R=0$,
\begin{equation}\label{eq:radial}
\Delta^{-s}\frac{\dd}{\dd r}\Big(\Delta^{s+1}\frac{\dd R}{\dd r}\Big)+\Big[\frac{K^2-2\ii s(r-M)K}{\Delta}+4\ii s\omega r-\Lambda\Big]R=0,\qquad K=(r^2+a^2)\omega-am ,
\end{equation}
which has a regular singular point at each horizon, $r=r_\pm$, and an irregular one at $r=\infty$. Its physical content is clearest as a one-dimensional Schr\"odinger equation in the tortoise coordinate
\begin{equation}\label{eq:rstar}
\frac{\dd r_*}{\dd r}=\frac{r^2+a^2}{\Delta},\qquad r_*=r+\frac{2Mr_+}{r_+-r_-}\ln\frac{r-r_+}{2M}-\frac{2Mr_-}{r_+-r_-}\ln\frac{r-r_-}{2M},
\end{equation}
which runs from $-\infty$ at the horizon to $+\infty$. With
\begin{equation}\label{eq:udef}
R(r)=\frac{u(r)}{\Delta^{s/2}\sqrt{r^2+a^2}}
\end{equation}
the first derivative drops out, and the radial equation becomes (Appendix~\ref{app:deriv})
\begin{equation}\label{eq:uschr}
\frac{\dd^2u}{\dd r_*^2}+\Big[\omega_{\rm eff}^2(r)-V_s(r)\Big]u=0\,,
\end{equation}
with
\begin{equation}\label{eq:omegaeff}
\omega_{\rm eff}(r)=\frac{K}{r^2+a^2}=\omega-m\,\frac{a}{r^2+a^2},\qquad
V_s(r)=\frac{2\ii s(r-M)K-\Delta\,(4\ii s\omega r-\Lambda)}{(r^2+a^2)^2}+\mathcal G_s^2+\frac{\dd \mathcal G_s}{\dd r_*}\,,
\end{equation}
where $\mathcal G_s=s(r-M)/(r^2+a^2)+r\Delta/(r^2+a^2)^2$ is the logarithmic derivative with respect to $r_*$ of the prefactor of Eq.~\eqref{eq:udef}. The split of the bracket into $\omega_{\rm eff}^2$, which plays the role of the energy, and $V_s$, which plays the role of the potential, is a choice, made because the two pieces have a transparent meaning and simple limits.

The effective frequency~\eqref{eq:omegaeff} is $\omega_{\rm eff}=\omega-m\,\Omega_l(r)$, with $\Omega_l=l^\phi/l^t=a/(r^2+a^2)$ the angular velocity of the principal null rays~\eqref{eq:tetrad}: frame dragging makes the ``radial'' rays rotate, and $\omega_{\rm eff}$ is the frequency of the mode in their frame, a rotational Doppler shift due to the spin of the black hole alone ($\omega_{\rm eff}=\omega$ for $a=0$). It interpolates between
\begin{equation}\label{eq:omegalimits}
\omega_{\rm eff}(r)\ \xrightarrow{\ r\to\infty\ }\ \omega,\qquad
\omega_{\rm eff}(r_+)=\omega-m\,\frac{a}{2Mr_+}=\omega-m\Omega_H\equiv k,\qquad \Omega_H=\frac{a}{2Mr_+},
\end{equation}
using $r_+^2+a^2=2Mr_+$, where $\Omega_H$ is the angular velocity of the horizon. For $s=0$ the potential vanishes at both ends, so that $u\simeq\e^{\pm\ii\omega r_*}$ at infinity and $u\simeq\e^{\pm\ii kr_*}$ at the horizon: $k$ is the frequency that sets the boundary condition there. It is the frequency measured by an observer co-rotating with the horizon, that is, along its null generator $\partial_t+\Omega_H\partial_\phi$. Its sign decides the energy flow through the horizon (Section~\ref{sec:special}): absorption for $k>0$, superradiance for $0<\omega<m\Omega_H$.

For $s\neq0$ the potential $V_s$ is complex and does not vanish at the ends, but its limits are simple. At the horizon $\mathcal G_s\to s\kappa_H$, with $\kappa_H=(r_+-r_-)/[2(r_+^2+a^2)]$ the surface gravity of the black hole, and the bracket of Eq.~\eqref{eq:uschr} tends to $(k-\ii s\kappa_H)^2$, so that, with $\e^{-s\kappa_Hr_*}\propto\Delta^{-s/2}$, $R\simeq\Delta^{-s}\e^{-\ii kr_*}$ or $\e^{+\ii kr_*}$: the frequency at the horizon is still $k$, and the spin weight only adds the factor $\Delta^{-s}$. At infinity the bracket is $\omega^2+2\ii s\omega/r+\mathcal O(r^{-2})$, and the solutions are $u\propto r^{\mp s}\e^{\pm\ii\omega r_*}$. Altogether,
\begin{equation}\label{eq:asympt}
R\sim\begin{cases}\Delta^{-s}\,\e^{-\ii kr_*}\ \ \text{or}\ \ \e^{+\ii kr_*}, & r\to r_+,\\[3pt]
r^{-1}\,\e^{-\ii\omega r_*}\ \ \text{or}\ \ r^{-1-2s}\,\e^{+\ii\omega r_*}, & r\to\infty.\end{cases}
\end{equation}
With the time dependence $\e^{-\ii\omega t}$, $\e^{-\ii\omega r_*}$ is a wave moving inwards and $\e^{+\ii\omega r_*}$ a wave moving outwards. The term $4\ii s\omega r$ of Eq.~\eqref{eq:radial} is what makes the two powers at infinity differ, $r^{-1}$ against $r^{-1-2s}=r^3$ for $s=-2$, in agreement with the peeling argument given after Eq.~\eqref{eq:psidef}.

Nothing can come out of the horizon, so the physical solution is purely ingoing at $r_+$. This defines, up to normalization, the \emph{ingoing solution} $\Rin$, and its behaviour at the two ends defines three complex amplitudes:
\begin{equation}\label{eq:Rin}
\Rin(r)\to\begin{cases}\Btr\,\Delta^{-s}\,\e^{-\ii kr_*}, & r\to r_+,\\[3pt]
\Binc\,r^{-1}\,\e^{-\ii\omega r_*}+\Bref\,r^{-1-2s}\,\e^{+\ii\omega r_*}, & r\to\infty.\end{cases}
\end{equation}
$\Binc$ is the amplitude of the wave sent in from infinity (incident), $\Bref$ the amplitude of the part scattered back to infinity (reflected), and $\Btr$ the amplitude of the part that crosses the horizon (transmitted). Since the equation is linear, only the ratios $\Bref/\Binc$ and $\Btr/\Binc$ are physical. A source near the black hole requires in addition the solution that is purely outgoing at infinity, which is not needed here. The problem is now to find $\Rin$ and its three amplitudes, for generic $s$.

\section{The radial problem in proper time}\label{sec:exact}

The radial equation is a one-dimensional problem, and its Schr\"odinger form~\eqref{eq:uschr} could be given a proper-time representation directly, as the constraint of a particle of energy $\omega_{\rm eff}^2$ moving in $r_*$ in the potential $V_s$, see ref.~\cite{Braga2024}. That representation is exact, but its kernel is not known in closed form: the potential is not of a solvable type, and the solutions oscillate with frequency $k$ at the horizon and $\omega$ at infinity, so that no single change of variables makes the evolution Gaussian everywhere. We proceed instead in two steps: we first solve exactly in proper time the part of the radial problem that dominates far from the black hole, which is a Coulomb problem, and then write the exact solution as a convergent sum of these Coulomb worldlines.

\subsection{The far zone: a Kepler--Coulomb worldline}
At large $r$ it is convenient to factor out of the radial function the power $r^{-1-s}$, which lies halfway between the ingoing and the outgoing behaviours of Eq.~\eqref{eq:asympt}. Writing $R(r)=r^{-1-s}\,y(r)$ and expanding the radial equation~\eqref{eq:radial} in powers of $1/r$, the first derivative of $y$ drops out at leading order and we find (Appendix~\ref{app:deriv})
\begin{equation}\label{eq:farzone}
y''+\Big[\omega^2+\frac{2\omega(\varepsilon+\ii s)}{r}-\frac{\Lambda+s(s+1)}{r^2}+\dots\Big]y=0,\qquad \varepsilon\equiv2M\omega ,
\end{equation}
where the dots stand for corrections of order $r^{-2}$ that depend on the mass and the spin of the black hole, and for higher orders. The parameter $\varepsilon$ measures the strength of the lens, and is related to the dimensionless frequency commonly used in lensing by $w=4M\omega=2\varepsilon$. The term proportional to $1/r$ has a simple origin in the worldline Hamiltonian~\eqref{eq:Hs}: for a mode of frequency $\omega$, the time part of the Hamiltonian contains both the Newtonian attraction of the mass and the coupling of the charge $s$ to the Coulomb tail of the connection, Eq.~\eqref{eq:Gammalarge}. Together they produce a Coulomb potential whose strength is shifted by the spin weight of the wave, $\varepsilon\to\varepsilon+\ii s$, so that the Sommerfeld parameter of the problem is
\begin{equation}\label{eq:eta}
\eta=-\varepsilon-\ii s .
\end{equation}
Far from the black hole the radial problem is therefore a Coulomb problem with this parameter, and, as we shall see, every term of the exact solution is a Coulomb wave with the same $\eta$. In the variable $z=\omega r$ the Coulomb equation for a wave of angular momentum $L$ reads
\begin{equation}\label{eq:coulomb}
\Big[\frac{\dd^2}{\dd z^2}+1-\frac{2\eta}{z}-\frac{L(L+1)}{z^2}\Big]y=0 ,
\end{equation}
where at this order $L(L+1)=\Lambda+s(s+1)$, that is $L=\ell$ for a non-rotating black hole.

The proper-time representation of Eq.~\eqref{eq:coulomb} is not Gaussian, because of the $1/z$ potential. The way out is the change of clock of Duru and Kleinert~\cite{DuruKleinert1979,PaperI}: multiplying the equation by $z$ does not change its solutions, but it amounts to measuring proper time with a clock that runs at the rate $z$. With the radial part of the Kustaanheimo--Stiefel map~\cite{KS1965}, $z=\xi^2$, and the rescaling $y=\xi^{1/2}\tilde y$, the Coulomb operator becomes (Appendix~\ref{app:deriv})
\begin{equation}\label{eq:DK}
\begin{gathered}
4\xi^{3/2}\Big[-\frac{\dd^2}{\dd z^2}+\frac{L(L+1)}{z^2}+\frac{2\eta}{z}-1\Big]\xi^{1/2}=\mathcal H_{\rm osc}+8\eta,\\
\mathcal H_{\rm osc}=-\frac{\dd^2}{\dd\xi^2}+\frac{\beta^2-\frac14}{\xi^2}-4\xi^2,\qquad \beta=2L+1 .
\end{gathered}
\end{equation}
The strength of the Coulomb field has become an energy, and the new Hamiltonian is that of an inverted radial oscillator, whose proper-time kernel is Gaussian and known in closed form~\cite{Kleinert2009}. Integrating this kernel over the Duru--Kleinert time $T_{\rm DK}$ gives the Coulomb Green function of refs.~\cite{HostlerPratt1963,Hostler1964,Schwinger1964}. Compared with ref.~\cite{PaperI}, the only differences are that we work with one partial wave at a time, that the Sommerfeld parameter~\eqref{eq:eta} is complex, and that the angular momentum need not be an integer, none of which changes the derivation.
The solutions of the Coulomb equation follow by letting one end of the worldline approach the Kepler centre. In this limit the kernel factorizes into a power of the initial point times a function of the final one, and that function solves the homogeneous equation.
Writing $\tau=4T_{\rm DK}$, every solution of Eq.~\eqref{eq:coulomb} is built from a single worldline amplitude,
\begin{equation}\label{eq:amp}
\mathcal A_L(\tau;z)=\sinh^{-2L-2}\!\tau\ \exp\big(\ii z\coth\tau-2\ii\eta\tau\big),
\end{equation}
integrated along different contours in the complex plane of the proper time. Each factor has a clear meaning: the exponential of $\ii z\coth\tau$ is the classical action of the oscillator worldline that goes from the centre to the point $z$, the exponential of $-2\ii\eta\tau$ is the energy term, and the power of $\sinh\tau$ contains the fluctuation determinant together with the centrifugal barrier. The amplitude is singular at $\tau=0,\ii\pi,2\ii\pi,\dots$, the instants at which the worldline sits at the Kepler centre, and it repeats itself, up to a constant factor, when $\tau$ is shifted by $\ii\pi$, half a period of the oscillator.

Integrating the amplitude from the centre to infinity gives the outgoing Coulomb wave, while integrating it from infinity to the centre gives the incoming one. Writing both as integrals over positive proper time (Appendix~\ref{app:deriv}),
\begin{equation}\label{eq:Opm}
\begin{split}
O^\pm_L(\eta,z)&=\int_0^\infty\dd\tau\,\sinh^{-2L-2}\!\tau\,\e^{\pm\ii z\coth\tau\mp2\ii\eta\tau}\\
&=2^{2L+1}\,\Gamma(L+1\pm\ii\eta)\,\e^{\pm\ii z}\,U(L+1\pm\ii\eta,\,2L+2,\,\mp2\ii z),
\end{split}
\end{equation}
where $U$ is Tricomi's confluent hypergeometric function, and the contour leaves the origin slightly below the real axis for the outgoing wave and slightly above it for the incoming one, as prescribed by the $\ii\delta$ of Eq.~\eqref{eq:schwinger}. At large distance these functions behave as outgoing and incoming spherical waves carrying the logarithmic Coulomb phase. In words, the outgoing wave is the sum of the worldlines that leave the centre, and the incoming wave the sum of those that arrive there.

The solution that is regular at the centre is the Coulomb function
\begin{equation}\label{eq:FL}
F_L(\eta,z)=\e^{-\ii z}\,2^L z^{L+1}\,\frac{\Gamma(L+1-\ii\eta)}{\Gamma(2L+2)}\,\hF(L+1-\ii\eta;\,2L+2;\,2\ii z),
\end{equation}
with $\hF$ Kummer's function. It is obtained by integrating the same amplitude along a line parallel to the real axis that passes halfway between the singular points $0$ and $\ii\pi$, without touching either of them. Parametrizing this line by a real variable $v$, so that $\tau=v+\ii\pi/2$, we find
\begin{equation}\label{eq:Fline}
F_L(\eta,z)=\frac{(z/2)^{L+1}}{\Gamma(L+1+\ii\eta)}\int_{-\infty}^{\infty}\dd v\ \cosh^{-2L-2}\!v\ \exp\big(\ii z\tanh v-2\ii\eta v\big),
\end{equation}
which, after a change of variable, reproduces the standard integral representation of the Coulomb function~\cite{NIST}. Deforming the line of integration upwards onto the two half-lines that start at the singular point $\ii\pi$ splits the regular solution into an incoming and an outgoing piece (the complete derivation can be found in Appendix~\ref{app:deriv})
\begin{equation}\label{eq:Fsplit}
F_L(\eta,z)=\frac{(z/2)^{L+1}\,\e^{\pi\eta}}{\Gamma(L+1+\ii\eta)}\Big[\e^{\ii\pi(L+1)}\,O^-_L(\eta,z)+\e^{-\ii\pi(L+1)}\,O^+_L(\eta,z)\Big].
\end{equation}
The regular solution is therefore made of the worldlines that come in from infinity and of those that go back out to infinity, joined at the Kepler centre after a shift of half a period in imaginary proper time; the joining phase comes from the power of $\sinh\tau$ in the amplitude, and the factor $\e^{\pi\eta}$ in front from its energy term. The same energy term has a direct lensing meaning. For $L=0$ it fixes, together with the Gamma function, the amplitude of the regular solution at the Kepler centre, whose squared modulus is the Sommerfeld factor $\e^{-\pi\eta}|\Gamma(1+\ii\eta)|^2=2\pi\eta/(\e^{2\pi\eta}-1)$~\cite{Sommerfeld1931}. For $s=0$, where $\eta=-\varepsilon$ and $w=2\varepsilon$, this is $\pi w/(1-\e^{-\pi w})$, the magnification of a point lens on the optical axis in wave optics~\cite{Nakamura1998,TakahashiNakamura2003}. These representations hold for complex $\eta$ and for non-integer, and even complex, angular momentum, the integral~\eqref{eq:Fline} being continued analytically in $L$ where it does not converge.

The behaviour of Eq.~\eqref{eq:Fsplit} at large distance gives the ratio between the outgoing and the incoming amplitude of a single Coulomb worldline (Appendix~\ref{app:deriv}). Normalizing it so that it equals one for a free wave, we obtain the S-matrix of one worldline,
\begin{equation}\label{eq:S1}
S^{(L)}=\e^{\ii\pi(\ell-L)}\,\frac{\Gamma(L+1+\ii\eta)}{\Gamma(L+1-\ii\eta)}\qquad\xrightarrow{\ s=0\ }\qquad \e^{\ii\pi(\ell-L)}\,\frac{\Gamma(L+1-\ii\varepsilon)}{\Gamma(L+1+\ii\varepsilon)} .
\end{equation}
When $L$ equals $\ell$ this is the Coulomb S-matrix~\cite{Gordon1928} of a point mass, which contains the logarithmic Shapiro delay and the Newtonian bending of the wave. The extra phase in front comes entirely from the half-period shift of the contour, and is equal to one when $L=\ell$. The exact solution of Section~\ref{sec:exactsol} has a non-integer angular momentum, and this phase then describes the strong-field precession of the orbit.

\begin{figure}[t]
\centering
\includegraphics[width=\textwidth]{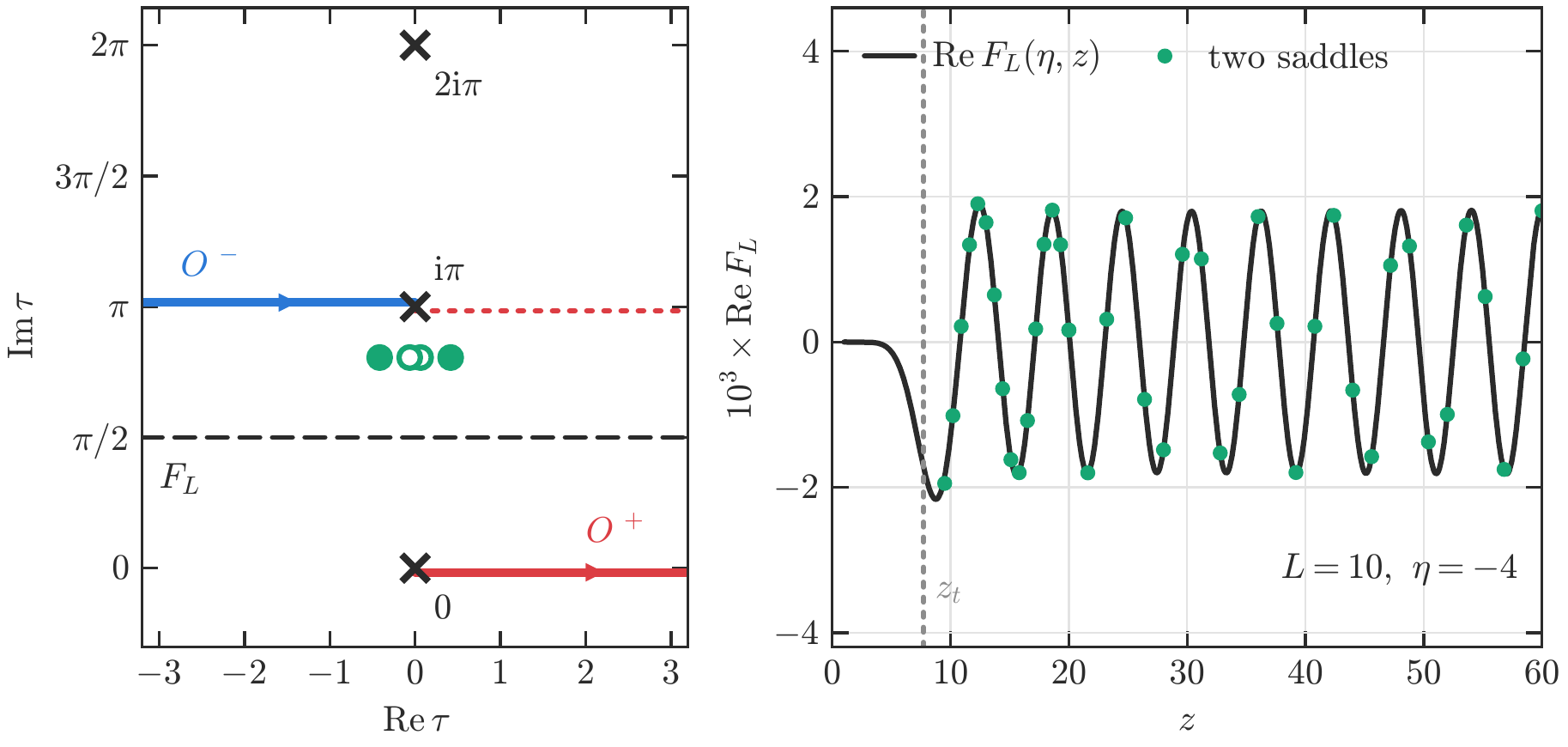}
\caption{\label{fig:contour}Left: the complex proper-time plane of the worldline amplitude~\eqref{eq:amp}. The crosses are the singular points $\tau=0,\ii\pi$, where the worldline is at the Kepler centre. The outgoing wave $O^+$ is the integral along the half-line from $0$ (solid red), the incoming wave $O^-$ along the half-line from $\ii\pi$ to the left (solid blue), and the regular solution $F_L$ along the line ${\rm Im}\,\tau=\pi/2$ (dashed), which is equivalent to the two half-lines from $\ii\pi$ (blue, and dotted red). Dots: the two saddle points~\eqref{eq:saddles} for $L=10$, $\eta=-4$, at $z=12$ (filled; allowed region, two separate saddles) and at $z=7.8$, just outside $z_t$ (open; about to merge). They lie at ${\rm Im}\,\tau\simeq2.53$, above the dashed line, which can be deformed to pass through them. Right: real part of $F_L(\eta,z)$ (line) and of its two-saddle approximation (dots), for $L=10$, $\eta=-4$; the dotted vertical line is the turning point $z_t=7.70$.}
\end{figure}

Finally, for $L\gg1$ and $z\gtrsim L$, that is, for partial waves that pass the lens at many wavelengths, the exponent of the proper-time integral~\eqref{eq:Fline} is large and the integral is dominated by its saddle points, with corrections of relative order $1/L$ as long as the saddles stay apart. This holds at any $M\omega$, since the large parameter is the angular momentum and not $M\omega$; for the low partial waves, where it fails, one needs the exact solution of Section~\ref{sec:exactsol}. The saddles follow from a quadratic equation and lie at
\begin{equation}\label{eq:saddles}
\tanh v_\pm=\pm p(z)+\frac{\ii(L+1)}{z},\qquad p(z)=\sqrt{1-\frac{2\eta}{z}-\frac{(L+1)^2}{z^2}} ,
\end{equation}
where $p$ is the radial momentum of the classical Kepler orbit. Where this orbit is allowed there are two saddles, which are the incoming and the outgoing branches of the classical worldline, and their sum reproduces the oscillating Coulomb function. The two saddles merge where the radial momentum vanishes, at
\begin{equation}\label{eq:zt}
z_t=\eta+\sqrt{\eta^2+(L+1)^2},
\end{equation}
which is the turning point, or pericentre, of the Kepler hyperbola. Inside it the two saddles separate again, along the imaginary direction of the proper time, only one of them contributes, and the solution is evanescent: in the language of proper time, the turning point is where the two worldlines that make up the regular solution coalesce. This is the structure that Picard--Lefschetz theory describes for oscillatory integrals in general~\cite{FeldbruggePenTurok2023,FeldbruggeJowPen2023}: the turning point is a fold caustic, at which two saddles merge and beyond which a single one is relevant. The splitting~\eqref{eq:Fsplit}, in which the contour is pushed onto the singular point $\tau=\ii\pi$ and ends there on both sides, without crossing it, is reminiscent of the singularity crossings that organize the real-time description of tunnelling in ref.~\cite{FeldbruggeJowPen2023}. Figure~\ref{fig:contour} shows the contours, the saddles and the accuracy of the two-saddle approximation, which for $L=10$ and $\eta=-4$ reproduces the Coulomb function to $2\%$ at $z=12$ and to $0.5\%$ farther out. The residual is the $1/L$ correction to the Gaussian approximation, and the approximation fails, as it must, near the turning point, where a uniform (Airy) treatment is needed.

\subsection{The exact radial solution as a sum of worldlines}\label{sec:exactsol}
The Coulomb equation~\eqref{eq:coulomb} is only the leading part of the radial Teukolsky equation at large $r$. The next terms, of relative order $M/r$, modify the centrifugal barrier: in an expansion in $\varepsilon$, the barrier $\ell(\ell+1)/z^2$ acquires a correction of order $\varepsilon^2/z^2$, and further terms couple a Coulomb wave of angular momentum $L$ to the waves $L\pm1$. Mano, Suzuki and Takasugi (MST)~\cite{MST1996,SasakiTagoshi2003} showed how to resum all of this. One expands the solution in Coulomb waves whose angular momenta are $\nu+n$, $n\in\mathbb Z$, where $\nu$, the renormalized angular momentum, is not an integer. The expansion coefficients $f_n$ obey a three-term recurrence, and $\nu$ is fixed by the requirement that the series converge in both directions, $n\to+\infty$ and $n\to-\infty$. At large $\ell$, $\nu\to\ell$, and
\begin{equation}\label{eq:nularge}
\nu-\ell=-\frac{15}{8}\,\frac{\varepsilon^2}{2\ell+1}+\frac54\,\frac{\varepsilon^2\,a\omega\,m}{(\ell+\frac12)^3}+\dots
\end{equation}
The first term is the second post-Minkowskian (2PM) correction: inserted in the phase $\e^{\ii\pi(\ell-\nu)}$ of Eq.~\eqref{eq:S1} it gives, with $\ell+\frac12=\omega b$ for a ray of impact parameter $b$, the deflection angle $-15\pi M^2/4b^2$, the second-order bending of light by a mass. The second term is the 2PM spin--orbit coupling. Both coefficients are checked in Table~\ref{tab:pm}.

At low frequency $\nu$ reduces to the angular momentum of the Coulomb equation~\eqref{eq:coulomb}, that is to $\ell$ for a non-rotating black hole, while for the partial waves that reach the top of the potential barrier it becomes complex at high frequency. Far from the horizon the solution is a superposition of the Coulomb functions~\eqref{eq:FL}, multiplied by the Coulomb power $\hat z^{-1-s}$ and by a power of $1-\varepsilon\kappa/\hat z=(r-r_+)/(r-r_-)$,
\begin{equation}\label{eq:RC}
R_C^\nu(r)=\hat z^{-1-s}\Big(1-\frac{\varepsilon\kappa}{\hat z}\Big)^{-s-\ii\varepsilon_+}\sum_{n=-\infty}^{\infty}a^\nu_n\,F_{\nu+n}(\eta,\hat z),\qquad
a^\nu_n=(-\ii)^n\,\frac{(\nu+1+s-\ii\varepsilon)_n}{(\nu+1-s+\ii\varepsilon)_n}\,f_n ,
\end{equation}
where $\hat z=\omega(r-r_-)$, $\eta$ is the Sommerfeld parameter~\eqref{eq:eta}, $(x)_n=\Gamma(x+n)/\Gamma(x)$ is the Pochhammer symbol, and $\varepsilon_+=(\varepsilon+\varpi)/2$ with $\varpi=(\varepsilon-mq)/\kappa$; the series converges outside the horizon. Replacing $\nu$ with $-\nu-1$ gives a second solution of the same equation, and the ingoing solution is a combination of the two,
\begin{equation}\label{eq:RinMST}
\Rin(r)=\mathcal K_\nu\Big[R_C^\nu(r)+\gamma_\ell\,R_C^{-\nu-1}(r)\Big],\qquad \gamma_\ell=\frac{\mathcal K_{-\nu-1}}{\mathcal K_\nu},
\end{equation}
with constants obtained by matching to a second MST series that converges near the horizon and is purely ingoing there~\cite{MST1996,SasakiTagoshi2003}. The inner region, with the horizon and the photon sphere, enters the solution far from the black hole only through the single complex number $\gamma_\ell$ (which depends on $m$ as well; we write only the index $\ell$, here and for $D_\ell$ and $U_\ell$ below).

Inserting the proper-time representation~\eqref{eq:Fline} of each Coulomb wave gives the radial solution as an explicit sum of worldline integrals,
\begin{equation}\label{eq:Rworld}
\Rin(r)=\hat z^{-1-s}\Big(1-\frac{\varepsilon\kappa}{\hat z}\Big)^{-s-\ii\varepsilon_+}\sum_{L}\mathcal K_L\,a_L\,\frac{(\hat z/2)^{L+1}}{\Gamma(L+1+\ii\eta)}\int_{-\infty}^{\infty}\!\dd v\,\cosh^{-2L-2}\!v\;\e^{\ii\hat z\tanh v-2\ii\eta v},
\end{equation}
where the sum runs over the two families of angular momenta, $\nu+n$ and $-\nu-1+n$, each with its own constant $\mathcal K_L$ and coefficients $a_L$. This holds for any spin weight, spin of the black hole, frequency and partial wave. Each term is one Kepler--Coulomb worldline, with the lens strength $\eta$ and the angular momentum $L$, integrated over its proper time. The leading term of the first family is the main worldline, and the others, whose weights fall off rapidly, are its satellites. The second family is made of solutions that are singular at the Kepler centre and is weighted by $\gamma_\ell$: these are the worldlines that reach the centre, where the black hole sits.

Splitting each Coulomb wave into incoming and outgoing worldlines, as in Eq.~\eqref{eq:Fsplit}, separates the solution into a part built from incoming worldlines, $R_+^\nu$, and a part built from outgoing ones, $R_-^\nu$. Since the incoming and outgoing Coulomb waves of angular momenta $L$ and $-L-1$ are proportional, the same split of the second family gives the same two functions with different weights~\cite{MST1996,SasakiTagoshi2003}, and the ingoing solution becomes
\begin{equation}\label{eq:RinDU}
\Rin=\mathcal K_\nu\Big[D_\ell\,R_+^\nu+U_\ell\,R_-^\nu\Big],\qquad
D_\ell=1-\ii\,\e^{-\ii\pi\nu}\frac{\sin\pi(\nu-s+\ii\varepsilon)}{\sin\pi(\nu+s-\ii\varepsilon)}\,\gamma_\ell,\qquad U_\ell=1+\ii\,\e^{\ii\pi\nu}\gamma_\ell .
\end{equation}
This equation says what the black hole does to the worldlines. Without it the incoming and outgoing worldlines would be joined with equal weights, as in the regular Coulomb solution, by the passage around the outer turning point. The inner region, with the horizon and the photon sphere, changes the relative weight of the incoming worldlines by $D_\ell$ and that of the outgoing ones by $U_\ell$, and the extra phases they contain are the same half-period phases as in Eq.~\eqref{eq:Fsplit}: the worldlines that reach the inner region make an additional passage around the centre.

At large distance each incoming worldline gives an incoming spherical wave and each outgoing worldline an outgoing one, both with the logarithmic Coulomb phase. All the incoming worldlines arrive with the same phase, so that their satellites simply add up, while the outgoing ones carry alternating weights; the resulting asymptotic amplitudes $A_\pm^\nu$ of $R_\pm^\nu$ are given in closed form in refs.~\cite{MST1996,SasakiTagoshi2003}. Comparison with Eq.~\eqref{eq:Rin} then gives the incident and reflected amplitudes,
\begin{equation}\label{eq:Bincref}
\Binc=\omega^{-1}\mathcal K_\nu\,D_\ell\,A_+^\nu\,\e^{-\ii\varepsilon[\ln\varepsilon-(1-\kappa)/2]},\qquad \Bref=\omega^{-1-2s}\mathcal K_\nu\,U_\ell\,A_-^\nu\,\e^{\ii\varepsilon[\ln\varepsilon-(1-\kappa)/2]},
\end{equation}
the exponent being the constant phase that converts the Coulomb phase $\hat z+\varepsilon\ln\hat z$ of the worldlines into $\omega r_*$. These expressions complete the solution for a generic spin weight.

\section{Scalar and gravitational waves}\label{sec:special}

We now specialize to the scalar wave, $s=0$, and to the gravitational wave described by $\psi_4$, $s=-2$: for each we define the S-matrix and the balance of energy, and then we factorize it.

\subsection{The scalar wave}
For a scalar field the potential of Eq.~\eqref{eq:omegaeff} is real,
\begin{equation}\label{eq:V0}
V_0(r)=\frac{\Delta}{(r^2+a^2)^2}\Big[\Lambda+\frac{\Delta+2r(r-M)}{r^2+a^2}-\frac{3r^2\Delta}{(r^2+a^2)^2}\Big],
\end{equation}
and each of its pieces has a simple meaning. The separation constant $\Lambda$, which tends to $\ell(\ell+1)$ as $a\omega\to0$, is the squared angular momentum of the partial wave, and multiplied by the prefactor $\Delta/(r^2+a^2)^2$ it gives the centrifugal barrier. The other two terms in the bracket come from the change of variable~\eqref{eq:udef}, which removes the spreading of a spherical wave: they cancel in flat space, where $V_0=\ell(\ell+1)/r^2$, and for a Schwarzschild black hole they leave the small curvature correction $2M/r^3$ of the Regge--Wheeler potential~\cite{ReggeWheeler1957,Chandrasekhar1983}, Eq.~\eqref{eq:Vscalar} below. Gravity acts mainly through the prefactor: writing $\Delta=(r^2+a^2)-2Mr$, the centrifugal term splits into the flat barrier $\Lambda/(r^2+a^2)$ and the attractive correction $-2Mr\Lambda/(r^2+a^2)^2$, which is proportional to the mass and grows faster towards the centre. The barrier therefore reaches a maximum near the photon sphere and then decreases, so that partial waves with $\omega_{\rm eff}^2$ above this maximum cross the horizon while the others are reflected. The prefactor also vanishes at the horizon, where $\Delta\propto\e^{2\kappa_Hr_*}$ as $r_*\to-\infty$ and $V_0$ decays exponentially. The Newtonian attraction, finally, does not appear in $V_0$ but in the tortoise coordinate, since at large $r$ one has $\omega^2(\dd r_*/\dd r)^2\simeq\omega^2+4M\omega^2/r$, the Coulomb term of Eq.~\eqref{eq:farzone}.

For real $\omega$ the Wronskian of $\Rin$ and of its complex conjugate $\bar R^{\rm in}$ does not depend on $r$, and comparing its values at the horizon and at infinity gives (Appendix~\ref{app:deriv})
\begin{equation}\label{eq:flux0}
|\Binc|^2-|\Bref|^2=\frac{k}{\omega}\,2Mr_+\,|\Btr|^2 .
\end{equation}
Since the Wronskian is, up to a constant, the radial current of the field integrated over the sphere, this is the conservation of energy: the incident minus the reflected flux at infinity equals the flux through the horizon. For $k>0$ the right-hand side is positive and part of the incident energy is absorbed at the horizon; in the band $0<\omega<m\Omega_H$, where $k<0$, it is negative and $|\Bref|>|\Binc|$, so the reflected wave carries away rotational energy of the black hole, which is superradiance~\cite{Starobinsky1973}.

The S-matrix element of the partial wave $(\ell,m)$ compares the outgoing to the incoming amplitude. We normalize it to one for a free wave, which requires the factor $(-1)^{\ell+1}$, and refer the logarithmic Coulomb phase of the waves at infinity to the radial coordinate $r_h=r-M$, in which the field of the mass is Coulombic at first order in $M$ (Appendix~\ref{app:deriv}). This gives
\begin{equation}\label{eq:S0}
S_{\ell m}=(-1)^{\ell+1}\,\e^{\ii\varepsilon-2\ii\varepsilon\ln2\varepsilon}\,\frac{\Bref}{\Binc}\qquad(s=0),
\end{equation}
which at large $\ell$ tends to the Coulomb S-matrix of a point mass, $\Gamma(\ell+1-\ii\varepsilon)/\Gamma(\ell+1+\ii\varepsilon)$ of Eq.~\eqref{eq:S1}. Both prefactors have modulus one, so that by Eq.~\eqref{eq:flux0} $|S_{\ell m}|^2=1-(k/\omega)\,2Mr_+|\Btr/\Binc|^2$: it equals one when nothing crosses the horizon, is smaller than one when the horizon absorbs, and larger than one in the superradiant band.

\subsection{The gravitational wave}
For $s=-2$ the argument above does not apply: the radial equation~\eqref{eq:radial} contains the imaginary terms $-2\ii s(r-M)K/\Delta$ and $4\ii s\omega r$. The complex conjugate $\bar R^{\rm in}$ of a solution is no longer a solution, and its Wronskian with $\Rin$ is not conserved. Moreover, the ratio $\Bref/\Binc$ compares two amplitudes measured in different units. Since $\rho^4\simeq r^{-4}$, Eqs.~\eqref{eq:psidef} and~\eqref{eq:Rin} show that far from the black hole the outgoing part of $\psi_4$ goes as $\Bref\,\e^{\ii\omega r_*}/r$, while the incoming part goes as $\Binc\,\e^{-\ii\omega r_*}/r^5$. The first gives the outgoing strain directly through Eq.~\eqref{eq:psi4hplus}, $h_+-\ii h_\times\propto\Bref/(\omega^2r)$; the second is only a subleading term of $\psi_4$, and the strain of the ingoing wave is carried at order $1/r$ by the other Weyl scalar, $\psi_0$. To compare the two waves one has to translate $\Binc$ into the $\psi_0$ description.

This is done by the Teukolsky--Starobinsky identities~\cite{TeukolskyPress1974,Chandrasekhar1983}, which relate the radial functions $R_{-2}$ and $R_{+2}$ of the same perturbation through four radial derivatives, $\mathcal D^4R_{-2}\propto R_{+2}$ with $\mathcal D=\dd/\dd r-\ii K/\Delta$. At infinity $\mathcal D^4$ keeps only the ingoing wave of $R_{-2}$ and multiplies its amplitude by $16\omega^4$, as shown in Appendix~\ref{app:deriv}, while the identities fix the constant that converts one description into the other, whose modulus is~\cite{TeukolskyPress1974,Chandrasekhar1983}
\begin{multline}\label{eq:TS}
|C|^2=\big[(\Lambda+2)^2+4a\omega m-4a^2\omega^2\big]\big[\Lambda^2+36a\omega m-36a^2\omega^2\big]\\+(2\Lambda+3)\big(96a^2\omega^2-48a\omega m\big)+144\omega^2(M^2-a^2).
\end{multline}
In units in which the outgoing amplitude is $\Bref$, the incoming one is therefore $16\omega^4\Binc/|C|$, and the ratio of the outgoing to the incoming energy flux is
\begin{equation}\label{eq:S2mod}
|S|^2=\frac{|C|^2}{256\,\omega^8}\Big|\frac{\Bref}{\Binc}\Big|^2 .
\end{equation}
Working with $\psi_0$ instead, the roles of the two waves are exchanged and it is the outgoing one that has to be converted; a direct integration of the $s=+2$ equation gives the same S-matrix, to $10^{-6}$ or better. For a non-rotating black hole $\Lambda=(\ell-1)(\ell+2)$ and $\Lambda+2=\ell(\ell+1)$, so the first line of Eq.~\eqref{eq:TS} reduces to $[\ell(\ell+1)]^2[(\ell-1)(\ell+2)]^2$ and of the second only $144M^2\omega^2$ survives,
\begin{equation}\label{eq:TSschw}
|C|^2\big|_{a=0}=\big[(\ell-1)\ell(\ell+1)(\ell+2)\big]^2+144M^2\omega^2 .
\end{equation}
The flux through the horizon follows in the same way from $\Btr$, translated into $\psi_0$ by the identities at $r=r_+$~\cite{TeukolskyPress1974}, and the balance between incident, reflected and absorbed energy reads $|S|^2+\mathcal P_{\rm abs}=1$, with
\begin{equation}\label{eq:flux2}
\mathcal P_{\rm abs}=\frac{k\,(k^2+\kappa_H^2)(k^2+4\kappa_H^2)(2Mr_+)^5}{\omega^5}\Big|\frac{\Btr}{\Binc}\Big|^2 ,
\end{equation}
where $\kappa_H$ is the surface gravity. As for the scalar wave, $\mathcal P_{\rm abs}$ is proportional to $k$ and becomes negative in the superradiant band, where $|S|>1$.

A gravitational wave has two helicities, and the S-matrix of each partial wave is a two-by-two matrix in helicity space. The Kerr metric depends on $\theta$ only through $\cos^2\theta$ and $\sin^2\theta$, so it is invariant under parity, $(\theta,\phi)\to(\pi-\theta,\phi+\pi)$, which exchanges the two helicities $|{\pm2}\rangle$. The S-matrix is therefore diagonal in the basis of the parity eigenstates $|P\rangle=(|{+2}\rangle+P|{-2}\rangle)/\sqrt2$, with eigenvalues~\cite{Dolan2008b}
\begin{equation}\label{eq:SP}
S^P_{\ell m}=(\mathcal C+12\ii M\omega P)\,X_{\ell m},\qquad X_{\ell m}=\frac{(-1)^{\ell+1}}{16\,\omega^4}\,\e^{\ii\varepsilon-2\ii\varepsilon\ln2\varepsilon}\,\frac{\Bref}{\Binc},\qquad \mathcal C=\sqrt{|C|^2-144M^2\omega^2}.
\end{equation}
Here the factor $(-1)^{\ell+1}\e^{\ii\varepsilon-2\ii\varepsilon\ln2\varepsilon}$ has the same origin as in Eq.~\eqref{eq:S0}, $1/(16\omega^4)$ is the conversion of $\Binc$ derived above, and $\mathcal C\pm12\ii M\omega$ is the complex Teukolsky--Starobinsky constant, whose modulus is $|C|$. For a non-rotating black hole $\mathcal C=(\ell-1)\ell(\ell+1)(\ell+2)$, and $S^{P=-1}$ and $S^{P=+1}$ are the S-matrices of the Regge--Wheeler (odd) and Zerilli (even) equations~\cite{ReggeWheeler1957,Zerilli1970}. Going back to the helicity basis, $|{+2}\rangle=(|P{=}{+}1\rangle+|P{=}{-}1\rangle)/\sqrt2$, the half-sum $\tfrac12(S^{P=+1}+S^{P=-1})$ is the amplitude for keeping the helicity and the half-difference $\tfrac12(S^{P=+1}-S^{P=-1})$ the amplitude for reversing it,
\begin{equation}\label{eq:hphr}
S^{\rm hp}_{\ell m}=\mathcal C\,X_{\ell m},\qquad S^{\rm hr}_{\ell m}=12\ii M\omega\,X_{\ell m},
\end{equation}
and the two channels share the reflected flux exactly, $|S^{\rm hp}|^2+|S^{\rm hr}|^2=(\mathcal C^2+144M^2\omega^2)|X|^2=|S|^2$. Their ratio is $12M\omega/\mathcal C$, and since $\mathcal C$ grows as $\ell^4$, helicity reversal is negligible for the partial waves that pass far from the black hole and matters only for those with $\ell$ of order one, which come close to it.

\subsection{The S-matrix and its factorization}
Inserting Eq.~\eqref{eq:Bincref}, with the amplitudes $A_\pm^\nu$ of refs.~\cite{MST1996,SasakiTagoshi2003}, in the definitions~\eqref{eq:S0} and~\eqref{eq:hphr} and grouping the Gamma functions, the S-matrix factorizes. For $s=0$, and for $s=-2$ with $S_{\ell m}$ denoting the helicity-preserving element $S^{\rm hp}_{\ell m}$,
\begin{equation}\label{eq:factor}
S_{\ell m}=S^\nu_{\ell m}\;\mathfrak h_{\ell m}\;\sigma_{\ell m}\;H_{\ell m}
\end{equation}
with
\begin{align}
S^\nu_{\ell m}&=\e^{\ii\pi(\ell-\nu)}\,\frac{\Gamma(\nu+1-\ii\varepsilon)}{\Gamma(\nu+1+\ii\varepsilon)},\label{eq:Snu}\\
\mathfrak h_{\ell m}&=\frac{\mathcal C}{(\nu-\ii\varepsilon)(\nu-1-\ii\varepsilon)(\nu+1+\ii\varepsilon)(\nu+2+\ii\varepsilon)}\quad(s=-2),\qquad \mathfrak h_{\ell m}=1\quad(s=0),\label{eq:h}\\
\sigma_{\ell m}&=\e^{\ii\kappa\varepsilon}\,\frac{\sum_n(-1)^n\frac{(\nu+1+s-\ii\varepsilon)_n}{(\nu+1-s+\ii\varepsilon)_n}f_n}{\sum_nf_n},\label{eq:sigma}\\
H_{\ell m}&=\frac{U_\ell}{D_\ell},\label{eq:H}
\end{align}
and $S^{\rm hr}_{\ell m}=(12\ii M\omega/\mathcal C)\,S_{\ell m}$. Each factor has a definite meaning in the worldline picture. The first, $S^\nu$, is the scalar S-matrix~\eqref{eq:S1} of the main worldline, the single Kepler--Coulomb worldline with angular momentum $\nu$. For $\nu=\ell$ it is the Coulomb S-matrix of a point mass (the linearized field), and the shift $\nu-\ell$ of Eq.~\eqref{eq:nularge} adds the 2PM phase and the 2PM spin--orbit phase. The second, $\mathfrak h$, is the helicity factor: the ratio of the Coulomb factor with the shifted strength $\varepsilon+\ii s$ of Eq.~\eqref{eq:eta} to the scalar one, times the Teukolsky--Starobinsky constant. For real $\nu$ its phase is, at first order in $\varepsilon$,
\begin{equation}\label{eq:argh}
\arg \mathfrak h_{\ell m}=\varepsilon\Big[\frac{1}{\nu(\nu+1)}+\frac{3}{(\nu-1)(\nu+2)}\Big]+\mathcal O(\varepsilon^3),
\end{equation}
which is the partial-wave form of the factor $\cos^4(\theta/2)$ by which the Born amplitude of a helicity-2 wave differs from the scalar one. The satellite factor $\sigma$ carries the first-order phases that are not Coulombic: frame dragging, $-2\varepsilon\,a\omega\,m/(\ell+\frac12)^2$, which is the partial-wave form of the spin--orbit eikonal of the Kerr field, the quadrupole of the Kerr field, and the rest of the third-order phase. The frame-dragging phase can be read off a second form of the $s=0$ worldline Hamiltonian. For the scalar field the background can also be written in Kerr--Schild form, as the flat metric plus $(2Mr/\Sigma)\,N_\mu N_\nu$, with $N_\mu=(1,\bm N)$ a null vector~\cite{KerrSchild2009}. Then $\hat{\mathcal H}_0=\hat{\bm p}^2-\omega^2-(\omega+\bm N\cdot\hat{\bm p})^\dagger(2Mr/\Sigma)(\omega+\bm N\cdot\hat{\bm p})$, which is exactly linear in $M$: the worldline has a single interaction vertex, and every order in $M$ of the S-matrix comes from iterating it. Expanded at large distance $|\bm x|$ from the black hole, with $\hat{\bm n}=\bm x/|\bm x|$ and $L_z$ the angular momentum along the spin axis, the vertex is the Coulomb term $2M(\omega+\hat{\bm p}\cdot\hat{\bm n})^2/|\bm x|$, plus a spin--orbit term $-4MaL_z(\omega+\hat{\bm p}\cdot\hat{\bm n})/|\bm x|^3$, plus the mass quadrupole $-Ma^2$ of the Kerr field. Along a straight line of impact parameter $b$ the spin--orbit term gives the eikonal phase $-4MaL_z/b^2$ (see ref.~\cite{DiVecchia2024} for the gravitational eikonal), which in partial waves ($b\to(\ell+\frac12)/\omega$, $L_z\to m$) is $-2\varepsilon\,a\omega\,m/(\ell+\frac12)^2$, the phase found in $\sigma$. Table~\ref{tab:pm} checks this post-Minkowskian content at large $\ell$. Finally, $H$ is the inner factor, the only one that knows about the horizon and the photon sphere. Since $S^{\rm hr}/S^{\rm hp}=12\ii M\omega/\mathcal C$ for every partial wave, it acts in the same way on the two helicity channels.

What the far factor does can be stated precisely. The product $S^\nu \mathfrak h\sigma$ is the S-matrix of the solution $R_C^\nu$ alone, to which $\Rin$ reduces for $\gamma_\ell=0$. Where $\nu$ is real this solution carries no net flux, at any frequency: $|S^\nu|=1$ and
\begin{equation}\label{eq:farflux}
|\mathfrak h\sigma|=\frac{\mathcal C}{|C|},\qquad\text{so that}\qquad|S^\nu \mathfrak h\sigma|^2\Big(1+\frac{144M^2\omega^2}{\mathcal C^2}\Big)=1 ,
\end{equation}
the two terms being the helicity-preserving and the helicity-reversing channel; for $s=0$ the statement is $|S^\nu\sigma|=1$. We prove it in Appendix~\ref{app:flux}. The reason is that $R_C^\nu$ is the solution that is multiplied by $\e^{2\pi\ii\nu}$ when $r$ goes once around the two horizons, and for real $\nu$ the conjugation that exchanges ingoing and outgoing waves maps it into itself. Two things follow. The first is that $|H_{\ell m}|^2=|S^{\rm hp}_{\ell m}|^2+|S^{\rm hr}_{\ell m}|^2$ is the reflection probability of the partial wave, below one where the horizon absorbs and above one in the superradiant band. The second is that the S-matrix with $H=1$ is that of a lens that deflects and delays the wave and reverses its helicity, to all post-Minkowskian orders, and returns all the flux. This is the control $H=1$ of Sections~\ref{sec:schwlens} and~\ref{sec:kerr}. It is defined by the factorization: its partial waves are the solutions $R_C^\nu$ of the radial equation of the black hole, and we do not claim that a body with this S-matrix exists, only that it has the far field of the black hole and no absorption.

For the partial waves that reach the top of the barrier $\nu$ becomes complex, with a real part that is an integer or a half-integer: at $a=0$ for $\ell=2$ above $M\omega=0.370$, close to the frequency at which the horizon absorbs half of the quadrupole, $0.377$, and to the top of its Regge--Wheeler barrier, $0.389$, and for $\ell=3$ above $0.536$. The same conjugation now exchanges the solutions of the two roots, $\nu$ and $-\nu-1$ (the second is equivalent to $\bar\nu$), and their far factors have the same phase, and moduli whose product is $\mathcal C^2/|C|^2$ (Appendix~\ref{app:flux}). $S^\nu \mathfrak h\sigma$ and $U_\ell/D_\ell$ then separately grow or decay without bound while their product does not. In this case we take as far factor the geometric mean of the two, which keeps their common phase and has the modulus~\eqref{eq:farflux}, and define the inner factor as the S-matrix divided by it. We keep for it the symbol $H$, since it coincides with $U_\ell/D_\ell$ where $\nu$ is real: in all cases $|H|^2$ is the reflection probability and $H=1$ a lens without absorption. In the short intervals of real $\nu$ that follow a complex window both roots give a far factor of modulus~\eqref{eq:farflux}, and continuity does not select one; we take the one for which $H$ is closer to one. The other choice changes the phase of the control, never $|H|$, and moves its backward amplitude by up to $40\%$ (Figure~\ref{fig:control}), which is small against the effects attributed to the horizon and the photon sphere in Sections~\ref{sec:schwlens} and~\ref{sec:kerr}. For $\ell\ge4$, $\nu$ becomes complex while the partial wave is still almost totally reflected, so a complex $\nu$ marks the approach to the top of the barrier rather than absorption.

\begin{table}[t]
\centering\small
\begin{tabular}{llcccc}
\toprule
quantity & large-$\ell$ form & \multicolumn{2}{c}{$s=0$} & \multicolumn{2}{c}{$s=-2$}\\
 & & $\ell=20$ & $\ell=40$ & $\ell=20$ & $\ell=40$\\
\midrule
$\nu-\ell$, $a=0$ (2PM) & $-\frac{15}{8}\varepsilon^2/(2\ell+1)$ & 1.00076 & 1.00019 & 1.00459 & 1.00117\\
$[\nu]_{\rm odd}$, $m=\ell$ (2PM spin--orbit) & $\frac54\varepsilon^2\,a\omega\,m/(\ell+\frac12)^3$ & 1.00369 & 1.00094 & 1.00950 & 1.00241\\
$[\arg\sigma]_{\rm odd}$, $m=\ell$ (frame dragging) & $-2\varepsilon\,a\omega\,m/(\ell+\frac12)^2$ & 1.00228 & 1.00058 & 1.00229 & 1.00058\\
$\arg\mathfrak h$, $a=0$ (helicity) & Eq.~\eqref{eq:argh} & -- & -- & 0.99940 & 0.99985\\
\bottomrule
\end{tabular}
\caption{\label{tab:pm}Ratio of each exact quantity to its large-$\ell$ form, at $\varepsilon=0.5$ ($M\omega=0.25$) and, where the spin enters, $a=0.9M$ ($a\omega=0.225$); ``odd'' is the part odd under $m\to-m$.}
\end{table}

\subsection{The Schwarzschild limit}\label{sec:schw}
For $a\to0$ one recovers the Schwarzschild black hole: $\kappa=1$, $r_+=2M$, $r_-=0$, $\Omega_H=0$ and $k=\omega$, the parameters $\varpi$ and $\varepsilon_+$ of Section~\ref{sec:exact} both reduce to $\varepsilon$, and $\hat z=\omega r$. The angular functions become the spin-weighted spherical harmonics, with the separation constant $\Lambda=(\ell-s)(\ell+s+1)$, independent of $m$. The radial equation~\eqref{eq:radial} becomes the Bardeen--Press equation, with $\Delta=r(r-2M)$, $K=\omega r^2$ and tortoise coordinate $r_*=r+2M\ln(r/2M-1)$~\cite{Chandrasekhar1983}. For a scalar field, setting $R=u/r$ turns it into a Schr\"odinger-like equation, $\dd^2u/\dd r_*^2+[\omega^2-V_\ell(r)]u=0$, with the Regge--Wheeler potential
\begin{equation}\label{eq:Vscalar}
V_\ell(r)=\Big(1-\frac{2M}{r}\Big)\Big[\frac{\ell(\ell+1)}{r^2}+\frac{2M}{r^3}\Big],
\end{equation}
which is the limit of Eq.~\eqref{eq:V0}. For a gravitational wave, a transformation due to Chandrasekhar~\cite{Chandrasekhar1983} maps the $s=-2$ equation onto the Regge--Wheeler equation for odd parity and onto the Zerilli equation for even parity, whose S-matrices are the parity elements~\eqref{eq:SP}. At first order in $\varepsilon$ the odd-parity element differs from the scalar one only by the phase $4\varepsilon/[\ell(\ell+1)]$.

\section{What the worldline adds: turning points and relativistic images}\label{sec:images}

The MST representation~\eqref{eq:RinMST} is a mathematical result; the worldline gives a reading of it. In geometric optics a black hole produces two kinds of images~\cite{VirbhadraEllis2000,Bozza2001,KeetonPetters2005}. The primary and secondary images are made by rays that are deflected once, by less than $\pi$. The relativistic images are made by rays that pass close to the photon sphere, at an impact parameter just above the critical value $b_c$ of the circular photon orbit, which for a Schwarzschild black hole is $b_c=3\sqrt3\,M$, and wind around the black hole once, twice, or more times before escaping. Near $b_c$ the deflection angle $\Theta$, negative for an attractive lens, diverges logarithmically; for a Schwarzschild black hole~\cite{Darwin1959,Bozza2002}
\begin{equation}\label{eq:sdl}
-\Theta(b)\simeq-\ln\Big(\frac{b}{b_c}-1\Big)+\ln\big[216(7-4\sqrt3)\big]-\pi ,
\end{equation}
so that the ray that winds $j$ times, $-\Theta=2\pi j$, has impact parameter $b_j-b_c\simeq b_c\,216(7-4\sqrt3)\,\e^{-\pi}\,\e^{-2\pi j}$. The logarithm reflects the instability of the photon orbit: a ray that arrives at $b$ slightly above $b_c$ approaches the orbit and departs from it exponentially, with a Lyapunov exponent equal to the orbital frequency $1/b_c$~\cite{Cardoso2009}, so that each extra winding requires the ray to start $\e^{2\pi}$ times closer to $b_c$, and each relativistic image, made by a bundle of rays narrower by the same factor, is fainter than the previous one by $\e^{-2\pi}\simeq1/535$~\cite{Bozza2002}. We now show where each of these images lives in the exact wave solution. That relativistic images, Regge poles and quasinormal modes are the same resonance of the unstable photon orbit is known~\cite{AnderssonThylwe1994,DecaniniFolacciRaffaelli2010,Stefanov2010}.

\subsection{Turning points}
A Kepler--Coulomb worldline has a single turning point, the pericentre~\eqref{eq:zt}, and its deflection angle follows from the phase of the S-matrix~\eqref{eq:S1}. For $s=0$ and $\lambda=\ell+\frac12$,
\begin{equation}
\Theta(\lambda)=\frac{\dd\arg S^{(\ell)}}{\dd\lambda}=-2\,{\rm Im}\,\frac{\Gamma'}{\Gamma}\Big(\lambda+\frac12+\ii\varepsilon\Big)\simeq-2\arctan\frac{\varepsilon}{\lambda},
\end{equation}
the Rutherford angle of a Kepler hyperbola, which never exceeds $\pi$ in magnitude: a Kepler--Coulomb worldline never winds around the centre. The same holds for the main worldline with the renormalized angular momentum $\nu$ and for its satellites, whose phases are smooth expansions in $\varepsilon/\lambda$ (Table~\ref{tab:pm}). They add the higher post-Minkowskian corrections to the bending, but they cannot make it diverge at a finite impact parameter. The far factor $S^\nu\mathfrak h\sigma$ therefore describes the direct images, to all post-Minkowskian orders, and nothing else.

\begin{figure}[t]
\centering
\includegraphics[width=\textwidth]{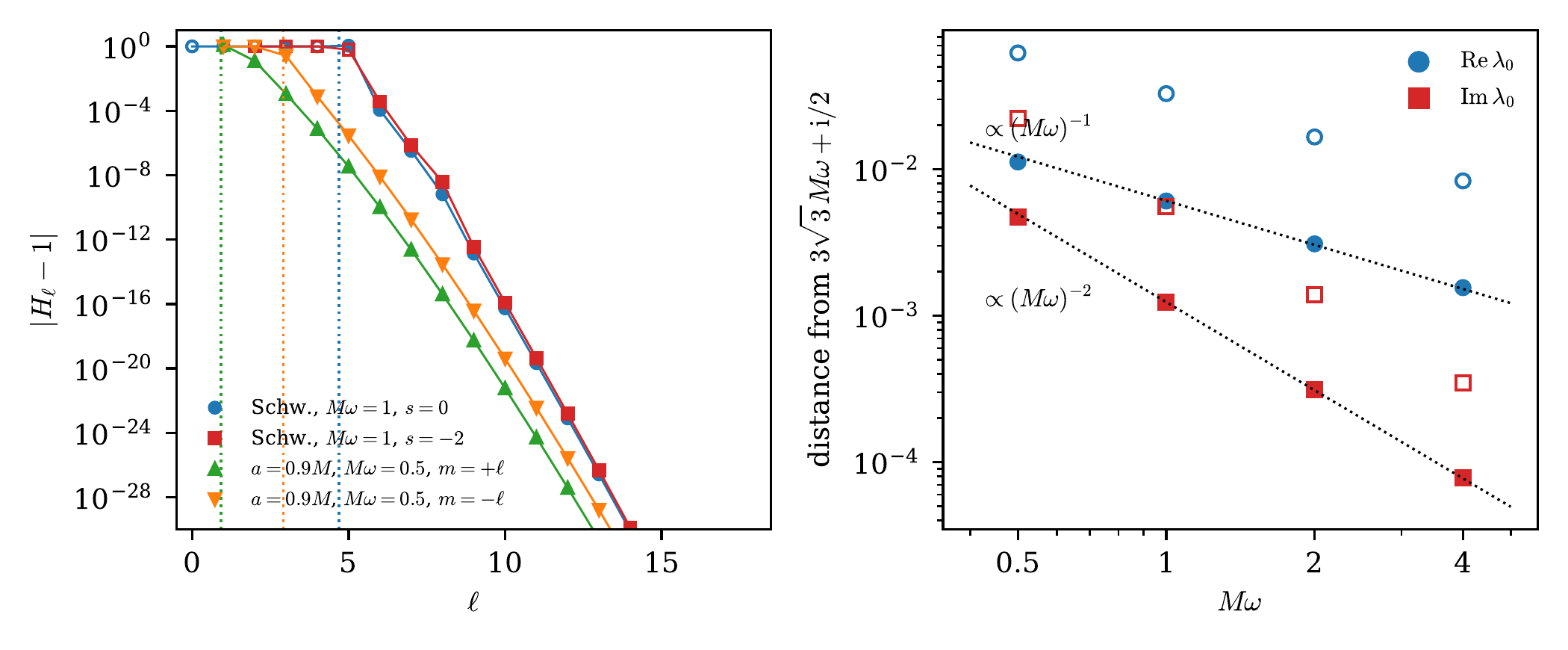}
\caption{\label{fig:inner}Left: distance of the inner factor from one, $|H_\ell-1|$, for Schwarzschild at $M\omega=1$ ($s=0$ and $s=-2$; the dotted line is $\omega b_c-\frac12=3\sqrt3M\omega-\frac12$) and for Kerr with $a=0.9M$ at $M\omega=0.5$ ($s=0$, co-rotating $m=+\ell$ and counter-rotating $m=-\ell$; $\omega b_c-\frac12$ is marked for the two photon orbits, dotted lines). Open symbols: complex $\nu$. Right: convergence of the fundamental scalar Regge pole to the photon-sphere limit $3\sqrt3M\omega+\ii/2$: distance of the real part (circles) and of the imaginary part (squares), for the zeros of $D_\ell$ (filled) and for the Bohr--Sommerfeld condition~\eqref{eq:BS} (open); the dotted lines are $\propto(M\omega)^{-1}$ and $(M\omega)^{-2}$.}
\end{figure}

The exact radial problem is different. For a scalar field in Schwarzschild the radial worldline of energy $\omega^2$ moves in the potential $V_\ell(r)$ of Eq.~\eqref{eq:Vscalar}, which has a maximum near the photon sphere, $r=3M$. For $\omega^2<V_{\max}$ the worldline has two turning points: $r_1$, outside the maximum, is the exact counterpart of the Kepler pericentre, while $r_2$, inside it, has no counterpart in the Coulomb problem. As $\lambda$ decreases towards $\omega b_c$ the top of the barrier drops to $\omega^2$ and the two turning points merge at the photon sphere, where a worldline stays for an infinite proper time, circling the black hole on the photon orbit. In the MST representation the region inside the barrier, where $r_2$ lives, is described by the inner series, and it communicates with the outer worldlines only through $\gamma_\ell$, that is, through $D_\ell$ and $U_\ell$ in Eq.~\eqref{eq:RinDU}. The second turning point is thus contained entirely in the inner factor $H_\ell=U_\ell/D_\ell$, and indeed $|H_\ell-1|$ is of order one for $\lambda\lesssim\omega b_c$ and falls off steeply above it, for both the scalar and the gravitational wave (Figure~\ref{fig:inner}, left).

\subsection{Windings and Regge poles}
To see how the inner factor produces the relativistic images, consider the scattering amplitude of a plane wave, which for the scalar field is
\begin{equation}\label{eq:fpw}
f_{\rm sc}(\theta)=\frac{1}{2\ii\omega}\sum_{\ell=0}^\infty(2\ell+1)\,\big(S_\ell-1\big)\,P_\ell(\cos\theta),
\end{equation}
with $P_\ell$ the Legendre polynomials and $S_\ell$ the S-matrix~\eqref{eq:S0} at $a=0$. The physical partial waves have integer $\ell$, but the radial equation depends on $\ell$ only through $\lambda$ and can be solved for any complex $\lambda$, so that $S$ can be continued to complex $\lambda$. Following Watson and Sommerfeld~\cite{Nussenzveig1992,AnderssonThylwe1994}, one writes the sum as a contour integral in the complex $\lambda$ plane, using the poles of $1/\cos\pi\lambda$ at $\lambda=\ell+\frac12$, and deforms the contour into the upper half plane. Apart from a smooth background, what remains are the poles $\lambda_n$ of $S$, the Regge poles, each contributing a term proportional to $P_{\lambda_n-1/2}(-\cos\theta)/\cos\pi\lambda_n$ times the residue of $S$. Since ${\rm Im}\,\lambda_n>0$,
\begin{equation}\label{eq:windings}
\frac{1}{\cos\pi\lambda_n}=2\,\e^{\ii\pi\lambda_n}\sum_{j=0}^\infty(-1)^j\,\e^{2\pi\ii j\lambda_n},
\end{equation}
and away from $\theta=0,\pi$ the Legendre function is a sum of $\e^{\pm\ii\lambda(\pi-\theta)}$. Each pole therefore contributes a series of waves $\e^{\ii\lambda_n\varphi}$, where $\varphi=\theta+2\pi j$ or $\varphi=2\pi(j+1)-\theta$ is the angle swept around the black hole, on the near or on the far side, with $j$ full turns. In the worldline language Eq.~\eqref{eq:windings} is the sum over the winding number of the angular motion, related to the sum over $\ell$ by a Poisson transformation, as for a particle on a circle. These are the relativistic images, and their properties follow from $\lambda_n$ alone: the wave has amplitude $\e^{-{\rm Im}\lambda_n\,\varphi}$ and phase ${\rm Re}\,\lambda_n\,\varphi$. In the photon-sphere limit $\lambda_n=\omega b_c+\ii(n+\frac12)$ derived below, each additional turn multiplies the amplitude of the fundamental family by $\e^{-\pi}\simeq0.043$, and the flux by $\e^{-2\pi}\simeq1/535$, and delays the signal by $2\pi b_c\simeq32.6\,M$, the period of the photon orbit seen from infinity, while the overtones $n\ge1$ decay faster, by $\e^{-(2n+1)\pi}$ per turn. These are the flux ratio that follows from Eq.~\eqref{eq:sdl} and the time delay between successive relativistic images of geometric optics.

A winding sector contributes only if the S-matrix has a pole near the real axis to which it can attach, and in the factorization~\eqref{eq:factor} only the inner factor has one. In the exact solution the Regge poles are the zeros of $D_\ell$. By Eq.~\eqref{eq:RinDU}, $D_\ell$ is the weight of the incoming worldlines, and where it vanishes they drop out, $\Rin=\mathcal K_\nu U_\ell R_-^\nu$ and $\Binc=0$. The solution is then purely outgoing at infinity and purely ingoing at the horizon: the wave is a resonance of the region between the two turning points, sustained by worldlines that bounce between $r_2$ and $r_1$ and leak out at each bounce. These are the boundary conditions of the quasinormal modes, imposed at real frequency and complex angular momentum. For real $\ell$ they cannot be met outside the superradiant band, since by the flux balance~\eqref{eq:flux0} a solution with $\Binc=0$ would have to send a positive flux both to infinity and into the horizon. At the zeros of $D_\ell$, $U_\ell$ does not vanish, as otherwise $\Rin$ would vanish identically, so that $U_\ell/D_\ell$, and with it the S-matrix, has a pole there. The far factor has none nearby: it describes worldlines with a single turning point and nothing to trap between, and the poles of $\Gamma(\nu+1-\ii\varepsilon)$ lie at $\nu=-n-1+\ii\varepsilon$, far from ${\rm Re}\,\lambda\simeq\omega b_c$; we also checked that $\mathcal K_\nu$ and $A_+^\nu$ are finite at every pole we computed. Since $\Bref/\Binc$ is common to both parities in Eq.~\eqref{eq:SP}, the same poles appear in the helicity-preserving and in the helicity-reversing channel. The direct images thus come from the outer turning point and the relativistic images from the inner one, and the factorization~\eqref{eq:factor} separates the two, partial wave by partial wave.

The position of the poles has a simple semiclassical reading. For complex $\lambda$ the two turning points move into the complex plane and can be joined by a classical path, a worldline that tunnels across the top of the barrier. Requiring that this path closes on itself gives a Bohr--Sommerfeld condition between the two complex turning points,
\begin{equation}\label{eq:BS}
\int_{r_2}^{r_1}\sqrt{V_\ell(r)-\omega^2}\;\dd r_*=\pm\ii\pi\Big(n+\frac12\Big),\qquad n=0,1,2,\dots,
\end{equation}
which for a barrier of parabolic shape near its top gives ${\rm Re}\,\lambda_n=\omega b_c$ and ${\rm Im}\,\lambda_n=n+\frac12$ at leading order in $1/\omega$, the photon-sphere limit used above. We computed the exact zeros of $D_\ell$ in the complex $\ell$ plane (Table~\ref{tab:regge} and Figure~\ref{fig:inner}, right). For the scalar field the fundamental pole tends to $3\sqrt3M\omega+\ii/2$, with corrections of order $1/(M\omega)$ in the real part and $1/(M\omega)^2$ in the imaginary part, and the first overtone at $M\omega=2$ is $\lambda_1=10.4159+1.4988\,\ii$, close to $3\sqrt3M\omega+3\ii/2$. Evaluated with the complex turning points of $V_\ell$ and $\ell(\ell+1)\to\lambda^2-\frac14$, Eq.~\eqref{eq:BS} reproduces the exact poles to $0.5\%$ in the real part and $1\%$ in the imaginary part at $M\omega=1$, and to $3\times10^{-4}$ and $5\times10^{-4}$ at $M\omega=4$. The gravitational pole tends to the same limit with larger corrections of opposite sign; for it the condition is applied to the Regge--Wheeler potential $(1-2M/r)[\ell(\ell+1)/r^2-6M/r^3]$, and where they overlap our poles agree with those of refs.~\cite{DolanOttewill2009,FolacciOuldElHadj2019}. Higher-order WKB approximations are more accurate than Eq.~\eqref{eq:BS}~\cite{DecaniniFolacci2010}; its interest here is that it is the quantization condition of the worldlines trapped between the two turning points, which Section~\ref{sec:bslaw} tests across frequency.

\begin{table}[t]
\centering\small
\begin{tabular}{cccccc}
\toprule
$s$ & $M\omega$ & $\lambda_0$ (zero of $D_\ell$) & $\lambda_0$ from Eq.~\eqref{eq:BS} & $\e^{-2\pi{\rm Im}\lambda_0}$ & delay$/M$\\
\midrule
$-2$ & 0.15 & $1.677734+0.230544\,\ii$ & $1.587825+0.337785\,\ii$ & 0.235 & 15.5\\
 & 0.25 & $1.989265+0.306594\,\ii$ & $1.942792+0.331009\,\ii$ & 0.146 & 22.6\\
 & 0.50 & $3.031094+0.411206\,\ii$ & $2.990060+0.420286\,\ii$ & 0.0755 & 28.4\\
 & 1.00 & $5.435804+0.471453\,\ii$ & $5.410923+0.474975\,\ii$ & 0.0517 & 31.3\\
 & 2.00 & $10.516047+0.492295\,\ii$ & $10.502779+0.493315\,\ii$ & 0.0454 & 32.3\\
 & 4.00 & $20.847017+0.498034\,\ii$ & $20.840264+0.498299\,\ii$ & 0.0438 & 32.5\\
\midrule
0 & 0.15 & $0.768159+0.531039\,\ii$ & $0.719564+0.650059\,\ii$ & 0.0356 & 31.6\\
 & 0.25 & $1.282821+0.515994\,\ii$ & $1.205653+0.581475\,\ii$ & 0.0391 & 32.7\\
 & 0.50 & $2.586845+0.504736\,\ii$ & $2.535695+0.522248\,\ii$ & 0.0419 & 32.8\\
 & 1.00 & $5.190075+0.501235\,\ii$ & $5.163253+0.505567\,\ii$ & 0.0429 & 32.7\\
 & 2.00 & $10.389207+0.500312\,\ii$ & $10.375662+0.501389\,\ii$ & 0.0431 & 32.7\\
 & 4.00 & $20.783053+0.500078\,\ii$ & $20.776265+0.500347\,\ii$ & 0.0432 & 32.6\\
\bottomrule
\end{tabular}
\caption{\label{tab:regge}Fundamental Regge pole $\lambda_0=\ell_0+\frac12$ of a Schwarzschild black hole for gravitational ($s=-2$) and scalar ($s=0$) waves: the exact pole, zero of the inner denominator $D_\ell$ of Eq.~\eqref{eq:RinDU}; the pole given by the Bohr--Sommerfeld condition~\eqref{eq:BS} between the two complex turning points (for $s=-2$ with the Regge--Wheeler potential); and, from the exact pole, the amplitude ratio between successive echoes and the delay between them, $2\pi\,\partial_\omega{\rm Re}\,\lambda_0$. The photon-sphere values are $\lambda_0=3\sqrt3\,M\omega+\ii/2$, $\e^{-\pi}=0.043$ and $2\pi\sqrt{27}M=32.6M$.}
\end{table}

\subsection{Rotation: two families of images, and superradiance}
\begin{figure}[t]
\centering
\includegraphics[width=\textwidth]{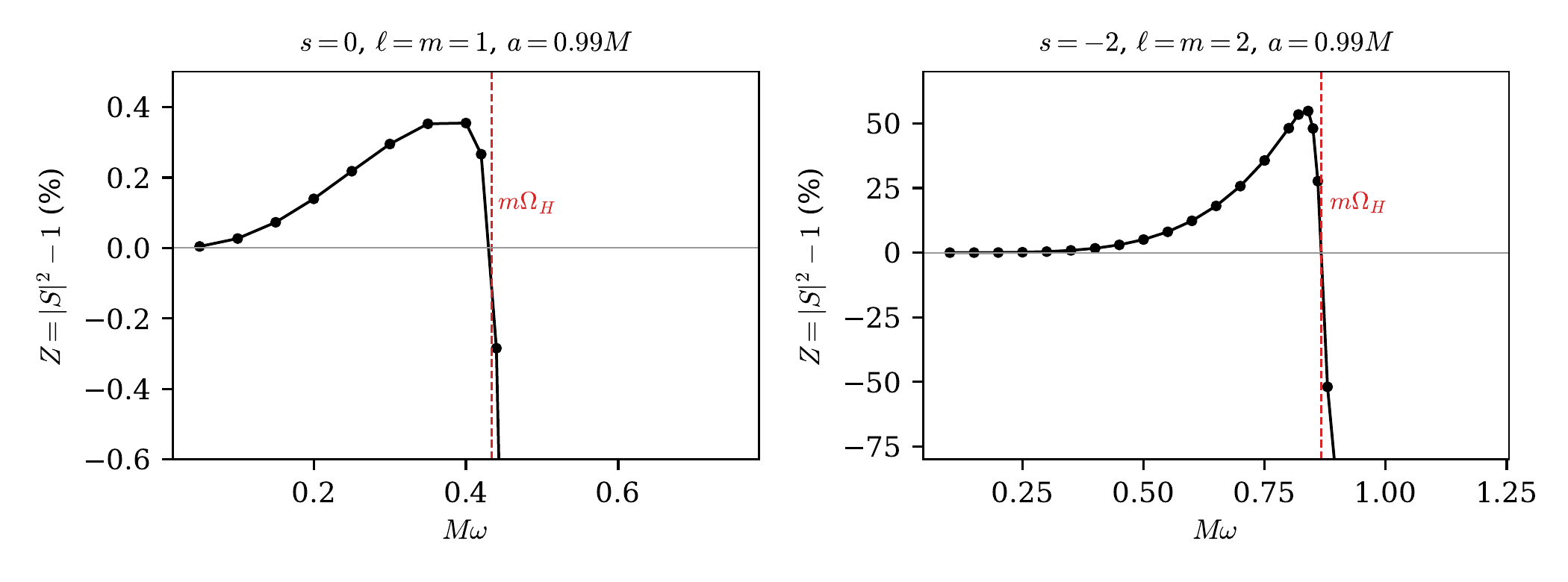}
\caption{\label{fig:superrad}Superradiant amplification $Z=|S|^2-1$ at $a=0.99M$, from direct integration of the radial Teukolsky equation: scalar $\ell=m=1$ (left) and gravitational $\ell=m=2$ (right, both helicity channels). The dashed line marks $\omega=m\Omega_H$, where $Z$ changes sign.}
\end{figure}

For a Kerr black hole the photon orbits in the equatorial plane are different for co-rotating and counter-rotating rays. For a circular null orbit the impact parameter is $b_c=1/\Omega_c$, the inverse of its angular velocity, and at $a=0.9M$ one finds the orbital radius $r_{\rm ph}=1.558M$ and $b_c=2.844M$ for co-rotating rays and $r_{\rm ph}=3.910M$, $b_c=6.832M$ for counter-rotating ones. Correspondingly, the inner factor matters up to $\ell\simeq\omega b_c$, which is larger for $m=-\ell$ than for $m=+\ell$ (Figure~\ref{fig:inner}, left), and there are two families of relativistic images, with delays $2\pi b_c$ that differ by more than a factor two. Rotation also brings superradiance: for $0<\omega<m\Omega_H$ the inner factor has $|H_\ell|>1$, with the far factor normalized as in Section~\ref{sec:special}, and the reflected wave carries away rotational energy (Figure~\ref{fig:superrad}). For a scalar wave with $\ell=m=1$ at $a=0.99M$ and $M\omega=0.40$ the amplification is $|S|^2-1=0.35\%$; for a gravitational wave with $\ell=m=2$ at $M\omega=0.84$ it is $55\%$. Finally, since $\Binc\propto D_\ell$ by Eq.~\eqref{eq:Bincref}, the quasinormal modes, the frequencies at which $\Binc=0$ for real $\ell$, are also zeros of $D_\ell$ (where $\mathcal K_\nu$ and $A^\nu_+$ are finite), now continued to complex $\omega$~\cite{Bautista2024,Aminov2022}: the relativistic images and the ringdown are the same resonance of the photon sphere, seen in complex angular momentum or in complex frequency.

\section{Gravitational waves scattered along the spin axis: helicity amplitudes and polarization}\label{sec:transfer}

The previous sections treated the scalar and the gravitational wave together. We now ask what is specific to the gravitational wave, and restrict ourselves to incidence along the spin axis, where only the azimuthal numbers $m=\pm2$ contribute and the exact S-matrix of Section~\ref{sec:special} can be summed at many frequencies. This section defines the amplitudes of the two helicities, three observables of the polarization and a second control; the results are in Sections~\ref{sec:schwlens}--\ref{sec:source}.

\subsection{Helicity amplitudes}
Let a plane gravitational wave of frequency $\omega$ and helicity $+2$ travel along the spin axis of the black hole, $+\hat{\bm e}_z$, so that for $a>0$ it co-rotates with the black hole. Far from the black hole the scattered wave in the direction $(\theta,\phi)$ is the sum of a part with helicity $+2$, of amplitude $f_+(\theta)$, and a part with helicity $-2$, of amplitude $g_+(\theta)$, both measured with respect to the outgoing direction and both multiplied by $\e^{\ii\omega(r_*-t)}/r$. The incident helicity $-2$ gives $f_-$ and $g_-$. In partial waves~\cite{Dolan2008b},
\begin{equation}\label{eq:fg}
\begin{gathered}
f_\pm(\theta)=\frac{1}{\ii\omega}\sum_{\ell\ge2}\mathcal S_\ell(0)\,\mathcal S_\ell(\theta)\big[S^{\rm hp}_{\ell,\pm}-1\big],\\
g_\pm(\theta)=\frac{1}{\ii\omega}\sum_{\ell\ge2}(-1)^\ell\,\mathcal S_\ell(0)\,\mathcal S_\ell(\pi-\theta)\,S^{\rm hr}_{\ell,\pm},
\end{gathered}
\end{equation}
where $\mathcal S_\ell(\theta)$ stands for the spin-weighted spheroidal harmonic ${}_{-2}S_{\ell2}(\theta;\pm a\omega)$, normalized so that the integral of $|\mathcal S_\ell|^2\sin\theta$ over $0\le\theta\le\pi$ is one, and $S^{\rm hp}_{\ell,\pm}$, $S^{\rm hr}_{\ell,\pm}$ are the helicity-preserving and helicity-reversing elements~\eqref{eq:hphr} for $m=\pm2$, with the constant Coulomb phase $\e^{\ii\varepsilon-2\ii\varepsilon\ln2\varepsilon}$ of Eq.~\eqref{eq:SP} left out. Without it the amplitudes refer to the tortoise coordinate~\eqref{eq:rstar}, and $f$ and $g$ describe the scattered wave as a function of the retarded time $t-r_*$; this is the normalization needed for the time-domain response of Section~\ref{sec:echoes}. The upper sign uses the elements with $m=+2$; the lower sign is obtained from the elements with $m=-2$ by complex conjugation, which is the replacement $\omega\to-\omega$~\cite{Dolan2008b}. This gives the counter-rotating amplitudes as the coefficients of the negative-frequency part of $\psi_4$; the amplitudes of the helicity $-2$ wave at positive frequency, which are the ones to compare with $f_+$ and $g_+$ in phase and to use in the time domain, are
\begin{equation}\label{eq:phys}
\tilde f_-=-\overline{f_-},\qquad \tilde g_-=-\overline{g_-},
\end{equation}
the minus sign coming from the prefactor $1/\ii\omega$ kept with $\omega>0$. At $a=0$ they reduce to $f_+$ and $g_+$, as parity requires; moduli are unaffected. A general direction of incidence requires all $m$ and is left for future work. For a circularly polarized incident wave the differential cross section is $|f_\pm|^2+|g_\pm|^2$. In the Born approximation, at first order in $M$~\cite{Peters1974,DeLogiKovacs1977,Dolan2008a},
\begin{equation}\label{eq:born}
f_{\rm B}=M\,\frac{\cos^4(\theta/2)}{\sin^2(\theta/2)},\qquad g_{\rm B}=M\sin^2(\theta/2),
\end{equation}
up to a common phase, so that already a point mass reverses the helicity of a gravitational wave, and does so for most of the flux scattered beyond $\theta\simeq90^\circ$.

\subsection{Three numbers for the polarization}
Write the polarization of a wave as a two-component vector in the helicity basis. The lens then acts on the polarization of the incident wave with the matrix $\big(\begin{smallmatrix}f_+&\tilde g_-\\g_+&\tilde f_-\end{smallmatrix}\big)$, up to azimuthal phases fixed by the choice of axes. For a Schwarzschild black hole $f_+=\tilde f_-\equiv f$ and $g_+=\tilde g_-\equiv g$, and the eigenstates are the two linear polarizations whose axes are fixed by the scattering plane, with amplitudes $f\pm g$. Three combinations summarize the transfer. The fraction of the scattered flux with reversed helicity, for a circularly polarized incident wave, is
\begin{equation}\label{eq:R}
\mathcal R=\frac{|g|^2}{|f|^2+|g|^2};
\end{equation}
the degree of linear polarization of the scattered wave, for an unpolarized incident wave, is
\begin{equation}\label{eq:Pi}
\Pi=\frac{2\,{\rm Re}(f\bar g)}{|f|^2+|g|^2};
\end{equation}
and the degree of circular polarization of the scattered wave, for an incident wave that is an equal superposition of the two eigenstates, that is, linearly polarized with its axes at $22.5^\circ$ to the scattering plane, is
\begin{equation}\label{eq:V}
\frac VI=\frac{2\,{\rm Im}(g\bar f)}{|f|^2+|g|^2}.
\end{equation}
With the Born amplitudes~\eqref{eq:born}, $\mathcal R_{\rm B}=[1+\cot^8(\theta/2)]^{-1}$ and $\Pi_{\rm B}=2/[\tan^4(\theta/2)+\cot^4(\theta/2)]$: a point mass scatters an unpolarized gravitational wave at $90^\circ$ into a fully linearly polarized one. Since $f_{\rm B}$ and $g_{\rm B}$ are in phase, $(V/I)_{\rm B}=0$: in the Born approximation a lens cannot turn a linearly polarized wave into a circularly polarized one. The relative phase of $f$ and $g$ in Eq.~\eqref{eq:fg} is fixed by conventions: the exact amplitudes have ${\rm arg}(g/f)\to0$ at low frequency (between $-0.019$ and $-0.026$ at $M\omega=0.01$ for $60^\circ\le\theta\le175^\circ$), so that the eigen-amplitudes are $f\pm g$ and not $f\pm\ii g$.

For a Kerr black hole the two helicities are no longer equivalent. A difference of the moduli, $|f_+|\neq|\tilde f_-|$, is a circular dichroism, which polarizes an unpolarized wave circularly~\cite{Dolan2008b}; a difference of the phases is a circular birefringence, which rotates the plane of a linearly polarized wave by
\begin{equation}\label{eq:chi}
\chi=\tfrac14\,{\rm arg}\big(f_+/\tilde f_-\big)\qquad({\rm mod}\ 90^\circ),
\end{equation}
measured about the direction of the outgoing wave, since a rotation of the axes by $\chi$ multiplies the two helicity components of a spin-2 wave by $\e^{\mp2\ii\chi}$. The same expressions with $g_+$ and $\tilde g_-$ hold where the reversing channel dominates.

Exactly backwards only $g$ survives. A wave of helicity $+2$ incident along $+\hat{\bm e}_z$ carries $J_z=+2$; a wave leaving along $-\hat{\bm e}_z$ with the same $J_z$ has helicity $-2$ with respect to its own direction, and likewise for the other helicity. Since an axisymmetric lens conserves $J_z$, $f_\pm(\pi)=0$, which in Eq.~\eqref{eq:fg} is the zero of ${}_{-2}S_{\ell2}$ at $\theta=\pi$, and the whole backward amplitude is $g_\pm(\pi)$. Geometric optics, which transports the helicity along each ray, therefore gives no backward intensity at all; this is the zero at the centre of the $J_4^2$ glory~\cite{Matzner1985}.

\subsection{Control and approximations}
The frequency scans use a direct double-precision integration of the radial Teukolsky equation, which reproduces the MST S-matrix to $3\times10^{-10}$; the method, the summation of the partial waves and the definition of the pulses of Sections~\ref{sec:schwlens} and~\ref{sec:kerr} are in Appendix~\ref{app:method}.

Besides the control $H=1$ we use a simpler one, a reflecting point mass: a unitary S-matrix with the Coulomb phase and the helicity phase of Eq.~\eqref{eq:h} and no horizon or photon sphere,
\begin{equation}\label{eq:control}
S^{\rm hp}_{\ell}=\frac{\Gamma(\ell+1-\ii\varepsilon)}{\Gamma(\ell+1+\ii\varepsilon)}\,\frac{\mathfrak h_\ell/|\mathfrak h_\ell|}{\sqrt{1+144M^2\omega^2/\Cs_\ell^2}},\qquad S^{\rm hr}_\ell=\frac{12\ii M\omega}{\Cs_\ell}S^{\rm hp}_\ell,
\end{equation}
with $\mathfrak h_\ell$ the helicity factor~\eqref{eq:h} at $\nu=\ell$ and $\Cs_\ell=(\ell-1)\ell(\ell+1)(\ell+2)$, expressed in the same $r_*$ normalization as the exact elements. It reproduces the Born amplitudes~\eqref{eq:born} at low frequency, and its backward amplitude stays between $0.96M$ and $1.06M$ over the whole band. It differs from the far factor of Section~\ref{sec:special}, the control $H=1$, by the renormalization $\nu-\ell$ of the angular momentum and by the satellite factor $\sigma$, that is, by the post-Minkowskian corrections beyond the Coulomb phase; comparing the two separates the higher-order weak-field effects from those of the horizon and the photon sphere.

The approximations are therefore the following: truncation of the partial-wave sums at $\ell=40$, harmless for $\theta\ge30^\circ$; incidence along the spin axis for the Kerr black hole; band-limited pulses; and, for a source near the lens, the plane-wave mapping~\eqref{eq:echo} with the conditions stated in Section~\ref{sec:bound}.

\section{Schwarzschild lens: what the spin of the wave changes}\label{sec:schwlens}
For a Schwarzschild black hole the two helicities are equivalent, and everything that distinguishes the gravitational wave from the scalar one comes from the helicity-reversing channel and from the spin-dependent term of the Regge-Wheeler potential. The reversing amplitude $g$ is carried almost entirely by the quadrupole, so it is the first thing the horizon removes when the frequency grows. This one fact has three observable consequences. It controls the backward amplitude. It limits the conversion of linear into circular polarization to the edge of the backward cone. And it switches off the backward glory that a scalar wave would have. The spin-dependent term of the potential, in turn, shifts the Regge poles of the photon sphere, so that the echoes of a gravitational wave come earlier and decay more slowly than those of a scalar wave, by an amount that a Bohr-Sommerfeld law predicts.
\subsection{The reversing channel is the reflection of the quadrupole}\label{sec:quad}
At $\theta=\pi$ and $a=0$ the harmonics in Eq.~\eqref{eq:fg} take the values $\mathcal S_\ell(0)^2=(2\ell+1)/2$, and with Eq.~\eqref{eq:hphr} the backward amplitude becomes a sum over the helicity-preserving elements weighted by $1/\Cs_\ell$,
\begin{equation}\label{eq:gpi}
\begin{split}
g(\pi)&=6M\sum_{\ell\ge2}(-1)^\ell\,\frac{2\ell+1}{\Cs_\ell}\,S^{\rm hp}_\ell,\qquad \Cs_\ell=(\ell-1)\ell(\ell+1)(\ell+2),\\
&=\frac54M\,S^{\rm hp}_2-\frac{7}{20}M\,S^{\rm hp}_3+\frac{3}{20}M\,S^{\rm hp}_4-\dots
\end{split}
\end{equation}
For $S^{\rm hp}_\ell\to1$ the sum is $M$, the Born value~\eqref{eq:born}, and of it the quadrupole alone contributes $\frac54M$. The weight $1/\Cs_\ell\simeq\ell^{-4}$ makes $g$ a quantity of the lowest partial waves at every angle, and this has a direct consequence: when the frequency is high enough for the quadrupole to cross the barrier and be absorbed, the reversing channel disappears (Table~\ref{tab:gpi}). Up to $M\omega=0.3$ the backward amplitude stays close to the Born value, and is even slightly larger, which is a far-zone effect: with $H=1$ it is $1.13M$ at $M\omega=0.3$, and $1.12M$ come already from the renormalized angular momentum, $S^\nu\mathfrak h$. Between $M\omega=0.3$ and $0.5$ the reflection probability of the quadrupole falls from $0.95$ to $0.0155$ and $|g(\pi)|$ by a factor $2.6$, and the absorption of $\ell=3,4,\dots$ continues the descent, down to $0.084M$ at $M\omega=1$ and $0.015M$ at $2$. (A sum over partial waves of $g(\pi)$ was used in ref.~\cite{Dolan2008b} for a rapidly rotating black hole; Eq.~\eqref{eq:gpi} gives its weights in closed form.)

\begin{figure}[t]
\centering
\includegraphics[width=\textwidth]{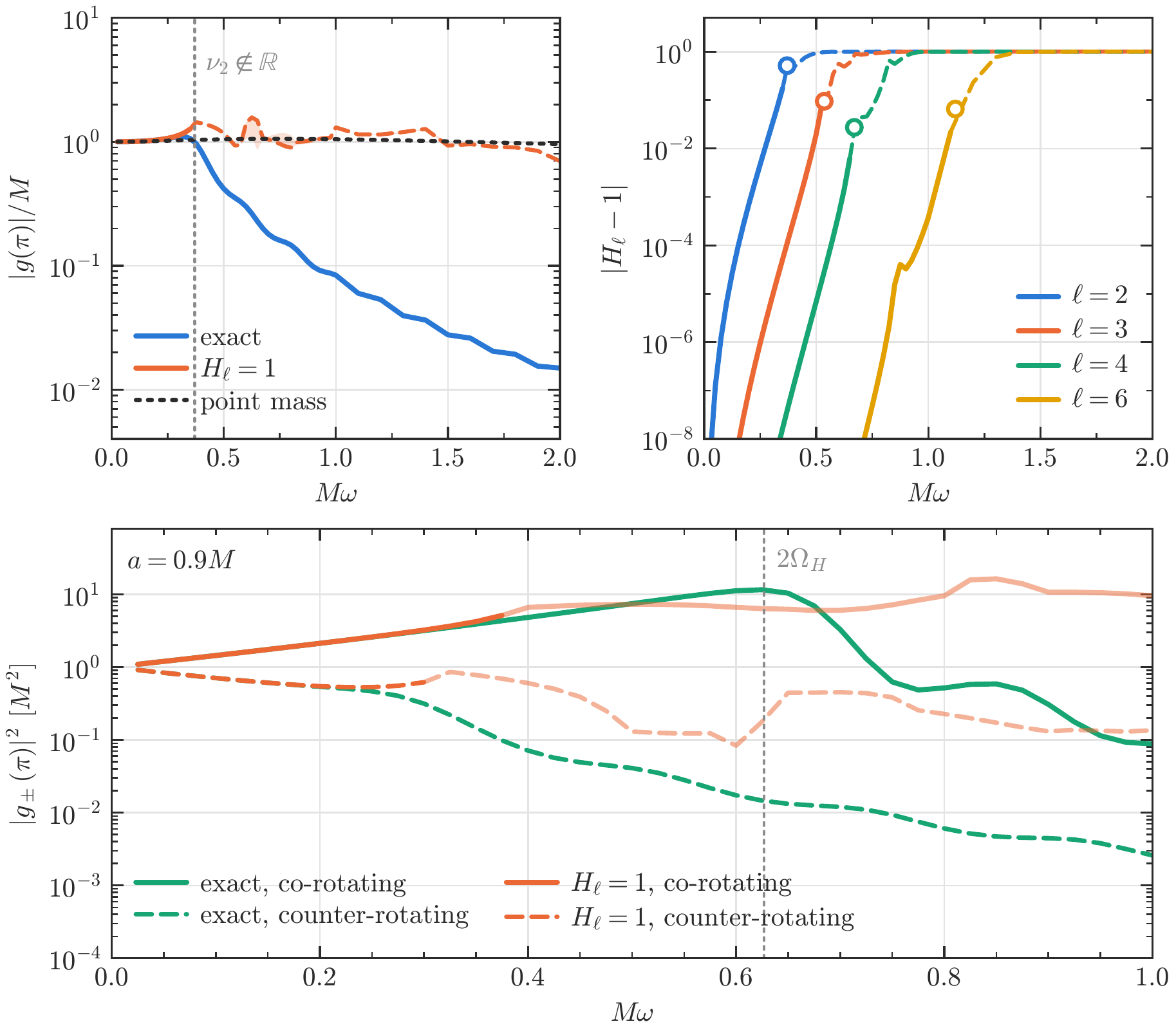}
\caption{\label{fig:control}The control $H=1$ for a gravitational wave incident along the axis. Top left: backward amplitude of a Schwarzschild black hole, exact (blue), with $H=1$ (orange, dashed above $M\omega=0.37$; the band and the small jumps come from the choice of root in the short intervals of real $\nu$, Section~\ref{sec:special}) and for the reflecting point mass of Eq.~\eqref{eq:control} (dotted); the vertical line marks the frequency above which $\nu$ is complex for $\ell=2$. Top right: distance of the inner factor from one for $\ell=2,3,4,6$ ($s=-2$, $a=0$), dashed where $\nu$ is complex, with open circles at the onset. Bottom: backward cross section of the co-rotating (solid) and counter-rotating (dashed) helicity for $a=0.9M$, exact (green) and with $H=1$ (orange, lighter where $\nu$ of the quadrupole is complex); the dotted line marks $2\Omega_H$.}
\end{figure}

The control $H=1$ shows that this is the work of the inner factor alone (Figure~\ref{fig:control}, top left). Below $M\omega=0.37$, where $\nu$ is real for every partial wave, the exact and the $H=1$ amplitudes agree to $0.4\%$ at $M\omega=0.25$, and the exact one is $16\%$ lower at $0.35$, when the quadrupole starts to be absorbed. Above it the control stays between $0.7M$ and $1.6M$ up to $M\omega=2$, whatever the choice of root, and the reflecting point mass~\eqref{eq:control} between $0.96M$ and $1.06M$; at $M\omega=1$ and $2$ the backward intensity of the black hole is $6\times10^{-3}$ and $2\times10^{-4}$ of that of the point mass. The same happens away from the backward direction: at $M\omega=1$ the fraction of the flux scattered at $150^\circ$ with reversed helicity is $0.41$ with $H=1$, $1.00$ for the point mass and below $10^{-3}$ for the black hole. The inner factor itself (Figure~\ref{fig:control}, top right) differs from one by less than $10^{-6}$ for $\ell=3$ up to $M\omega=0.25$, and becomes of order one near $M\omega=0.4$ for $\ell=2$ and near $0.6$ for $\ell=3$, the frequencies at which the horizon absorbs half of each partial wave.

\begin{table}[t]
\centering\footnotesize\setlength{\tabcolsep}{4pt}
\begin{tabular}{ccccccc}
\toprule
$M\omega$ & $|g(\pi)|/M$ & $|H_2|^2$ & $|H_3|^2$ & $H=1$ & point mass & $|g(\pi)|^2/|f_{\rm sc}(\pi)|^2$\\
\midrule
0.05 & 1.001 & 1.000 & 1.000 & 1.001 & 1.001 & 0.53\\
0.25 & 1.063 & 0.992 & 1.000 & 1.068 & 1.020 & 0.14\\
0.30 & 1.098 & 0.945 & 1.000 & 1.131 & 1.027 & 0.12\\
0.40 & 0.835 & 0.310 & 0.999 & 1.41 & 1.039 & 0.060\\
0.50 & 0.418 & 0.0155 & 0.972 & 1.17 & 1.048 & $1.1\times10^{-2}$\\
0.60 & 0.300 & $7\times10^{-4}$ & 0.514 & 1.05--1.46 & 1.054 & $5.1\times10^{-3}$\\
0.75 & 0.160 & $<10^{-4}$ & 0.008 & 0.96--1.17 & 1.057 & $1.2\times10^{-3}$\\
1.00 & 0.084 & $<10^{-4}$ & $<10^{-4}$ & 1.31 & 1.049 & $2.3\times10^{-4}$\\
2.00 & 0.015 & $<10^{-4}$ & $<10^{-4}$ & 0.70 & 0.958 & $3.4\times10^{-6}$\\
\bottomrule
\end{tabular}
\caption{\label{tab:gpi}Backward amplitude of a gravitational wave scattered by a Schwarzschild black hole. $|H_\ell|^2=|S^{\rm hp}_\ell|^2+|S^{\rm hr}_\ell|^2$ is the reflection probability of the partial wave $\ell$; the fifth and sixth columns give $|g(\pi)|/M$ for the control $H=1$ of Section~\ref{sec:special}, unique below $M\omega=0.37$, with the range given by the two choices of root where they differ, and for the reflecting point mass of Eq.~\eqref{eq:control}; the last column is the ratio of the backward cross section to that of a scalar wave of the same frequency, of amplitude $f_{\rm sc}$, Eq.~\eqref{eq:fpw}.}
\end{table}

\begin{figure}[t]
\centering
\includegraphics[width=\textwidth]{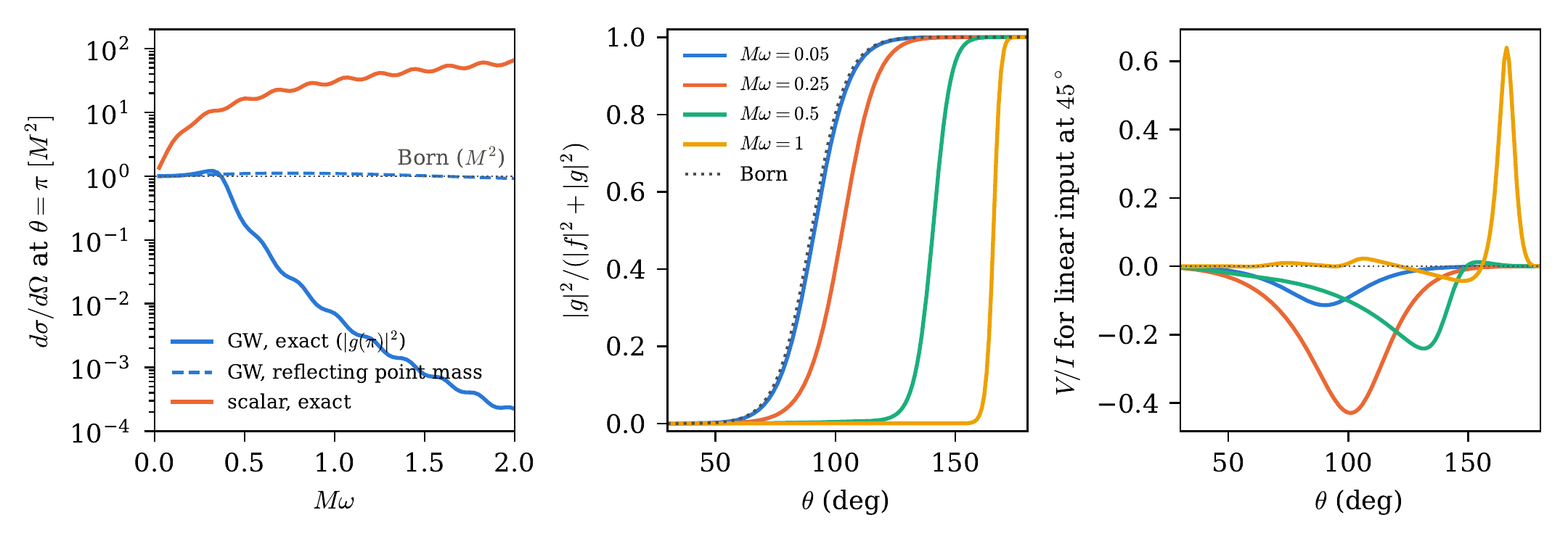}
\caption{\label{fig:pol}Schwarzschild lens. Top: backward cross section of a gravitational wave (solid blue), of the reflecting point mass of Eq.~\eqref{eq:control} (dashed), and of a scalar wave (orange); the Born value is $M^2$. Bottom left: fraction of the scattered flux with reversed helicity, Eq.~\eqref{eq:R}, and its Born value. Bottom right: degree of circular polarization of the scattered wave, at the same frequencies, for an incident wave linearly polarized with its axes at $22.5^\circ$ to the scattering plane, Eq.~\eqref{eq:V}; it vanishes in the Born approximation.}
\end{figure}

Away from the backward direction the same mechanism acts on $\mathcal R$ (Figure~\ref{fig:pol}, bottom left). At low frequency $\mathcal R$ follows the Born curve, which crosses $\frac12$ at $\theta\simeq90^\circ$; as the frequency rises the crossing moves backwards, to $103^\circ$, $141^\circ$, $166^\circ$ and $175^\circ$ for $M\omega=0.25$, $0.5$, $1$ and $2$. Above $M\omega\simeq0.4$ the scattered wave keeps its helicity at all angles except inside a backward cone, whose half-opening shrinks to $39^\circ$, $14^\circ$ and $5^\circ$. Accordingly, an unpolarized wave scattered at $90^\circ$ comes out with $\Pi=0.99$ at $M\omega=0.05$, as in the Born limit, $0.62$ at $0.25$, and at most $0.07$ in modulus above $0.4$.

\subsection{Conversion of linear into circular polarization}
In the Born limit $f$ and $g$ are in phase and $V/I=0$. Beyond it they are not, because the two parities, whose amplitudes are $f\pm g$, have S-matrices that differ in each partial wave by the phase of $(\mathcal C+12\ii M\omega)/(\mathcal C-12\ii M\omega)$, Eq.~\eqref{eq:SP}, which for the quadrupole is $2\arctan(M\omega/2)$. At low frequency ${\rm arg}(g/f)\simeq-(1.9$--$2.6)M\omega$, depending on the angle, and a wave linearly polarized at $22.5^\circ$ to the scattering plane is partly turned into a circularly polarized one (Figure~\ref{fig:pol}, bottom right), the most near the crossing angle of $\mathcal R$, where $|f|\simeq|g|$: $|V/I|=0.11$ at $90^\circ$ for $M\omega=0.05$, $0.43$ at $101^\circ$ for $0.25$, $0.24$ at $131^\circ$ for $0.5$, $0.64$ at $166^\circ$ for $1$ and $0.90$ at $175^\circ$ for $2$, with a change of sign between $M\omega=0.5$ and $0.75$. This is a linear birefringence of the lens; it is absent for a scalar wave and for an electromagnetic wave, whose two parities have the same S-matrix on a Schwarzschild black hole.

The conversion is not, however, an effect of the horizon or of the photon sphere. The two controls give it as well: at $M\omega=0.25$ the maximum of $|V/I|$ is $0.42$ at $101^\circ$ with $H=1$ and $0.52$ at $90^\circ$ for the reflecting point mass, and at $M\omega=0.75$, $1$ and $2$ both reach $0.95$ or more, at angles between $93^\circ$ and $138^\circ$. What the horizon does is to confine the conversion to the edge of the backward cone, the only place where the reversing channel survives: at $M\omega=1$, $|V/I|$ is below $0.01$ at $90^\circ$ and $120^\circ$ for the black hole, against $0.72$ and $0.38$ for the point mass.

\subsection{A dark glory}
The scalar backward cross section grows with frequency, from $1.9M^2$ at $M\omega=0.05$ to $30M^2$ at $1$ and $66M^2$ at $2$: it is the glory of a scalar wave, $\propto\omega J_0^2$ near $\theta=\pi$. The gravitational wave has no glory on the axis, because there only $g$ survives (the zero of the $J_4^2$ profile~\cite{Matzner1985}) and $g$ is removed by absorption at the horizon. The ratio of the two backward cross sections falls from $0.14$ at $M\omega=0.25$ to $3.4\times10^{-6}$ at $2$ (Table~\ref{tab:gpi} and Figure~\ref{fig:pol}, top). The helicity-preserving glory exists, but on a ring, since $f$ vanishes on the axis and becomes comparable to $g$ only at the edge of the backward cone. For the source of Section~\ref{sec:bound} this means that a scalar estimate of the near-side echo at exact conjunction is too large by two to five orders of magnitude in intensity for $0.5\le M\omega\le2$, and that the echo has, exactly at conjunction, the handedness of the direct signal and, outside the cone, the opposite one.

\subsection{The echo train and the spin-2 Regge poles}\label{sec:echoes}
\begin{figure}[t]
\centering
\includegraphics[width=\textwidth]{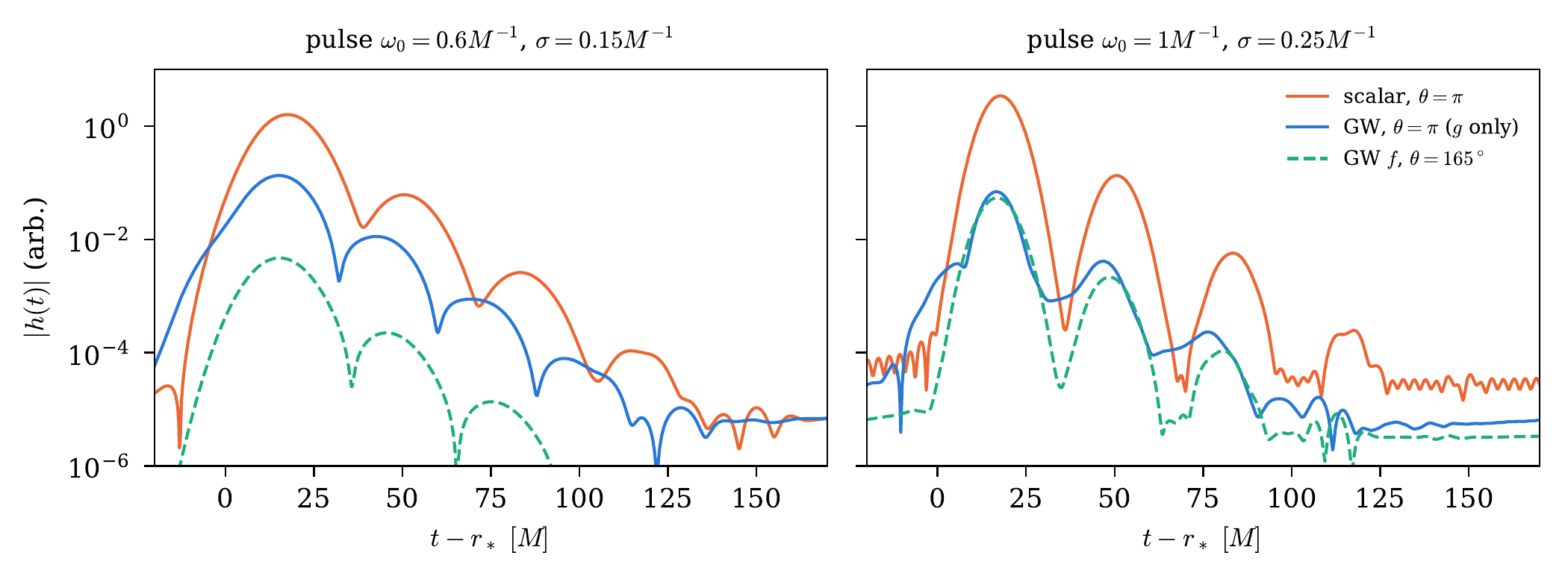}
\caption{\label{fig:echo}Backward response of a Schwarzschild black hole to a Gaussian pulse, as a function of retarded time. Orange: scalar wave at $\theta=\pi$; blue: gravitational wave at $\theta=\pi$, where only the reversing channel contributes; green, dashed: helicity-preserving channel at $\theta=165^\circ$. The floor near $10^{-5}$ comes from the truncation of the band at $M\omega=2$.}
\end{figure}

A pulse scattered backwards returns as a train of echoes, one per winding around the photon sphere (Figure~\ref{fig:echo}). As in Section~\ref{sec:images}, each winding multiplies the contribution of the fundamental Regge pole by $\e^{2\pi\ii\lambda_0}$: the amplitude falls by $\e^{-2\pi{\rm Im}\,\lambda_0}$ and the echo is delayed by $2\pi\,\partial_\omega{\rm Re}\,\lambda_0$, which in the photon-sphere limit $\lambda_0=3\sqrt3M\omega+\ii/2$ are $\e^{-\pi}=0.043$ and $2\pi b_c=32.6M$. The scalar poles stay within ten per cent of these values down to $M\omega=0.25$; the gravitational ones reach them only slowly (Table~\ref{tab:regge}). At $M\omega=0.25$, per winding the gravitational echo loses a factor $0.146$ instead of $0.039$, and the echoes are $22.6M$ apart instead of $32.7M$; at this frequency the delay is shorter than the period of the wave, $25M$, so that the pole gives the period and the decay of a ringing tail rather than of separate pulses. It is the same physics that makes the quadrupole quasinormal mode, $M\omega=0.3737-0.0890\ii$, ring at a lower frequency and for longer than its eikonal estimate~\cite{BertiCardosoStarinets2009}: the Regge--Wheeler barrier, with its $-6M/r^3$ term, is lower and flatter at its top than the scalar one (for $\ell=2$ its maximum is $0.151M^{-2}$ against $0.247M^{-2}$, with half the curvature in $r_*$).

The time-domain response confirms these values. For a Gaussian pulse centred at $M\omega_0=0.6$ with width $M\sigma_\omega=0.15$ in frequency, Eq.~\eqref{eq:pulse}, the gravitational echoes are $27.5$, $26.7$ and $26.4M$ apart and decrease by $0.084$, $0.078$ and $0.090$, the scalar ones by $32.9$ and $32.8M$ and by $0.038$ and $0.042$; for $M\omega_0=1$ and $M\sigma_\omega=0.25$ the gravitational echoes are $30.1$ and $29.7M$ apart, with factors $0.059$ and $0.056$. These are the pole values at a frequency somewhat below $\omega_0$, since the backward amplitude falls steeply with frequency and weights the low end of the pulse. At equal incident amplitude the gravitational echoes are $3$ to $12$ times weaker than the scalar ones at $M\omega_0=0.6$, and $30$ to $50$ times at $M\omega_0=1$.

\subsection{A Bohr--Sommerfeld law for the echoes}\label{sec:bslaw}
The difference between the two spins can be predicted without solving the wave equation. At large frequency the Regge poles of a Schwarzschild black hole have the expansion~\cite{DolanOttewill2009}
\begin{multline}\label{eq:BSexp}
\lambda_n=3\sqrt3\,M\omega+\ii\alpha+\frac{60\alpha^2+144s^2-29}{1296\sqrt3\,M\omega}\\-\ii\alpha\,\frac{1220\alpha^2+6912s^2-1357}{419904\,(M\omega)^2}+\mathcal O\big((M\omega)^{-3}\big),\qquad \alpha=n+\tfrac12,
\end{multline}
in which the spin of the wave enters only through $s^2$, from the term $(1-s^2)2M/r^3$ of the Regge--Wheeler potential. At the photon sphere this term lowers the top of the barrier by $2s^2/(81M^2)$, which shifts the real part of the pole by $s^2/(9\sqrt3M\omega)$, and it flattens the top, which reduces the imaginary part by $4\alpha s^2/[243(M\omega)^2]$. For the fundamental family the delay between echoes, $t_{\rm echo}$, and the amplitude ratio per winding are then
\begin{equation}\label{eq:BSlaw}
t_{\rm echo}\simeq2\pi M\Big[\sqrt{27}-\frac{72s^2-7}{648\sqrt3\,(M\omega)^2}\Big],\qquad
\e^{-2\pi{\rm Im}\lambda_0}\simeq\e^{-\pi}\exp\Big[\frac{\pi(1728s^2-263)}{104976\,(M\omega)^2}\Big],
\end{equation}
that is $t_{\rm echo}\simeq32.65M-1.573M/(M\omega)^2$ and a ratio $\e^{-\pi}\e^{0.199/(M\omega)^2}$ for a gravitational wave, against $32.65M+0.039M/(M\omega)^2$ and $\e^{-\pi}\e^{-0.008/(M\omega)^2}$ for a scalar wave: the echoes of a gravitational wave come earlier and decay more slowly. Eq.~\eqref{eq:BSlaw} is accurate to $0.6\%$ in the delay and $2\%$ in the ratio at $M\omega=1$, but it fails at $M\omega\lesssim0.5$.

\begin{figure}[t]
\centering
\includegraphics[width=\textwidth]{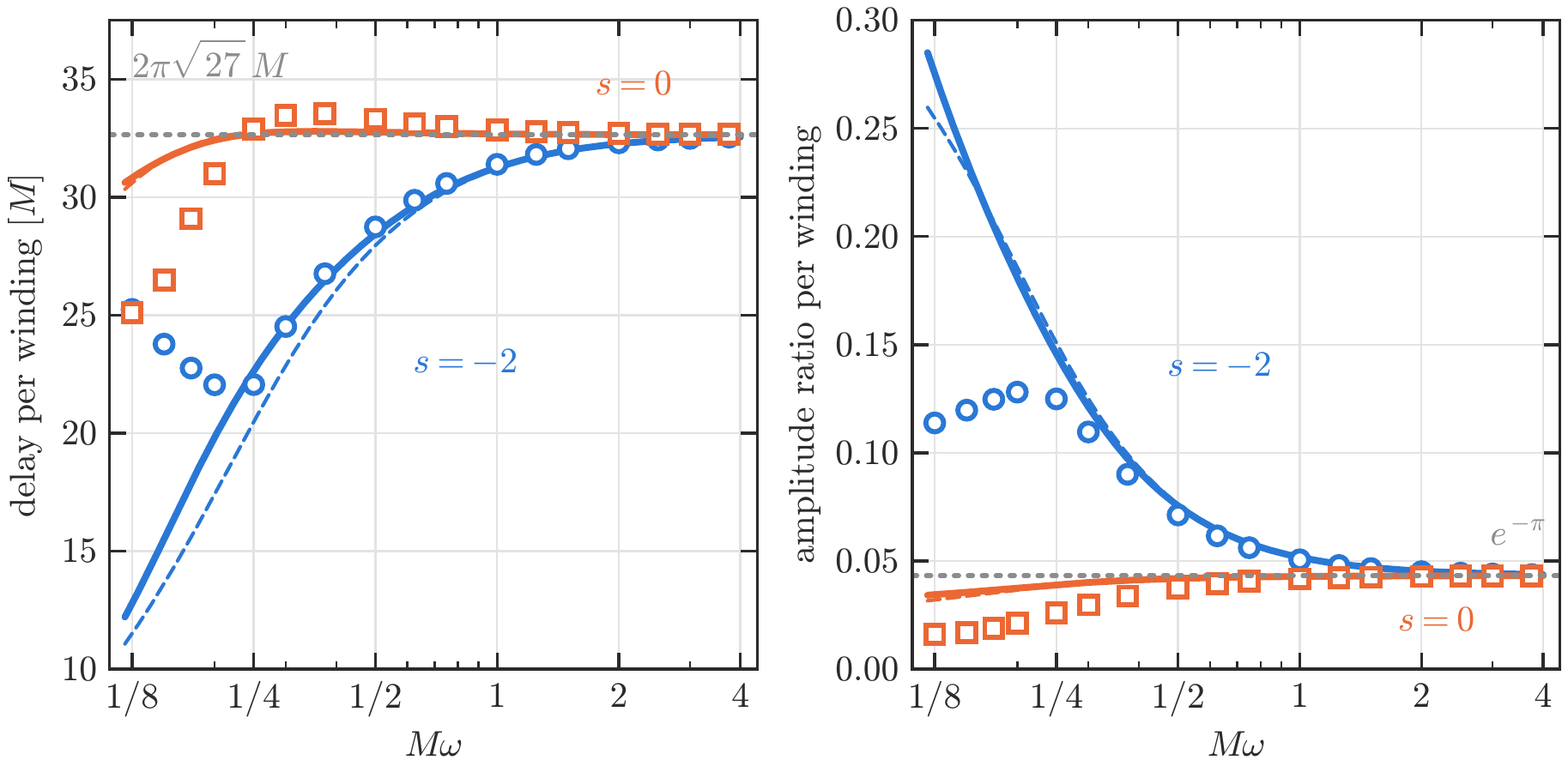}
\caption{\label{fig:bs}Echoes from the fundamental Regge pole of a Schwarzschild black hole as a function of frequency, for gravitational (blue) and scalar (orange) waves. Left: delay between successive echoes, $2\pi\partial_\omega{\rm Re}\,\lambda_0$; right: amplitude ratio between successive echoes, $\e^{-2\pi{\rm Im}\lambda_0}$. Lines: exact poles; symbols: Bohr--Sommerfeld condition~\eqref{eq:BS}; thin dashed lines: the resummed form $(\lambda_0-\ii/2)^2=27(M\omega)^2+(72s^2-7)/108+\ii(263-1728s^2)/(3888\lambda_0)$ of Eq.~\eqref{eq:BSexp}, whose accuracy below $M\omega=1$ is empirical. Dotted lines: photon-sphere values.}
\end{figure}

The Bohr--Sommerfeld condition~\eqref{eq:BS} extends this to lower frequency. At large $\omega$ it reproduces the terms in $s^2$ of Eq.~\eqref{eq:BSexp} exactly, its errors being the first quantum corrections, which do not depend on the spin. Solved at each frequency between the complex turning points of the Regge--Wheeler potential (Figure~\ref{fig:bs}), it gives the delay between the echoes of a gravitational wave to $1\%$ for $M\omega\ge0.5$ and to $2.6\%$ at $M\omega=0.25$, and their amplitude ratio to $6\%$ and $14\%$. Below $M\omega\simeq0.2$ it fails, for a simple reason: when ${\rm Re}\,\lambda_0<1.80$ the Regge--Wheeler potential becomes negative near the horizon, a third turning point appears and the top of the barrier moves out to $4$--$5M$, so that the trapped worldline is no longer confined near the photon sphere. Notice that the rule works for the real, Regge--Wheeler form of the operator: applied to the complex Teukolsky potential it gives the delay but not the damping, which is off by $27\%$ at $M\omega=0.5$. Within these limits the period and the decay of the echoes follow from the turning points of a real potential, which is what a template of the echo train needs.

\section{Kerr lens: incidence along the spin axis}\label{sec:kerr}
When the black hole rotates, the two helicities are no longer equivalent: for incidence along the spin axis the co-rotating wave has $m=+2$ and the counter-rotating one $m=-2$. In this section we study how each helicity is reflected by the potential barrier and absorbed at the horizon, why the co-rotating echo rings at the quadrupole quasinormal frequency, and how frame dragging rotates the polarization from one echo to the next.

\subsection{A mirror for the co-rotating helicity}
On the axis the incident helicity selects the azimuthal number, $m=+2$ for the co-rotating and $m=-2$ for the counter-rotating wave, and the flux of each partial wave into the horizon is proportional to $k=\omega-m\Omega_H$~\cite{TeukolskyPress1974}. Below $\omega=2\Omega_H$ every co-rotating partial wave has $k<0$ and is amplified, whatever its $\ell$: at $a=0.99M$ the smallest reflection probability among $2\le\ell\le40$ is $1.000000$ at $M\omega=0.5$, $0.8$ and $0.85$, while at $M\omega=0.9>2\Omega_H=0.868/M$ the quadrupole reflects only $0.078$. The counter-rotating quadrupole is instead absorbed earlier than on a Schwarzschild black hole, and reflects one half at $M\omega=0.33$, $0.30$ and $0.30$ for $a/M=0.5$, $0.9$ and $0.99$, against $0.377$ at $a=0$. Through the backward amplitude, Eq.~\eqref{eq:fg} at $\theta=\pi$ (Eq.~\eqref{eq:gpi} for $a=0$), this makes the backward echo of the co-rotating helicity bright up to $2\Omega_H$ and that of the counter-rotating one dark above $M\omega\simeq0.3$ (Figure~\ref{fig:kerr}, left). At $a=0.9M$ the co-rotating backward cross section reaches $11.6M^2$ at $M\omega=0.625$, which is $2\Omega_H$ to the precision of the scan, and $790$ times the counter-rotating one; at $a=0.99M$ it reaches $20.2M^2$ at $M\omega=0.75$, as in ref.~\cite{Dolan2008b}, with a ratio up to $3.4\times10^3$ at $0.8$, while a Schwarzschild black hole gives at most $1.21M^2$. Above $2\Omega_H$ it falls quickly, to $0.38M^2$ at $M\omega=1$ for $a=0.99M$. At low frequency the asymmetry tends to the weak-field one, $|g_+|^2/|g_-|^2=1.48$ at $M\omega=0.05$ and $a=0.99M$, consistent with the coefficient $4a\omega$ of refs.~\cite{Dolan2008b,Bautista2023}.

It is natural to attribute the bright co-rotating echo to superradiance~\cite{Starobinsky1973,TeukolskyPress1974}. The control $H=1$ shows that this is not the case (Figure~\ref{fig:control}, bottom). Up to $M\omega\simeq0.4$ the $\nu$ of the co-rotating quadrupole is real and the control is unique; above it $\nu$ is complex and the control is the geometric mean of Section~\ref{sec:special}, which does not depend on the root. At $a=0.9M$ the co-rotating backward cross section with $H=1$ is $2.60M^2$ at $M\omega=0.25$ and $7.30M^2$ at $0.5$, against $2.59M^2$ and $7.47M^2$ for the black hole: its growth from $1.2M^2$ at low frequency comes from the far factor, that is, from frame dragging and from the renormalized angular momentum. The modulus of the inner factor exceeds one by at most $3\%$ ($|H_{2,+2}|=1.031$ at $M\omega=0.575$, and $|H_{3,+2}|-1<3\times10^{-6}$). The further rise to $11.6M^2$ at $2\Omega_H$, a factor $1.8$ above the control, comes from the phase of $H_{2,+2}$, which turns by $2.3$ radians between $M\omega=0.5$ and $0.625$ as the frequency approaches the $\ell=m=2$ quasinormal frequency. Above $2\Omega_H$ the inner factor removes the quadrupole and the echo goes dark, $0.088M^2$ at $M\omega=1$ against $9.6M^2$ with $H=1$. What makes the Kerr black hole a mirror for the co-rotating helicity is therefore that it absorbs none of its partial waves below $2\Omega_H$, not that it amplifies them.

The co-rotating quadrupole is also where helicity reversal is strongest. The Teukolsky--Starobinsky constant of $\ell=m=2$ decreases with $a\omega$: at $a=0.99M$ and $M\omega=0.8$, $\Cs=7.8$ instead of $24$ and $|S^{\rm hr}/S^{\rm hp}|=12M\omega/\Cs=1.22$, so that inside this partial wave, which superradiance amplifies by $48\%$ (Figure~\ref{fig:superrad}), the reversed helicity carries more flux than the preserved one.

\subsection{The lens rings}
\begin{figure}[t]
\centering
\includegraphics[width=\textwidth]{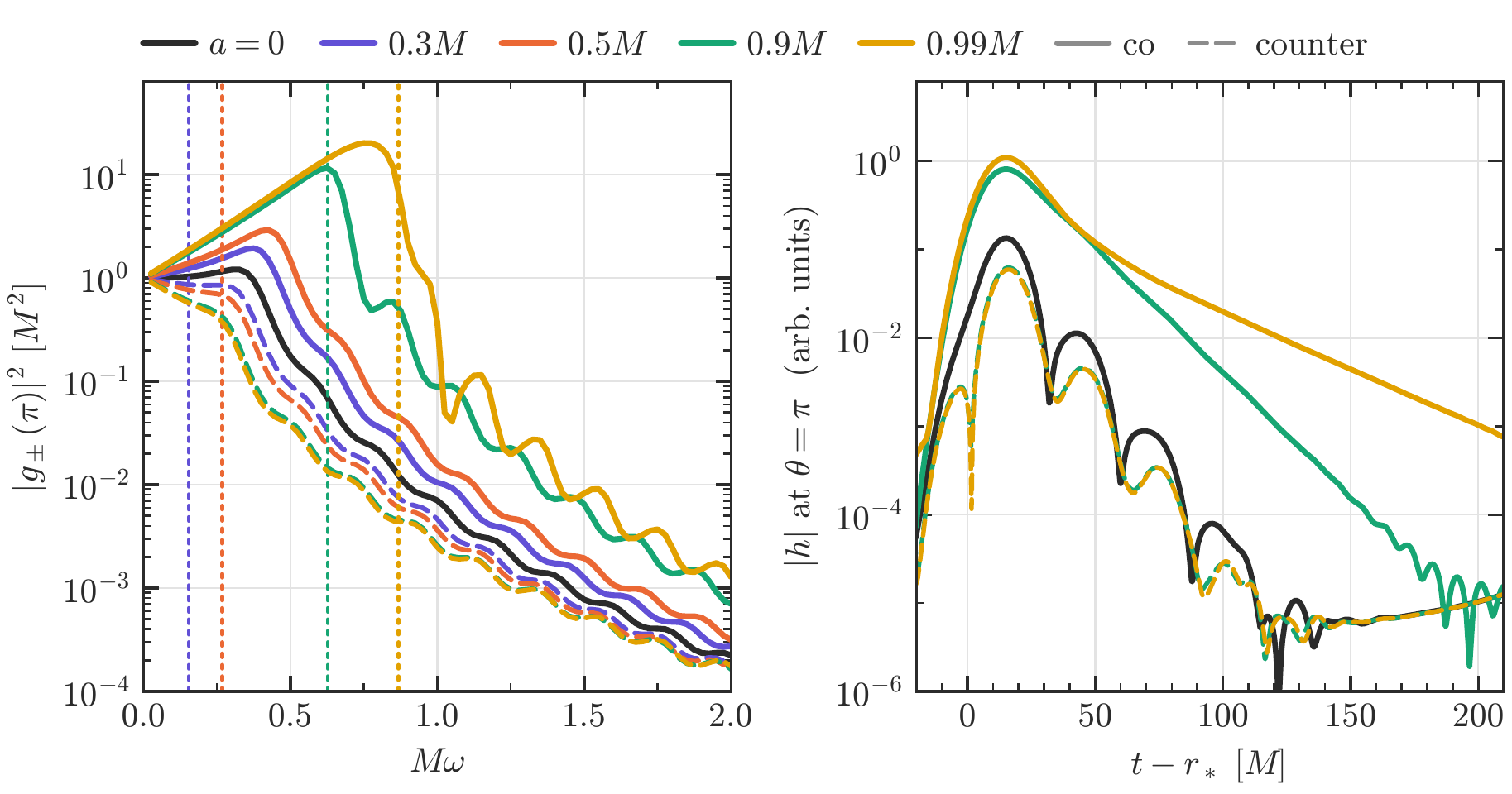}
\caption{\label{fig:kerr}Kerr lens, incidence along the spin axis. Left: backward cross section for the co-rotating (solid) and counter-rotating (dashed) helicity; the dotted vertical lines mark $\omega=2\Omega_H$, below which no co-rotating partial wave is absorbed. Right: backward response to a pulse with $M\omega_0=0.6$, $M\sigma_\omega=0.15$; the co-rotating echo rings at the fundamental $\ell=m=2$ quasinormal frequency of the lens.}
\end{figure}

The echo of the co-rotating helicity is not a train of separate pulses but a ringing (Figure~\ref{fig:kerr}, right). Fitting the backward response to a pulse with $M\omega_0=0.6$, $M\sigma_\omega=0.15$ between $t-r_*=60M$ and $170M$ gives $M\omega=0.6716-0.0649\ii$ at $a=0.9M$ and $0.870-0.030\ii$ at $a=0.99M$, against the fundamental $\ell=m=2$ quasinormal frequencies $0.67161-0.06487\ii$ and $0.87089-0.02939\ii$~\cite{Leaver1985}: the incident wave excites the fundamental co-rotating mode of the lens, which then rings for many cycles just above $2\Omega_H$, while the counter-rotating echo shows the discrete windings of Section~\ref{sec:echoes}. Backwards, the spin of the black hole decides whether there is an echo at all, while forward the prompt pulse barely feels it~\cite{He2026}.

\subsection{Rotation of the polarization from one echo to the next}
The rays that make the backward echoes for incidence along the axis wind around the black hole on nearly polar orbits, $L_z\simeq0$, whose plane is dragged by the rotation of the black hole: per revolution its node advances by
\begin{equation}\label{eq:node}
\phi_{\rm node}=\frac{2Mar_{\rm ph}}{\Delta(r_{\rm ph})}\,\tilde T_\theta,\qquad \tilde T_\theta=2\int_0^\pi\frac{\dd\theta}{\sqrt{\mathcal Q+a^2\cos^2\theta}},
\end{equation}
where $r_{\rm ph}$ is the radius of the spherical photon orbit with $L_z=0$, the root of $r^3-3Mr^2+a^2r+a^2M=0$ between $2M$ and $3M$, $\mathcal Q$ its Carter constant in units of the squared energy, and $\tilde T_\theta$ the Mino-time period of its polar motion~\cite{Teo2003}. We find $\phi_{\rm node}=13.9^\circ$, $42.3^\circ$, $72.7^\circ$, $151.7^\circ$ and $178.5^\circ$ for $a/M=0.1$, $0.3$, $0.5$, $0.9$ and $0.99$, and $\phi_{\rm node}\simeq2.42\,a/M$ radians for small $a$; it is also the angle by which successive images of the photon ring rotate for an observer on the spin axis, $\phi_{\rm node}=2(\delta_0-\pi)$ in the notation of ref.~\cite{GrallaLupsasca2020}. A spin-2 wave carried along an orbit whose plane turns by $\phi_{\rm node}$ has its polarization turned by the same angle, its two helicity components acquiring the relative phase $4\phi_{\rm node}$, and since the linear polarization of a spin-2 wave returns to itself after $90^\circ$, the observable rotation between successive echoes is $\phi_{\rm node}$ modulo $90^\circ$. The node advances in the sense of rotation of the black hole, counter-clockwise about $+\hat{\bm e}_z$; about the direction of motion of the backward echo, $-\hat{\bm e}_z$, which is the axis about which $\chi$ of Eq.~\eqref{eq:chi} is measured, the same rotation is clockwise. The expected change of $\chi$ from one echo to the next is therefore $-\phi_{\rm node}$ modulo $90^\circ$: $-42.3^\circ$, $+17.3^\circ$, $+28.3^\circ$ and $+1.5^\circ$ for $a/M=0.3$, $0.5$, $0.9$ and $0.99$.

\begin{figure}[t]
\centering
\includegraphics[width=\textwidth]{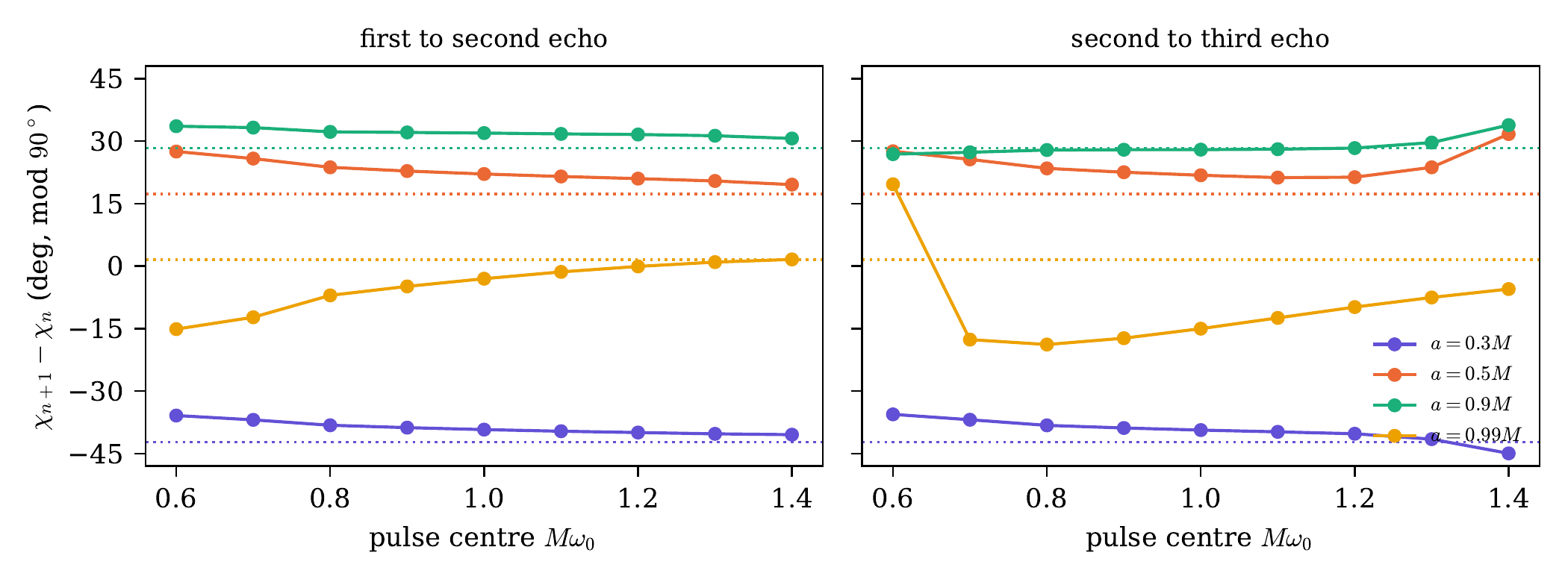}
\caption{\label{fig:rot}Rotation of the linear polarization between successive backward echoes, $\chi_{n+1}-\chi_n$ modulo $90^\circ$, in the helicity-preserving channel at $\theta=165^\circ$, as a function of the centre $\omega_0$ of the pulse (width $M\sigma_\omega=0.15$ for $M\omega_0<0.8$, $0.2$ above). Dotted lines: minus the nodal precession angle of the polar photon orbit, Eq.~\eqref{eq:node}, modulo $90^\circ$. The points at $M\omega_0\ge1.3$ in the right panel are affected by the truncation of the band at $M\omega=2$.}
\end{figure}

The exact wave calculation tests this directly. For each echo $n$ of the response to a pulse we take the two helicity components at the peak, with the positive-frequency amplitude~\eqref{eq:phys} for the counter-rotating one, and compute from them the angle $\chi_n$ as in Eq.~\eqref{eq:chi}, a quarter of the phase of their ratio. Figure~\ref{fig:rot} shows $\chi_{n+1}-\chi_n$ in the helicity-preserving channel at $\theta=165^\circ$, where the echoes are bright, as a function of the centre of the pulse. At $a=0.3M$ the rotation is the same between the first and the second and between the second and the third echo, and goes from $-35.9^\circ$ at $M\omega_0=0.6$ to $-39.3^\circ$ at $1$ and $-40.5^\circ$ at $1.4$, against $-42.3^\circ$. At $a=0.5M$ it goes from $+27.5^\circ$ to $+21.9^\circ$ and $+19.5^\circ$, towards $+17.3^\circ$. At $a=0.9M$ the rotation between the second and the third echo is $+26.9^\circ$, $+27.9^\circ$ and $+28.3^\circ$ at $M\omega_0=0.6$, $1$ and $1.2$, against $+28.3^\circ$; between the first and the second it is a few degrees larger, the first echo being still mixed with the prompt reflection. At $a=0.99M$ the first rotation goes from $-15^\circ$ at $M\omega_0=0.6$ to $-3^\circ$ at $1$ and $+1.6^\circ$ at $1.4$, against $+1.5^\circ$, while the later ones overlap the long ringing of the previous subsection. The geometric rotation is thus recovered at high frequency, and at lower frequency it carries a wave correction that the exact solution gives: at $M\omega_0=0.6$ it is $6^\circ$ for $a=0.3M$ and $10^\circ$ for $a=0.5M$, with the same sign and falling roughly as $1/\omega$, below $2^\circ$ for $a=0.9M$ between the second and the third echo, and $17^\circ$ for $a=0.99M$, where only the first rotation is available and the first echo may be mixed with the prompt reflection as it is for $a=0.9M$. In the same windings the ratio of the moduli of the two helicity components changes by factors between $1.0$ and $3.6$, a circular dichroism of the echo train that geometric optics does not have at leading order.

The rotation from one echo to the next is, to our knowledge, new. A frequency-dependent rotation of the polarization of a gravitational wave lensed by a Kerr black hole was found in ref.~\cite{Kubota2024}, from the interference of the direct and the winding rays; here the rotation is resolved echo by echo and tied to the polar photon orbits. Two points remain open: the rotation exactly backwards, in the reversing channel, which is what a source at exact conjunction would show, and a prediction of the wave correction, which should follow from the difference between the Regge poles of the two helicities on the Kerr black hole.

\section{A source orbiting the lens}\label{sec:source}\label{sec:bound}
The results so far are plane-wave amplitudes, while in practice the source of the waves, for example a binary orbiting a massive black hole, sits at a finite distance from the lens. In this section we state when the plane-wave amplitudes still apply to such a source, and translate them into what a detector would measure: the amplitude, delay and polarization of the echo relative to the direct signal, and the frequency bands in which they fall.

Let the source sit at a distance $d$ from the lens and let the observer be far away. The wave that the source sends towards the lens can be treated as a plane wave over the region that produces the strong-field effects, of size $b_c\simeq5M$, if $d\gg b_c$ and if the curvature of the wavefront across that region is small, $\omega b_c^2/(2d)\ll1$ ($0.034$ at $M\omega=0.25$ and $0.14$ at $M\omega=1$ for $d=100M$). Since the reversing channel is carried by $\ell=2$ and $3$, these partial waves must also satisfy $\ell(\ell+1)/(2\omega d)\ll1$; at $d=100M$ this ratio is $0.12$ for $\ell=2$ at $M\omega=0.25$ but $0.6$ at $M\omega=0.05$, so that the mapping holds for $M\omega\gtrsim0.2$ at that distance. Under these conditions the echo, which is the wave that reaches the observer after being scattered by the lens, follows directly from the plane-wave amplitudes. The source illuminates the lens with the polarization it emits in that direction, the lens scatters this wave by the angle $\theta$ between the directions source--lens and lens--observer, and the result, relative to the direct signal, is
\begin{equation}\label{eq:echo}
\frac{h_{\rm echo}}{h_{\rm direct}}\simeq\frac{\mathcal E_{\rm L}}{\mathcal E_{\rm O}}\,\frac{\mathcal M(\theta)}{d}\,\e^{\ii\omega d(1-\cos\theta)} .
\end{equation}
Each factor has a simple meaning. The ratio $\mathcal E_{\rm L}/\mathcal E_{\rm O}$ compares the amplitude the source emits towards the lens with the one it emits towards the observer, since a binary does not radiate isotropically. The scattering amplitude $\mathcal M(\theta)$ is the entry of the polarization matrix of Section~\ref{sec:transfer} that corresponds to the incident and observed polarizations, and dividing it by $d$ accounts for the spreading of the wave between the source and the lens. The phase is the extra path of the echo, which travels a distance $d$ to the lens and is then scattered towards the observer, while the direct signal is shorter by $d\cos\theta$. The near-side conjunction, with the source between lens and observer, is $\theta=\pi$; the far side is $\theta\to0$, where the weak-field lensing of ref.~\cite{PaperI} dominates. Eq.~\eqref{eq:echo} neglects the near-zone field of the source at the lens and its motion during the light-crossing time $2d$, which is not innocent: at $d=100M$ the orbital speed is about $0.1$, the scattering angle changes by about $0.2$ radians during $2d$, comparable to the backward cone at $M\omega\simeq1$, and the Doppler shifts of $\pm10\%$ are comparable to the width of the switch-off of Section~\ref{sec:quad}. Eq.~\eqref{eq:echo} describes therefore a window around conjunction rather than a whole orbit, and for a Kerr lens it requires in addition that the spin lie along the line from the source to the observer. For a binary whose orbital angular momentum points at the observer the emitted wave has $J_z=+2$ in both directions, and at $\theta=\pi$ the conservation of $J_z$ by a lens axisymmetric about the line of sight gives an echo with $J_z=+2$ as well: the echo has the handedness of the direct signal, and is carried entirely by $g$.

\subsection{What a detector would see}\label{sec:observe}
The dimensionless frequency of a wave of frequency $\omega/2\pi$ scattered by a lens of mass $M$ is
\begin{equation}
M\omega=3.09\times10^{-5}\,\frac{M}{M_\odot}\,\frac{\omega/2\pi}{1\,{\rm Hz}},
\end{equation}
and the reflection probability of the quadrupole of a Schwarzschild lens, which falls to one half at $M\omega=0.377$, does so at
\begin{equation}\label{eq:fc}
\frac{\omega_{\rm c}}{2\pi}\simeq1.2\times10^4\,{\rm Hz}\;\frac{M_\odot}{M},
\end{equation}
close to the frequency of the fundamental quadrupole ringing of the lens, $M\omega=0.3737$. For a lens of $10^3M_\odot$ this is $12$\,Hz, inside the band of third-generation ground-based detectors; for $10^6M_\odot$ it is $12$\,mHz, inside the LISA band. The co-rotating mirror of a Kerr lens extends to $2\Omega_H$, that is to $2.0\times10^4$\,Hz$\,(M_\odot/M)$ for $a=0.9M$ and $2.8\times10^4$\,Hz$\,(M_\odot/M)$ for $a=0.99M$.

Near the near-side conjunction the echo arrives about $2d$ after the direct signal, plus the photon-sphere delay, with amplitude $|g(\pi)|/d$ relative to the direct signal: about $M/d$ below $\omega_{\rm c}$ and $0.08M/d$ at $M\omega=1$ for a Schwarzschild lens; up to $4.5M/d$ below $2\Omega_H$ for a co-rotating source and a lens with $a=0.99M$; $0.27M/d$ at $M\omega=0.4$ and $0.08M/d$ at $M\omega=0.8$ for a counter-rotating source and $a=0.9M$. A chirping source that sweeps through $\omega_{\rm c}$ at conjunction sees its echo switch off, at a corner frequency that measures the mass of the lens and, for a lens whose spin lies along the line of sight, through the difference between the co-rotating edge $2\Omega_H$ and the counter-rotating corner, near $0.8\omega_{\rm c}$ for $a\ge0.9M$, its spin. Exactly at conjunction the echo has the handedness of the direct signal, and outside a cone whose half-opening shrinks from $39^\circ$ at $M\omega=0.5$ to $14^\circ$ at $M\omega=1$ the opposite one, as geometric optics would give. A scalar estimate of the near-side echo, such as that of ref.~\cite{PaperI}, is good to a factor $3.5$ in amplitude below $\omega_{\rm c}$, but too large by a factor $10$ at $M\omega=0.5$ and $500$ at $M\omega=2$.

The photon-ring echoes that follow, on the near and on the far side alike, are governed by the Regge poles of Section~\ref{sec:echoes}. At $M\omega\simeq0.25$--$0.5$ they are $23$--$28M$ apart rather than $32.6M$, and each is weaker than the previous one by $0.15$--$0.08$ rather than $0.043$, as the law of Section~\ref{sec:bslaw} predicts; a template built on the geometric or scalar values would misplace the second echo by $4$--$10M$ and underestimate it by a factor $1.7$--$3.4$. On a Kerr lens the polarization of successive echoes turns by minus the nodal precession angle modulo $90^\circ$, with wave corrections of up to $10^\circ$ at $M\omega\simeq0.6$ and of a few degrees at $M\omega\simeq1$ for $a\le0.9M$; this measures the spin without relying on amplitudes, up to the two-fold ambiguity of the modulus ($a=0.43M$ and $a=0.9M$ give the same angle).

Whether this is detectable depends on the signal-to-noise ratio (${\rm SNR}$) of the direct signal . For an echo whose spectrum follows that of the source, ${\rm SNR}_{\rm echo}\simeq{\rm SNR}\,(|\mathcal M|/d)\,(t_{\rm conj}/t_{\rm obs})^{1/2}$, with $t_{\rm conj}$ the time the source spends within the backward cone and $t_{\rm obs}$ the duration of the observation. With $d=100M$, $|\mathcal M|\simeq M$ and the source always near conjunction, an echo at ${\rm SNR}_{\rm echo}=8$ requires ${\rm SNR}\simeq800$; for a co-rotating source near a lens with $a=0.99M$, $|\mathcal M|\simeq4.5M$ for $0.65\lesssim M\omega\lesssim0.83$, and if most of the signal-to-noise ratio is accumulated in that band ${\rm SNR}\simeq180$ suffices. Such values are reached only by the loudest sources of third-generation and space-borne detectors, and the polarization signatures, which need both polarizations of the echo, require more; the later echoes are out of reach except for exceptional sources. The first echo, its corner frequency and its handedness are therefore the most accessible spin-2 signatures, and the rotation between echoes the cleanest but the hardest to measure.

\section{Summary}\label{sec:summary}

What does a black hole do to a gravitational wave that its mass alone would not do? In the worldline form of the Teukolsky equation the exact MST solution is a sum of worldlines, and its S-matrix the product of a far factor, with a single turning point, and of an inner factor $H$, which contains the second turning point of the exact problem and whose resonances are the Regge poles and the quasinormal modes. The far factor conserves flux wherever the renormalized angular momentum is real, so that $|H|^2$ is the reflection probability of each partial wave and $H=1$ a reference lens with the whole far field of the black hole and no absorption. Where the renormalized angular momentum is complex the reference needs a prescription, the geometric mean of the two roots, and in short windows a choice of root that moves its backward amplitude by up to $40\%$; $|H|$ does not depend on either, and the effects that we attribute to the horizon and the photon sphere are much larger.

For a gravitational wave incident along the spin axis we find the following. The helicity-reversing channel is the reflection of the quadrupole and the octupole; the horizon switches it off when it absorbs the quadrupole, at $M\omega\simeq0.38$, close to its fundamental ringing frequency, while with $H=1$ it would stay of order $M$. Exactly backwards the glory of a gravitational wave is therefore dark, $10^{-2}$ to $10^{-6}$ of the scalar one for $0.5\le M\omega\le2$. The conversion of linear into circular polarization, up to $|V/I|=0.9$, is instead not an effect of the horizon or of the photon sphere. The two controls, which have neither, produce it as well, and absorption at the horizon only confines it to the edge of the backward cone. On a Kerr lens no co-rotating partial wave is absorbed below $2\Omega_H$, and the co-rotating backward echo, up to $20M^2$ in cross section at $a=0.99M$ and ringing at the $\ell=m=2$ quasinormal frequency, owes its brightness to the far factor and to the phase of $H$, not to superradiance, which raises $|H|$ by at most $3\%$ at $a=0.9M$. The photon-ring echoes of a gravitational wave are closer and less damped than for a scalar wave, because the spin term of the Regge--Wheeler barrier lowers and flattens its top, and a Bohr--Sommerfeld condition between the two turning points gives their period to $3\%$ and their decay to $14\%$ down to $M\omega=0.25$. Between successive echoes the linear polarization turns by an angle that tends at high frequency to minus the nodal precession angle of the polar photon orbits, modulo $90^\circ$, with wave corrections of up to $10^\circ$ at $M\omega\simeq0.6$ for $a\le0.9M$.

For a source orbiting the lens these results give a near-side echo of about $M/d$ of the direct signal below a corner frequency $\omega_{\rm c}/2\pi\simeq1.2\times10^4\,{\rm Hz}\,(M_\odot/M)$, which measures the mass of the lens and, through the helicity dependence, its spin; with the handedness of the direct signal at exact conjunction; and followed by photon-ring echoes closer and stronger than geometric optics predicts. A scalar treatment overestimates the near-side echo by one to almost three orders of magnitude in amplitude above $\omega_{\rm c}$. The backward direction is where the spin of both the wave and the black hole matters most, in contrast with the forward beam. Three extensions are natural: incidence away from the spin axis, which needs all azimuthal numbers but no new method; the rotation between echoes exactly backwards and its wave correction from the Regge poles of the two helicities; and the exact field of a spin-2 source at finite distance, which would replace the plane-wave mapping~\eqref{eq:echo} for $d\lesssim30M$.

\acknowledgments
This work was supported by a grant from the Simons Foundation (00017375, RJ).

AI usage: Claude Code was used to assist with coding, computations, and graphic generation. The ideas, inferences, and results originate in the (human) brains of the authors, with the exception of the proof in Appendix~\ref{app:flux}, which was provided by Claude Fable 5.2. Claude and ChatGPT were used to check citations, spelling, grammar, and inconsistencies. The original draft and handwritten notes were written by the authors, and Claude and ChatGPT were used to modify these to provide further clarity. The authors are responsible for the results, findings, and conclusions of this article.

\appendix
\section{Derivations}\label{app:deriv}

We collect here the derivations behind Sections~\ref{sec:eom}--\ref{sec:special}, in the order in which they are used.

\subsection{The gauge-covariant form of the Teukolsky equation}
We prove the identity~\eqref{eq:TkSigma}. In it $\psi$ is treated as a coordinate scalar, its spin weight being carried by the connection $\Gamma_\mu$, so that $\nabla_\mu\psi=\partial_\mu\psi$, while $\Gamma^\mu$ is a vector. Expanding the product,
\begin{equation}\label{eq:Aexpand}
(\nabla_\mu+s\Gamma_\mu)(\nabla^\mu+s\Gamma^\mu)\psi=\Box\psi+2s\,\Gamma^\mu\partial_\mu\psi+s\,(\nabla_\mu\Gamma^\mu)\,\psi+s^2\,\Gamma_\mu\Gamma^\mu\,\psi ,
\end{equation}
and the first three terms are immediate. With the inverse of the metric~\eqref{eq:kerr} and $\sqrt{-g}=\Sigma\sin\theta$, $\Sigma\,\Box\psi$ is minus the part of $\Tk\psi$ that does not depend on $s$, as noted after Eq.~\eqref{eq:teuk}. Since $\Gamma^t$ and $\Gamma^\phi$ do not depend on $t$ and $\phi$ and $\Gamma^\theta=0$, the divergence is $\nabla_\mu\Gamma^\mu=(\Sigma\sin\theta)^{-1}\partial_r(\Sigma\sin\theta\,\Gamma^r)=1/\Sigma$, which gives the term $s\,\psi$. In $2s\,\Sigma\,\Gamma^\mu\partial_\mu\psi$ the $\partial_t$ and $\partial_\phi$ terms are, by Eq.~\eqref{eq:Gamma}, minus the corresponding terms of $\Tk\psi$, and the radial one combines with that of $\Sigma\,\Box\psi$ into $\partial_r(\Delta\partial_r\psi)+2s(r-M)\partial_r\psi=\Delta^{-s}\partial_r(\Delta^{s+1}\partial_r\psi)$, which is minus the radial term of $\Tk\psi$. For the term quadratic in $s$ we use the metric in the form
\begin{equation}\label{eq:Ametricsquares}
\dd s^2=-\frac{\Delta}{\Sigma}\big(\dd t-a\sin^2\theta\,\dd\phi\big)^2+\frac{\sin^2\theta}{\Sigma}\big((r^2+a^2)\,\dd\phi-a\,\dd t\big)^2+\frac{\Sigma}{\Delta}\,\dd r^2+\Sigma\,\dd\theta^2 ,
\end{equation}
which is Eq.~\eqref{eq:kerr} written as a sum of squares. It remains to show that
\begin{equation}\label{eq:Aquad}
\Sigma\big(\Gamma_\mu\Gamma^\mu+4\Psi_2\big)=-\cot^2\theta .
\end{equation}
Write $\zeta\equiv r+\ii a\cos\theta$ and $\zb=r-\ii a\cos\theta$, so that $\Sigma=\zeta\zb$ and $\Sigma\Psi_2=-M\zeta/\zb^2$. Evaluating the form~\eqref{eq:Ametricsquares} on the vector $\Gamma^\mu$, with $\Gamma^r=(r-M)/\Sigma$ and $\Gamma^\theta=0$,
\begin{equation}\label{eq:AGG}
\Sigma\,\Gamma_\mu\Gamma^\mu=-\frac{\Delta\,\Gamma_\parallel^2}{\Sigma^2}+\frac{\sin^2\theta\,\Gamma_\perp^2}{\Sigma^2}+\frac{(r-M)^2}{\Delta},
\end{equation}
where the two combinations of $\Gamma^t$ and $\Gamma^\phi$ are
\begin{align}
\Gamma_\perp&\equiv\Sigma\big[(r^2+a^2)\Gamma^\phi-a\Gamma^t\big]=\frac{\ii\cos\theta\,\Sigma}{\sin^2\theta}+2a\,\zeta ,\label{eq:AQ}\\
\Gamma_\parallel&\equiv\Sigma\big[\Gamma^t-a\sin^2\theta\,\Gamma^\phi\big]=-\frac{\zeta\big[(r-M)\,\zeta+2(a^2-Mr)\big]}{\Delta} .\label{eq:AP}
\end{align}
The first follows from $(r^2+a^2)(r-M)-M(r^2-a^2)=r\Delta$, the second by expanding its real and imaginary parts. The term with $\Gamma_\perp$ contains the $\cot^2\theta$,
\begin{equation}
\frac{\sin^2\theta\,\Gamma_\perp^2}{\Sigma^2}=-\cot^2\theta+\frac{4\ii a\cos\theta}{\zb}+\frac{4a^2\sin^2\theta}{\zb^2},
\end{equation}
and $\Delta\Gamma_\parallel^2/\Sigma^2=[(r-M)\zeta+2(a^2-Mr)]^2/(\Delta\zb^2)$, so that $\Sigma(\Gamma_\mu\Gamma^\mu+4\Psi_2)+\cot^2\theta=\mathcal N/(\Delta\zb^2)$ with
\begin{equation}
\mathcal N=-\big[(r-M)\zeta+2(a^2-Mr)\big]^2+(r-M)^2\zb^2+4\ii a\cos\theta\,\Delta\,\zb+4a^2\sin^2\theta\,\Delta-4M\zeta\,\Delta .
\end{equation}
Using $\zb^2-\zeta^2=-4\ii ar\cos\theta$, the coefficient of $4\ii a\cos\theta$ in $\mathcal N$ is $(r-M)[\Delta-r(r-M)-(a^2-Mr)]$ and the rest is $4(a^2-Mr)[\Delta-r(r-M)-(a^2-Mr)]$; both vanish because $r(r-M)+a^2-Mr=\Delta$. This proves Eq.~\eqref{eq:Aquad}. With the terms above, every term of $\Sigma[(\nabla+s\Gamma)^2+4s^2\Psi_2]\psi$ is minus the corresponding term of $\Tk\psi$, which is Eq.~\eqref{eq:TkSigma}.

\subsection{The connection and the classical worldlines}
With the components $g_{tt}$, $g_{t\phi}$, $g_{\phi\phi}$ of the metric~\eqref{eq:kerr}, $\Gamma_t=g_{tt}\Gamma^t+g_{t\phi}\Gamma^\phi$ and $\Gamma_\phi=g_{t\phi}\Gamma^t+g_{\phi\phi}\Gamma^\phi$. Putting everything over the common denominator $\Sigma\Delta$, the factor $\Delta$ cancels and one finds
\begin{equation}
\Gamma_t=\frac{\Sigma-3Mr-\ii Ma\cos\theta}{\Sigma\,\zb},\qquad \Gamma_\phi=\ii\cos\theta+a\sin^2\theta\,\frac{\Sigma+3Mr+\ii Ma\cos\theta}{\Sigma\,\zb}.
\end{equation}
Since $3r+\ii a\cos\theta=2r+\zeta$, $\frac{M(3r+\ii a\cos\theta)}{\Sigma\zb}=\frac{2Mr}{\Sigma\zb}+\frac{M}{\zb^2}$, and with $1/\zb=-\rho$ and $1/\zb^2=\rho^2$ this is Eq.~\eqref{eq:Gammalow}; the radial component is $\Gamma_r=g_{rr}\Gamma^r=(r-M)/\Delta$.

From Eq.~\eqref{eq:Lag}, $\partial \mathcal L_s/\partial\dot x^\mu=\frac12g_{\mu\nu}\dot x^\nu+\ii s\Gamma_\mu$, and the Euler--Lagrange equations are $\frac12g_{\mu\nu}(\ddot x^\nu+\Gamma^\nu_{\ \alpha\beta}\dot x^\alpha\dot x^\beta)=\ii s\,(\partial_\mu\Gamma_\nu-\partial_\nu\Gamma_\mu)\,\dot x^\nu+4s^2\partial_\mu\Psi_2$; multiplying by $2g^{\gamma\mu}$ gives the first of Eqs.~\eqref{eq:EL}. Stationarity in $T$ gives $\mathcal H_s=0$, and with $p_\mu-\ii s\Gamma_\mu=\frac12g_{\mu\nu}\dot x^\nu$ this is $\frac14g_{\mu\nu}\dot x^\mu\dot x^\nu-4s^2\Psi_2=0$, the last of Eqs.~\eqref{eq:EL}.

\subsection{The separated equations}
On a mode $\e^{-\ii\omega t+\ii m\phi}$ the terms $m^2/\sin^2\theta$, $2sm\cos\theta/\sin^2\theta$ and $s^2\cot^2\theta$ of the operator $\mathcal T_\theta$ of Eq.~\eqref{eq:Tsplit} combine into $(m+s\cos\theta)^2/\sin^2\theta$, which gives Eq.~\eqref{eq:Ttheta}. In $\mathcal T_r$ we use $K=(r^2+a^2)\omega-am$ and the two identities $(r^2+a^2)^2\omega^2-4Mar\,\omega m+a^2m^2=K^2+2am\omega\Delta$ and $(r-M)(r^2+a^2)-2r\Delta=M(r^2-a^2)-r\Delta$, with which $\mathcal T_r=-(\Dr+\Lambda+2am\omega)$, where $\Dr$ is the operator of Eq.~\eqref{eq:radial}. On $\e^{-\ii\omega t+\ii m\phi}R(r)\,{}_sS_{\ell m}(\theta)$, with Eq.~\eqref{eq:angular}, the full operator gives $\Tk\psi=-\e^{-\ii\omega t+\ii m\phi}(\Dr R)\,{}_sS_{\ell m}$: the separation constant cancels, and $\Tk\psi=0$ is $\Dr R=0$. For the Schr\"odinger form~\eqref{eq:uschr}, the substitution~\eqref{eq:udef} gives $\Delta^{s+1}\,\dd R/\dd r=\Delta^{s/2}\sqrt{r^2+a^2}\,(\dd u/\dd r_*-\mathcal G_s\,u)$; differentiating once more, the two terms proportional to $\dd u/\dd r_*$ cancel, and the radial equation~\eqref{eq:radial} multiplied by $\Delta^{1+s/2}(r^2+a^2)^{-3/2}$ is Eq.~\eqref{eq:uschr}.

\subsection{The far zone and the Coulomb worldline}
Dividing Eq.~\eqref{eq:radial} by $\Delta$, the terms of order $1/r$ in the bracket are $4M\omega^2/r=2\omega\varepsilon/r$ from $K^2/\Delta^2$, and $-2\ii s\omega/r$ and $4\ii s\omega/r$ from the two terms proportional to $s$. With $R=r^{-1-s}y$ the derivative terms are $R''+2(s+1)R'/r=r^{-1-s}[y''-s(s+1)y/r^2]$, which adds $s(s+1)$ to $\Lambda$, and the remaining first-derivative term, $2(s+1)(Mr-a^2)R'/(r\Delta)$, is of order $r^{-2}$ relative to $R''$. This gives Eq.~\eqref{eq:farzone}, and with $z=\omega r$ the Coulomb equation~\eqref{eq:coulomb} with $\eta=-\varepsilon-\ii s$. Equation~\eqref{eq:DK} follows from $\dd/\dd z=(2\xi)^{-1}\dd/\dd\xi$, which gives $-4\xi^{3/2}\,\dd^2(\xi^{1/2}\tilde y)/\dd z^2=-\dd^2\tilde y/\dd\xi^2+3\tilde y/(4\xi^2)$, and from $4L(L+1)+\frac34=(2L+1)^2-\frac14$.

\emph{The proper-time integrals.} In $O^+_L=\int_0^\infty\dd\tau\,\mathcal A_L$ we put $x=(\coth\tau-1)/2$, which runs from $\infty$ to $0$, so that $\sinh^{-2}\tau=4x(1+x)$, $\dd\tau=-\dd x/[2x(1+x)]$ and $\e^{2\tau}=(1+x)/x$. Then
\begin{equation}
O^+_L=2^{2L+1}\e^{\ii z}\int_0^\infty\dd x\,x^{L+\ii\eta}(1+x)^{L-\ii\eta}\,\e^{2\ii zx},
\end{equation}
which is Tricomi's integral for $\Gamma(L+1+\ii\eta)\,U(L+1+\ii\eta,\,2L+2,\,-2\ii z)$~\cite{NIST}; the $\ii\delta$ of the contour makes it converge. $O^-_L$ follows with $z\to-z$, $\eta\to-\eta$, and this gives Eq.~\eqref{eq:Opm}. For the regular solution, $\tau=v+\ii\pi/2$ gives $\sinh^{-2L-2}\tau=\e^{-\ii\pi(L+1)}\cosh^{-2L-2}v$ and $\e^{-2\ii\eta\tau}=\e^{\pi\eta}\e^{-2\ii\eta v}$. With $x=(1+\tanh v)/2$, so that $\cosh^{-2}v=4x(1-x)$, $\dd v=\dd x/[2x(1-x)]$ and $\e^{-2\ii\eta v}=[(1-x)/x]^{\ii\eta}$,
\begin{equation}
\int_{-\infty}^{\infty}\dd v\,\cosh^{-2L-2}\!v\,\e^{\ii z\tanh v-2\ii\eta v}=2^{2L+1}\e^{-\ii z}\int_0^1\dd x\,x^{L-\ii\eta}(1-x)^{L+\ii\eta}\e^{2\ii zx},
\end{equation}
which is Kummer's integral for $\Gamma(L+1-\ii\eta)\Gamma(L+1+\ii\eta)\,\hF(L+1-\ii\eta;\,2L+2;\,2\ii z)/\Gamma(2L+2)$~\cite{NIST}; multiplying by $(z/2)^{L+1}/\Gamma(L+1+\ii\eta)$ gives Eq.~\eqref{eq:FL}. To split it, we deform the line ${\rm Im}\,\tau=\pi/2$ onto ${\rm Im}\,\tau=\pi$, which the singular point $\ii\pi$ divides into two half-lines; no singularity is crossed. Following the phase of $\sinh\tau$ continuously, on the right half-line, $\tau=\ii\pi+\tau'$ with $\tau'>0$, one has $\sinh\tau=\e^{\ii\pi}\sinh\tau'$ and $\coth\tau=\coth\tau'$, and on the left one, $\tau=\ii\pi-\tau'$, $\sinh\tau=\sinh\tau'$ and $\coth\tau=-\coth\tau'$. The right half-line gives $\e^{2\pi\eta}\e^{-2\pi\ii(L+1)}O^+_L$ and the left one $\e^{2\pi\eta}O^-_L$; dividing by the factor $\e^{-\ii\pi(L+1)}\e^{\pi\eta}$ that relates the line integral of $\mathcal A_L$ to the $v$ integral gives Eq.~\eqref{eq:Fsplit}. Finally, at large $z$, $(\mp2\ii z)^{-L-1\mp\ii\eta}=(2z)^{-L-1\mp\ii\eta}\e^{\pm\ii\pi(L+1)/2}\e^{-\pi\eta/2}$, so the incoming part of Eq.~\eqref{eq:Fsplit} is proportional to $\e^{\ii\pi(L+1)/2}\Gamma(L+1-\ii\eta)\,\e^{-\ii(z-\eta\ln2z)}$ and the outgoing one to $\e^{-\ii\pi(L+1)/2}\Gamma(L+1+\ii\eta)\,\e^{\ii(z-\eta\ln2z)}$; their ratio, $\e^{-\ii\pi(L+1)}\Gamma(L+1+\ii\eta)/\Gamma(L+1-\ii\eta)$, divided by its free value $(-1)^{\ell+1}$, is Eq.~\eqref{eq:S1}.

\subsection{Energy balance and S-matrix of the scalar wave}\label{app:scalar}
For $s=0$ and real $\omega$ the radial equation~\eqref{eq:radial} has real coefficients, so that $\bar R^{\rm in}$ is also a solution and the Wronskian $W[R_1,R_2]=\Delta\,(R_1R_2'-R_2R_1')$ of two solutions does not depend on $r$. With Eq.~\eqref{eq:Rin}, $W[\Rin,\bar R^{\rm in}]$ is $2\ii k\,2Mr_+|\Btr|^2$ at the horizon, where $r_+^2+a^2=2Mr_+$, and $2\ii\omega(|\Binc|^2-|\Bref|^2)$ at infinity, which gives Eq.~\eqref{eq:flux0}.

\emph{The sign of the S-matrix.} In flat space a plane wave along the axis is $\e^{\ii\omega r\cos\theta}=\sum_\ell(2\ell+1)\,\ii^\ell j_\ell(\omega r)P_\ell(\cos\theta)$, with $j_\ell$ the spherical Bessel functions, and at large argument $j_\ell(x)\simeq[\e^{\ii(x-\ell\pi/2)}-\e^{-\ii(x-\ell\pi/2)}]/(2\ii x)$: the ratio of the outgoing to the incoming coefficient is $-\e^{-\ii\ell\pi}=(-1)^{\ell+1}$. Dividing $\Bref/\Binc$ by this free value gives an S-matrix that is $1$ in the absence of scattering, so that $S_{\ell m}-1$ measures the scattering.

\emph{The phase of the S-matrix.} Because the field of the black hole is long range, the waves at infinity carry a logarithmic (Coulomb) phase~\cite{Dalitz1951,Weinberg1965}, and the overall phase of $\Bref/\Binc$ depends on how that logarithm is referred. From Eq.~\eqref{eq:rstar}, the coefficients of the two logarithms add up to $2M(r_+-r_-)/(r_+-r_-)=2M$, so for every $a$
\begin{equation}
r_*=r+2M\ln\frac{r}{2M}+\mathcal O(r^{-1}).
\end{equation}
A Coulomb wave with its origin at $r=M$ has instead the phase $\Phi_C=\omega r_h+\varepsilon\ln(2\omega r_h)$, with $r_h\equiv r-M$. This is the natural origin: since $\Delta=r_h^2-M^2\kappa^2$, for $a=0$ the radial equation written in $r_h$ contains at first order in $M$ only the Coulomb term, and the partial wave of a point mass is at that order the Coulomb wave $F_\ell(\eta,\omega r_h)$. The Coulomb waves of Section~\ref{sec:exact} have their origin at $r_-$ and differ from it by the constant phase $\omega(M-r_-)=\kappa\varepsilon/2$, which is the factor $\e^{\ii\kappa\varepsilon}$ of Eq.~\eqref{eq:sigma}. Using $\omega M=\varepsilon/2$ and $\ln(2\omega r_h)=\ln(2\omega r)+\mathcal O(r^{-1})$,
\begin{equation}
\Phi_C=\omega r-\frac\varepsilon2+\varepsilon\ln(2\omega r),\qquad
\omega r_*=\omega r+\varepsilon\ln(2\omega r)-\varepsilon\ln(4M\omega)=\Phi_C+\delta_C,\qquad \delta_C\equiv\frac\varepsilon2-\varepsilon\ln2\varepsilon .
\end{equation}
Hence $\Rin\to r^{-1}\big(\Binc\e^{-\ii\delta_C}\e^{-\ii\Phi_C}+\Bref\e^{\ii\delta_C}\e^{\ii\Phi_C}\big)$, and the ratio of the outgoing to the incoming coefficient of the Coulomb waves is $(\Bref/\Binc)\,\e^{2\ii\delta_C}=(\Bref/\Binc)\,\e^{\ii\varepsilon-2\ii\varepsilon\ln2\varepsilon}$. Together, the two steps give Eq.~\eqref{eq:S0}.

\subsection{The Teukolsky--Starobinsky identities at infinity}\label{app:TS}
We can follow explicitly what $\mathcal D^4$ does at infinity. On the incoming wave, $\dd r_*/\dd r\to1$ and $K/\Delta\to\omega$, so
\begin{gather}
\mathcal D\Big(\frac{\e^{-\ii\omega r_*}}{r}\Big)=\big(-\ii\omega-\ii\omega\big)\frac{\e^{-\ii\omega r_*}}{r}\big[1+\mathcal O(r^{-1})\big],\nonumber\\
\mathcal D^4\Big(\Binc\frac{\e^{-\ii\omega r_*}}{r}\Big)=(-2\ii\omega)^4\,\Binc\frac{\e^{-\ii\omega r_*}}{r}=16\,\omega^4\,\Binc\frac{\e^{-\ii\omega r_*}}{r}.
\end{gather}
On the outgoing wave the phases cancel instead, since $\ii\omega\,\dd r_*/\dd r-\ii K/\Delta=\ii\omega(r^2+a^2)/\Delta-\ii[(r^2+a^2)\omega-am]/\Delta=\ii am/\Delta=\mathcal O(r^{-2})$; each $\mathcal D$ then only differentiates the power of $r$, lowering it by one, and $\mathcal D^4(r^3\e^{\ii\omega r_*})\propto3\cdot2\cdot1\cdot0=0$ at leading order. Thus $\mathcal D^4$ keeps only the ingoing wave and multiplies its amplitude by $16\omega^4$, producing the $1/r$ ingoing wave of $R_{+2}$.

\subsection{Flux conservation of the far factor}\label{app:flux}
We prove Eq.~\eqref{eq:farflux} and the statement on the two roots that follows it, for real $\omega$, for which $\Lambda$ is real. The proof rests on two facts.

The first is a property of the MST solutions. In Eq.~\eqref{eq:RC} each Coulomb function is $\hat z^{\nu+n+1}$ times an entire function of $\hat z$, Eq.~\eqref{eq:FL}, and the prefactor is single valued for $|\hat z|>\varepsilon\kappa$. When $r$ is continued once around a circle that encloses the two horizons, therefore, $R_C^\nu\to\e^{2\pi\ii\nu}R_C^\nu$ and $R_C^{-\nu-1}\to\e^{-2\pi\ii\nu}R_C^{-\nu-1}$: the two solutions are the eigenfunctions of this continuation, and if $2\nu$ is not an integer the two eigenvalues are different, so that each eigenfunction is fixed up to a constant.

The second is a conjugation that maps the solutions of the radial equation into themselves. For $s=0$ the equation is real and it is the complex conjugation, $\mathcal JR=\bar R$. For $s=-2$ it is
\begin{equation}\label{eq:Jdef}
\mathcal JR=\Delta^2\,\overline{\mathcal D^4R} ,
\end{equation}
because $\mathcal D^4R$ solves the equation with $s=+2$ (Section~\ref{sec:special}), and if $R_{+2}$ solves the equation with $s=+2$ then $\Delta^2\bar R_{+2}$ solves the one with $s=-2$, as one sees by conjugating Eq.~\eqref{eq:radial} and using that the eigenvalues of the two spin weights are related by $\Lambda_{-s}=\Lambda_s+2s$. Applied twice it gives $\mathcal J^2R=\Delta^2(\mathcal D^\dagger)^4\Delta^2\mathcal D^4R=|C|^2R$, with $\mathcal D^\dagger=\dd/\dd r+\ii K/\Delta$, which is the Teukolsky--Starobinsky identity~\cite{TeukolskyPress1974,Chandrasekhar1983}. Since $\mathcal D^4$ multiplies the incoming amplitude by $16\omega^4$ (Appendix~\ref{app:TS}) and $(\mathcal D^\dagger)^4$ does the same to the outgoing one, the identity gives $\mathcal D^4(r^3\e^{\ii\omega r_*})\to(|C|^2/16\omega^4)\,r^{-5}\e^{\ii\omega r_*}$, and
\begin{equation}\label{eq:Jasym}
R\to\Binc\,\frac{\e^{-\ii\omega r_*}}{r}+\Bref\,r^3\e^{\ii\omega r_*}\quad\Longrightarrow\quad
\mathcal JR\to\frac{|C|^2}{16\,\omega^4}\,\bar B^{\rm ref}\,\frac{\e^{-\ii\omega r_*}}{r}+16\,\omega^4\,\bar B^{\rm inc}\,r^3\e^{\ii\omega r_*} :
\end{equation}
$\mathcal J$ exchanges the incoming and the outgoing wave. For two solutions $R_1$ and $R_2$ of the equation with $s=-2$ the Wronskian $W[R_1,R_2]=\Delta^{-1}(R_1R_2'-R_2R_1')$ does not depend on $r$, and its value at infinity is $2\ii\omega\,(B^{\rm inc}_1B^{\rm ref}_2-B^{\rm ref}_1B^{\rm inc}_2)$. With Eq.~\eqref{eq:Jasym},
\begin{equation}\label{eq:WJ}
W[R_1,\mathcal JR_2]=32\,\ii\,\omega^5\Big(B^{\rm inc}_1\bar B^{\rm inc}_2-\frac{|C|^2}{256\,\omega^8}\,B^{\rm ref}_1\bar B^{\rm ref}_2\Big),
\end{equation}
which for $R_1=R_2$ is the incident minus the reflected flux, Eq.~\eqref{eq:S2mod}.

Let now $\nu$ be real, with $2\nu$ not an integer. The continuation of $\mathcal JR$ around the two horizons is the conjugate of the continuation of $R$ in the opposite sense, $\mathcal D$ and $\Delta$ being single valued, so that $\mathcal JR_C^\nu$ is multiplied by the conjugate of $\e^{-2\pi\ii\nu}$, that is, by $\e^{2\pi\ii\nu}$. It has the eigenvalue of $R_C^\nu$ and is therefore proportional to it, and $W[R_C^\nu,\mathcal JR_C^\nu]=0$. By Eq.~\eqref{eq:WJ} the amplitudes of $R_C^\nu$, which are those of Eq.~\eqref{eq:Bincref} with $D_\ell=U_\ell=1$, obey $(|C|^2/256\,\omega^8)\,|\Bref/\Binc|^2=1$: the far solution returns all the flux. With Eqs.~\eqref{eq:SP} and~\eqref{eq:hphr} this reads $|S^\nu \mathfrak h\sigma|^2\,|C|^2/\mathcal C^2=1$, and since $|S^\nu|=1$ for real $\nu$ it is Eq.~\eqref{eq:farflux}. For $s=0$ the same argument, with $\mathcal JR=\bar R$ and the Wronskian of Appendix~\ref{app:scalar}, gives $|\Bref/\Binc|=1$. At the isolated frequencies at which $2\nu$ is an integer, the edges of the windows of complex $\nu$, the two eigenvalues coincide and the argument does not apply; Eq.~\eqref{eq:farflux} then holds as a limit.

Let $\nu$ be complex. Now $\mathcal JR_C^\nu$ has the eigenvalue $\e^{2\pi\ii\bar\nu}$, which must be one of $\e^{\pm2\pi\ii\nu}$. Since $\nu$ is not real it is $\e^{-2\pi\ii\nu}$: twice the real part of $\nu$ is an integer, and $\mathcal JR_C^\nu$ is proportional to $R_C^{-\nu-1}$. Then $W[R_C^{-\nu-1},\mathcal JR_C^\nu]=0$, and Eq.~\eqref{eq:WJ} gives
\begin{equation}
\Big(\frac{\Bref}{\Binc}\Big)_{\!-\nu-1}\,\overline{\Big(\frac{\Bref}{\Binc}\Big)}_{\!\nu}=\frac{256\,\omega^8}{|C|^2} :
\end{equation}
the far factors of the two roots have the same phase, and the product of their moduli is $\mathcal C^2/|C|^2$, the square of the modulus~\eqref{eq:farflux} of the real case. This is the property used in Section~\ref{sec:special} to define the far factor where $\nu$ is complex.

\section{Numerical method}\label{app:method}
The MST solution of Section~\ref{sec:exact} is evaluated in multiple precision (25--40 digits); with it the energy balance~\eqref{eq:flux2} and the factorization~\eqref{eq:factor} hold to $10^{-29}$, and it agrees with the direct integration described below to $3\times10^{-10}$ or better. Being slow when $\nu$ is complex, it is not suited to frequency scans, for which we integrate the radial Teukolsky equation directly in double precision. The ingoing solution is started from its Frobenius series at $r_+$, normalized to $\Btr=1$, continued outwards with an eighth-order Runge--Kutta integrator (relative tolerance $10^{-13}$), and matched at the radius $\max(25/\omega,\,3(\ell+1)/\omega,\,40M)$ to the two asymptotic series, $\e^{-\ii\omega r_*}r^{-1}$ and $\e^{\ii\omega r_*}r^{-1-2s}$ times power series in $1/r$ truncated at their smallest term; this keeps the dynamic range between the outgoing ($r^3$) and the incoming ($r^{-1}$) solutions below $10^6$. We scanned $a/M=0$, $0.3$, $0.5$, $0.9$ and $0.99$ from $M\omega=0.025$ to $2$ in steps of $0.025$, with $2\le\ell\le40$ and $m=\pm2$, and the scalar wave with $0\le\ell\le40$.

The amplitudes~\eqref{eq:fg} are summed by expanding the spheroidal harmonics in spin-weighted spherical harmonics; the series for $f$, which converges slowly because of the Coulomb tail, is reduced three times with the factor $1-\cos\theta$~\cite{YRW1954} (one more reduction changes the result by at most $1.3\%$ for $30^\circ\le\theta\le179.9^\circ$), while the series for $g$ converges as $\ell^{-3}$. The Regge poles are the zeros, at complex $\lambda=\ell+\frac12$, of the incoming amplitude of the Regge--Wheeler (for $s=0$, the scalar) equation integrated from the horizon, found with a secant method; they coincide with the zeros of $D_\ell$ to the digits quoted. The response to a pulse is
\begin{equation}\label{eq:pulse}
h(t-r_*)=\int\dd\omega\,\exp\Big[-\frac{(\omega-\omega_0)^2}{2\sigma_\omega^2}\Big]\,\mathcal M(\omega)\,\e^{-\ii\omega(t-r_*)},
\end{equation}
with $\mathcal M$ one of the amplitudes $f_+$, $g_+$, $\tilde f_-$, $\tilde g_-$ of Section~\ref{sec:transfer} and $t-r_*$ the retarded time, up to a constant: a Gaussian pulse centred at $\omega_0$, of width $\sigma_\omega$ in frequency. The integral is evaluated on the frequency grid of the scan, which makes it periodic in the retarded time with period $251M$, and the truncation of the band at $M\omega=2$ sets a floor at about $10^{-5}$ of the peak. Neither affects the first three or four echoes of the pulses centred at $M\omega_0\le1.2$; for $M\omega_0\ge1.3$ the spectrum of the pulse reaches the end of the band and the later echoes are affected, as marked in Figure~\ref{fig:rot}. The accuracies quoted in this appendix belong to different stages of the calculation: $10^{-29}$ is the internal consistency of the MST solution, $3\times10^{-10}$ the accuracy of the radial S-matrices of the scans, about $1\%$ that of the summed amplitude $f$, and $10^{-5}$ of the peak the floor of the time-domain responses.

\end{document}